\documentclass[final,3p,authoryear]{elsarticle}   %

\usepackage{amsmath,amssymb}
\usepackage{amsthm}%
\usepackage{mathtools}
\usepackage{bm}

\usepackage{graphicx}
\usepackage{booktabs}
\usepackage{multirow}
\usepackage{makecell}
\usepackage{algorithm}
\usepackage{algorithmic}
\usepackage{xcolor}

\definecolor{okgreen}{HTML}{2e7d32}
\definecolor{failred}{HTML}{c62828}

  \usepackage[hidelinks]{hyperref}
  \usepackage{appendix}
\providecommand{\phantomsection}{} %
\newcommand{\extp}[1]{(#1)}
\newcommand{\extt}[1]{#1}\newcommand{\twopart}[2]{\[ #1 #2 \]}

\newtheorem{theorem}{Theorem}
\newtheorem{proposition}[theorem]{Proposition}
\newtheorem{lemma}[theorem]{Lemma}
\newtheorem{corollary}[theorem]{Corollary}
\newtheorem{definition}[theorem]{Definition}
\newtheorem{assumption}{Assumption}
\newtheorem{example}{Example}
\newtheorem{propositionE}{Proposition}[theorem]
\newtheorem{lemmaE}[propositionE]{Lemma}
\newtheorem{definitionE}[propositionE]{Definition}

\newcommand{\R}{\mathbb{R}}
\newcommand{\sigpi}{\sigma\!\pi}
\newcommand{\Lib}{\boldsymbol{\Theta}}
\providecommand{\norm}[1]{\left\| #1 \right\|}

\newcommand{\muinf}{\mu^{\infty}}
\newcommand{\Ltwo}[1]{L^{2}(#1)}
\newcommand{\inner}[2]{\langle #1,\, #2 \rangle}
\newcommand{\BIC}{\mathrm{BIC}}
\newcommand{\EBIC}{\mathrm{EBIC}}
\newcommand{\RSS}{\mathrm{RSS}}
\DeclareMathOperator{\Span}{span}

\newcommand{\cFc}{\mathcal{F}}
\newcommand{\Tgrid}{\mathcal{P}}
\newcommand{\Cd}[1][d]{\mathcal{C}_{#1}}
\newcommand{\eqclass}[1]{[#1]}

\begin{document}

\begin{frontmatter}

\title{Sparse Identification of Nonlinear Dynamics with
Depth-Adaptive Libraries of Composed Elementary Functions\tnoteref{t1}}
\tnotetext[t1]{This work was partially supported by the Italian Ministry of University and Research (MUR), under the National Plan for Complementary Investments (PNC) to the Italian National Recovery and Resilience Plan (NRRP), Project ``D34Health---Digital Driven Diagnostics, prognostics and therapeutics for sustainable Health care'' (Grant \#~PNC0000001).
A preliminary version of this paper has been accepted
for presentation at the 65th IEEE Conference on Decision and Control,
Honolulu, HI, USA, December 2026~\citep{PalomboCDC2026sigpi}.\ This is the extended version of a paper submitted for publication.}

\author[iasi]{Giovanni Palombo\corref{cor1}}
\ead{giovanni.palombo@iasi.cnr.it}
\author[iasi]{Francesco Carravetta}
\author[iasi]{Alessandro Borri}
\cortext[cor1]{Corresponding author.}
\affiliation[iasi]{organization={Istituto di Analisi dei Sistemi ed
Informatica ``A.~Ruberti'' (IASI), Consiglio Nazionale delle Ricerche
(CNR)}, addressline={Via dei Taurini 19}, postcode={00185},
city={Roma}, country={Italy}}

\begin{abstract}
Sparse identification of nonlinear dynamics (SINDy) regresses
derivatives on a library, usually of monomials, which
cannot represent composed nonlinearities like sigmoids or
Gaussians. We study the library of compositions of at
most three atoms from six elementary families. First, we determine all linear relations among its depth-one entries on
the experimental grid. Data
from spread initial conditions excite every linearly independent
analytic family; data from one orbit need not. Second, a
regression on the whole library is numerically ill-posed: its depth-one basis, evaluated on the
data, is singular in double precision, and the depth-three candidates
outnumber the samples. For each equation we therefore fit an affine
part and a single nonlinear term. Third,
$\sigpi$-SINDy selects the candidate and its depth by a penalised information
criterion. For an idealised selector (exact regressors,
Gaussian target noise, single-composition equations above a
signal-to-noise threshold) we prove recovery of the depth, and of the
composition up to rescaling and affine shift, with probability tending
to one. On eleven synthetic systems, $\sigpi$-SINDy recovers from
exact data the nine single-composition systems with parameters on the
grid and, from noisy states (signal-to-noise ratios from ten to
thousands), the class of the nonlinear term of most equations.
\end{abstract}

\begin{keyword}
Nonlinear system identification \sep sparse regression
\sep symbolic regression \sep compositional function libraries
\sep sigma-pi functions \sep model selection
\end{keyword}

\end{frontmatter}

\section{Introduction}\label{sec:intro}

SINDy, the sparse identification of nonlinear
dynamics~\citep{Brunton2016,Brunton2022}, regresses the time
derivatives of the state on a library of candidate functions. The
library is chosen by the user, most often as the monomials up to a
degree; for dynamics outside that class the model has a mismatch that
no amount of data removes. Enlarging the library with elementary
functions does not remove the mismatch: a nonlinearity such as
$\exp(-cx^2)$ or $1/(1+e^{-cx})$ is a composition of elementary
functions, not one of them. This paper builds the library from a
function class with a known structure. The closed-form function (CFF)
systems are those whose right-hand sides decompose into finite compositions, products and sums of atoms from six parametric families and real constants~\citep{Carravetta2015,Carravetta2020}. With the parameters on
a finite grid and chains of bounded length, the compositions of atoms
of one state variable, possibly multiplied by a state variable, form a finite catalogue, built before the data are seen, and its restriction to the range of the states is the library. We ask what can be
said of this library in general, and how to identify a system with it.

The functions of a model are chosen in the literature in three ways.
The first is to select within a library given by the user: the
extensions of SINDy select terms and internal
parameters~\citep{Zheng2019,Fasel2022EnsembleSINDy,Kaheman2020SINDyPI,AdamSINDy2026},
and the forward selection of nonlinear identification orders a fixed
set of regressors~\citep{ChenBillingsLuo1989FROLS,Billings2013}. The
second is to search the space of expressions, stochastically or with
neural
networks~\citep{SchmidtLipson2009Distilling,PySR2023,ODEFormer2024,Sahoo2018Learning},
or to construct the library by neural networks~\citep{NestedSINDy2025}
or by Bayesian feature construction~\citep{BGNLM2025}; recent
extensions of SINDy also construct or adapt it: arithmetic
circuits of sums and products of linear forms~\citep{Racioppo2026ACSINDy},
candidates generated by symbolic regression and filtered for
collinearity~\citep{Basiri2026AutoSINDy}, basis functions with free
parameters~\citep{Yonezawa2025SINDyLOM}, and a library of candidate
functions for each activation of a Kolmogorov--Arnold
network~\citep{Howard2026SINDyKANs}. The third is to
change the representation, working in a lifted space of
observables~\citep{Qian2020LiftLearn,Williams2015EDMD,Bychkov2024QBee,PalomboCDC2026sedmd}
or with kernels~\citep{Pillonetto2014Kernel}.

Other methods
enumerate candidate functions from operators chosen in advance and then
select among them. FFX~\citep{McConaghy2011FFX} uses one level of composition and
SISSO~\citep{Ouyang2018SISSO} applies a set of operators
recursively up to a small depth, both without fitted parameters inside the functions;
exhaustive symbolic regression~\citep{Bartlett2024Exhaustive} fits such parameters numerically, as does a later variant of SISSO~\citep{Purcell2023SISSOpp}; the method of~\citet{Muthyala2025SyMANTIC} is a recent one of the same type. Here the parameters lie on a grid, the enumeration is that of a function
class with a known structure, and this structure is what we use: it
gives statements on the library itself (which systems it represents,
which of its depth-one entries are linearly related, when the data excite it)
and a recovery statement for the selection.

On the side of selection,
the consistency of the Bayesian information criterion among finitely
many Gaussian linear models is
classical~\citep{Nishii1984,Shao1997}; \citet{Mangan2017ModelSelection} use an Akaike criterion for
model selection in SINDy;
guarantees for sparse selection are known for the Lasso~\citep{Wainwright2009Sharp} and for greedy selection~\citep{Tropp2004Greed}, and convergence is known for the sequential thresholding of SINDy~\citep{ZhangSchaeffer2019Convergence}. We apply the Bayesian criterion
to one candidate at a time, with a search penalty for the number of
candidates at each depth, and take as target the class of the terms
that the data cannot tell apart.

The paper proceeds in three steps. First, we study the library itself: it represents the
separable CFF systems with chains on the grid
(Proposition~\ref{cor:repr}); its linear relations at depth one, that is for single atoms,
are completely determined on the grid of the experiments
(Theorem~\ref{th:depth_one}); and, by a principle
known in other sampling regimes, data from initial conditions spread
over a set with interior excite every linearly independent family of
analytic functions, whereas data from a single orbit need not
(Section~\ref{sec:excitation}). Second, we show that the library cannot be used as a whole
(Section~\ref{sec:one_term}): the depth-one basis is singular
in double precision, the depth-three candidates outnumber the rows of the
data, and standard sparse regressions on the depth-one dictionary
seldom return the true support (Section~\ref{ssec:general_layer}). We
therefore
use it one candidate at a time: for each equation the model
is an affine function of the state plus one composition of atoms or one atom multiplied by a state variable (\emph{Scope}, Section~\ref{sec:problem}). Third, $\sigpi$-SINDy (read: sigma-pi) selects the candidate and
its depth by a penalised Bayesian information criterion. For an
idealised version of this selector, in a regression model with exact
regressors and above a signal-to-noise threshold, we prove that the selected depth is the true one and that
the selected composition is the true one up to a rescaling and an
affine shift, with probability tending to one
(Theorem~\ref{th:D2B}, Corollary~\ref{cor:pipeline}).

The intended use is the identification of one unknown nonlinearity in
otherwise affine dynamics. A preliminary
version~\citep{PalomboCDC2026sigpi} introduced $\sigpi$-SINDy with a
depth-$2$ search and a heuristic stopping criterion; the selector,
its recovery theorem and the benchmark are new.

The sections follow these three steps.
Section~\ref{sec:prelim} defines the library and gives the general
statements on it, representability and the linear relations at depth
one; Section~\ref{sec:excitation} treats excitation.
Section~\ref{sec:one_term} explains why the method fits one nonlinear term
per equation and formulates the problem. Section~\ref{sec:method}
describes the method and Section~\ref{sec:pipeline_recovery} proves the recovery result. Section~\ref{sec:numerics} reports the experiments.
This extended version contains the paper submitted for publication, with
the same numbering of sections, results, equations and tables; it adds
the proofs in place, the results that they need, and two appendices
with the experiments and the implementation details.
Results that appear only in this extended version are numbered after the last
result that the two versions share, whatever the section: Proposition~\ref{prop:atoms} follows Definition~\ref{def:atoms},
Proposition~\ref{prop:depth_one_list} and
Lemmas~\ref{lem:transcendental}--\ref{lem:separation} follow
Theorem~\ref{th:depth_one}, and Proposition~\ref{prop:closed_orbit}, Definition~\ref{def:basis} and Propositions~\ref{prop:Gram_full} and~\ref{rem:full_library} follow Proposition~\ref{prop:single_orbit}.

\section{The library}\label{sec:prelim}

\subsection{The $\sigpi$-function class and its atoms}
\label{ssec:sigpi}%

A function $f$ on an open subset of $\R^n$ is a \emph{closed-form
function} (CFF)~\citep[cf.][Def.~3.2]{Carravetta2015} if it is a finite
composition of algebraic operations (sums, products, real powers) and
of the transcendental functions $\exp$, $\ln$, $\sin$, $\cos$,
$\arctan$; $\tan$, the hyperbolic functions, the inverse trigonometric functions and $c^x$ reduce to these. We consider autonomous systems
\begin{equation}\label{eq:system}
  \dot{x}_i = f_i(x_1, \ldots, x_n),
  \qquad i = 1,\ldots,n,
\end{equation}
whose components $f_i$ are CFFs. Every CFF is a finite composition of
atoms of six parametric families, sums, products and real constants
\extp{Proposition~\ref{prop:atoms}}; we take these atoms as the
building blocks of the library.

\begin{definition}[$\sigpi$-atoms]\label{def:atoms}
A \emph{$\sigpi$-atom} is a univariate function belonging to one of
the six families
$\mathcal{A} := \{\texttt{inv}, \texttt{pow}, \texttt{trig},
\texttt{exp}, \texttt{log}, \texttt{atan}\}$, with $\R_+ :=
(0,\infty)$: \texttt{inv}, $\mathrm{inv}(c, p) := (c + |x|^p)^{-1}$ ($c \in \R_+$, $p > 0$);
\texttt{pow}, $\mathrm{pow}_s(p) := \operatorname{sign}(x)\,|x|^p$
($p > 0$), $\mathrm{pow}_u(p) := x^p$ ($p \in \mathbb{N}$, $p \geq 2$)
and $\mathrm{id} := x$; \texttt{trig}, $\sin(cx + p)$ ($c \in \R_+$,
$p \in \{0, \pi/2\}$); \texttt{exp}, $\exp(cx)$ ($c \in \R \setminus
\{0\}$); \texttt{log}, $\ln(c + |x|^q)$ ($c \geq 0$, $q \in \{1,
2\}$); \texttt{atan}, $\arctan(cx)$ ($c \in \R_+$).
\end{definition}

The \emph{atom catalogue} $\cFc$ is the finite set of atoms obtained
by discretising the parameters of each family on a finite grid
$\Tgrid$; the grid of the experiments ($|\cFc| = 66$ atoms) is listed
in Table~\ref{tab:grid}; sign conventions and duplicates among
members are discussed
below.
Each atom is real-analytic on $\R$ or on each of the half-lines $x > 0$
and $x < 0$, and a composition of atoms is real-analytic wherever each
inner function takes values in a domain of analyticity of the next.
\begin{table}[t]
\centering
\caption{Parameter grid $\Tgrid$ of the experiments per atom family ($|\cFc| = 66$ atoms per state variable).}
\label{tab:grid}
\vspace{2.5pt}%
\small
\begin{tabular}{@{} l c l @{}}
\toprule
Family & \# & Values \\
\midrule
\texttt{atan} & 5  & $c \in \{0.5,\, 1,\, 2,\, 3,\, 5\}$ \\
\texttt{exp}  & 14 & $c \in \{\pm 3,\, \pm 2,\, \pm 1.5,\, \pm 1,\,
                       \pm 0.5,\, \pm 0.3,\, \pm 0.1\}$ \\
\texttt{inv}  & 20 & $(c, p) \in \{0.5, 1, 2, 4, 8\}
                       \times \{1,\, 1.5,\, 2,\, 3\}$ \\
\texttt{log}  & 6  & $\ln(c + |x|^q)$: $(c,q) = (0,1)$, $(1,1)$, and $(c,2)$ for
                       $c \in \{0.1,\, 0.5,\, 1,\, 2\}$ \\
\texttt{pow}  & 9  & $\{\mathrm{pow}_s(0.5, 1.5, 2, 2.5, 3),\,
                       \mathrm{pow}_u(2, 3, 4),\, \mathrm{id}\}$ \\
\texttt{trig} & 12 & $\sin(c x),\, \cos(c x)$ for
                       $c \in \{0.5,\, 1,\, 1.5,\, 2,\, 3,\, 5\}$ \\
\midrule
\textbf{Total} & \textbf{66} \\
\bottomrule
\end{tabular}
\end{table}

\phantomsection\label{app:library_proofs}%
\emph{Conventions on the atoms of Definition~\ref{def:atoms}.} Each
atom depends on a single variable and on at most two scalar
parameters. For \texttt{trig} and \texttt{atan}, restricting $c$ to
$\R_+$ loses no generality, the sign being absorbed by
the coefficient of the term; for \texttt{inv} and \texttt{log} the
sign restriction keeps the atom finite and real on its domain. The
identity atom $\mathrm{id}$ makes the products of
Definition~\ref{def:sigpi_lib} include the monomials $x_j x_l$;
duplicates such as $\mathrm{pow}_s(p) = \mathrm{pow}_u(p)$ for odd $p$
are not retained in the basis of Definition~\ref{def:basis}
(Proposition~\ref{prop:depth_one_list}).

\emph{Family domains.} In the proofs the atoms \texttt{inv},
\texttt{pow} and \texttt{log} are taken on $x > 0$ without the absolute
value; the members $(c + |x|^p)^{-1}$, $\mathrm{pow}_s(p)$ and
$\ln(c + |x|^q)$ of Definition~\ref{def:atoms} are their even or odd
extensions, real-analytic on each half-line. The
set $\mathcal{D}_0$ on which the library is built is that of
Definition~\ref{def:compatible_library}.

\begin{propositionE}[Completeness of the $\sigpi$-atoms]
\label{prop:atoms}
Every CFF can be expressed as a finite
composition of $\sigpi$-atoms,
products, sums and real constants.
\end{propositionE}

\begin{proof}
By induction on the construction of a CFF (Section~\ref{ssec:sigpi}).
The construction starts from the coordinates, and $x_j$ is the atom
$\mathrm{id}$ applied to a state variable.
Sums and products are operations of the statement, and real constants
enter as coefficients and as summands. Let $g$ be a function already
expressed. The power $g^0$ is the constant $1$. A real power $g^p$ with $g > 0$ is
$\mathrm{pow}_s(p)(g)$ if $p > 0$ and $\exp(p\,\ln g)$ if $p < 0$,
where $\exp(p\,\cdot)$ is an atom of the family \texttt{exp} and $\ln
g = \ln(0 + |g|)$ an atom of the family \texttt{log} applied to $g$.
An integer power of a function of any sign is $\mathrm{pow}_u(p)(g)$
for $p \geq 2$ and, for $p \leq -1$ and $g \neq 0$, the power $|p|$ of
the reciprocal $1/g = g\,\exp(-2\ln|g|)$. Finally $\exp g$, $\ln g$,
$\sin g$, $\cos g = \sin(g + \pi/2)$ and $\arctan g$ are atoms applied
to $g$.
\end{proof}

The functions enumerated from the atoms of $\cFc$ (Table~\ref{tab:grid}) are the following.
\begin{definition}[Enumerated catalogue]\label{def:sigpi_lib}
Fix $d_{\max}$ and the grid $\Tgrid$. The \emph{enumerated catalogue at
depth~$d$}, $\mathcal{E}_d$, is the finite list consisting of
(i)~the constant and linear terms $1, x_1, \ldots, x_n$;
(ii)~all compositions of at most~$d$ atoms of $\cFc$ applied to a
single state variable;
(iii)~all products $x_j\,\psi(x_l)$, $j, l \in \{1, \ldots, n\}$, where
$\psi$ is a composition of at most~$d$ atoms of $\cFc$ applied to $x_l$;
listed in a fixed order.
\end{definition}

\begin{definition}[Separable CFF system]\label{def:separable}
A CFF system is \emph{separable} if each $f_i$ is a finite sum of
terms of the four forms $c$, $c\,x_j$, $c\,\psi(x_l)$ and
$c\,x_j\,\psi(x_l)$, with $c \in \R$ and $\psi$ a finite composition
of $\sigpi$-atoms of a \emph{single} state variable $x_l$
(one state times one univariate composition per term).
\end{definition}

\subsection{Reachable set, compatible library and representability}
\label{ssec:compatible_library}

The library is built on a region of the state space, the one that the
solutions visit; this region decides which entries of the enumerated catalogue are
analytic where the data live.

\begin{definition}[Reachable set]\label{def:reachable}
Let the vector field $f$ of~\eqref{eq:system} be real-analytic on an
open set $\mathcal{O} \subseteq \R^n$, and let $\mathcal{X}_0 \subset
\mathcal{O}$ be a \emph{compact, connected} set of initial conditions
with non-empty interior (a closed box, in the experiments) such that
the solutions starting in $\mathcal{X}_0$ remain in $\mathcal{O}$ over
the integration horizon $[0, T]$. The \emph{reachable set}
$\Omega_{\mathrm{reach}} \subset \mathcal{O}$ is the set of states
visited by these solutions over $[0, T]$.
\end{definition}

The solutions are unique, $f$ being locally Lipschitz on
$\mathcal{O}$, and $\Omega_{\mathrm{reach}}$ is the image of the
compact connected set $\mathcal{X}_0 \times [0,T]$ under the continuous
flow map, hence compact and connected.

\begin{definition}[Compatible library]\label{def:compatible_library}
Given the compact connected reachable set $\Omega_{\mathrm{reach}}$
of Definition~\ref{def:reachable}, an entry $\psi \in \mathcal{E}_d$
(Definition~\ref{def:sigpi_lib}) is \emph{compatible with
$\Omega_{\mathrm{reach}}$} if $\psi$ is real-valued and real-analytic on
a connected open set $\mathcal{U}_\psi \subseteq \R^n$ containing
$\Omega_{\mathrm{reach}}$, taken maximal. From here on $\mathcal{D}_0$ denotes the
connected component containing $\Omega_{\mathrm{reach}}$ of the open
set $\bigcap_\psi \mathcal{U}_\psi$, $\psi$ ranging over the
compatible entries of $\mathcal{E}_{d_{\max}}$, and the \emph{compatible
library at depth~$d$} is the set of compatible entries of
$\mathcal{E}_d$.
\end{definition}

The compatible entries are exactly the entries of
$\mathcal{E}_{d_{\max}}$ that are real-analytic on $\mathcal{D}_0$, and
by the identity theorem the linear relations among them are the same
on every connected open subset of $\mathcal{D}_0$. For a pure composition
$\psi(x_j)$, or a
cross-term $x_l\,\psi(x_j)$, compatibility is equivalent to
real-analyticity of $\psi$ on an open interval containing $I_j :=
\{z_j : z \in \Omega_{\mathrm{reach}}\}$, a compact
interval; for instance $\ln|x_j|$ is compatible only when $0 \notin
I_j$.

For $d \geq 1$, $V_d$ is the span of the entries of
$\mathcal{E}_d$ that are real-valued and real-analytic on
$\mathcal{D}_0$, as functions on $\mathcal{D}_0$, and $V_0 :=
\Span\{1, x_1, \ldots, x_n\}$; for $d > d_{\max}$ the set
$\mathcal{D}_0$ is the same. The spaces are nested, $V_0 \subseteq
V_1 \subseteq \cdots$.

\begin{definition}[$\sigpi$-depth]
Let $f$ be a CFF, real-analytic on $\mathcal{D}_0$.
The \emph{$\sigpi$-depth of~$f$} is $d^*(f) := \min\{d \in \{0, 1, 2,
\ldots\} : f \in V_d\}$ (as functions on $\mathcal{D}_0$), with
$d^*(f) = +\infty$ if $f \notin V_d$ for every finite
$d$. The depth depends on the grid $\Tgrid$ and on $\mathcal{D}_0$,
hence on the initial conditions and on the horizon of the data.
\end{definition}

\phantomsection\label{ssec:completeness}%
By construction, the library represents the separable systems whose
chains have their parameters on the grid.
\begin{proposition}[Representability of separable systems]\label{cor:repr}
Let $\dot{x} = f(x)$ be a separable CFF system
(Definition~\ref{def:separable}) in which every composition $\psi$ is a
chain of at most $d$ atoms of $\cFc$, with $1 \leq d \leq d_{\max}$,
and every term is compatible with $\Omega_{\mathrm{reach}}$
(Definition~\ref{def:compatible_library}). Then $f_i \in V_d$ for
every $i$; in particular $d^*(f_i)$ does not exceed the length of the
longest chain of $f_i$.
\end{proposition}
\begin{proof}
By Definition~\ref{def:separable} each $f_i$ is a finite sum of terms
$c$, $c\,x_j$, $c\,\psi(x_l)$ and $c\,x_j\,\psi(x_l)$. The first two
are multiples of entries of type~(i) of $\mathcal{E}_d$
(Definition~\ref{def:sigpi_lib}); $\psi$ being a composition of at most
$d$ atoms of $\cFc$, $\psi(x_l)$ is an entry of type~(ii) and
$x_j\,\psi(x_l)$ one of type~(iii), a monomial $x_j x_l$ being the
entry $x_j\,\mathrm{id}(x_l)$. Since $d \leq d_{\max}$, each entry is
compatible with $\Omega_{\mathrm{reach}}$ by hypothesis, hence
real-analytic on $\mathcal{D}_0$ and an element of $V_d$, and so is
$f_i$. The same argument on the terms of one equation, with $d$ the
length of its longest chain, gives the bound on $d^*(f_i)$; an equation
without chains is affine and lies in $V_0$.
\end{proof}

Separability cannot be dropped: every column of the library is a
function of one variable or a product $x_j\,\psi(x_l)$, so the
operator $\partial_1^2\partial_2^2$ annihilates it, while
$\partial_1^2\partial_2^2\bigl(e^{x_1}\sin x_2\bigr) = -e^{x_1}\sin x_2
\neq 0$; the CFF $\exp(x_1)\sin(x_2)$ thus lies in no library span,
and Proposition~\ref{cor:repr} corrects Corollary~1 of the conference
version~\citep{PalomboCDC2026sigpi}, which omitted the separability
assumption.

\subsection{Linear relations at depth one}
\label{ssec:depth_one}\label{sec:library}%

At depth one the linear relations of the library can be determined
completely. In this subsection $\cFc$ is the set of the $66$ atoms of
the grid of the experiments (Table~\ref{tab:grid}). For an
interval $I \subset \R$ with non-empty interior, $\cFc_I$ is the set of
the atoms that are real-analytic on an open interval containing $I$,
and
\[
    \mathcal{U}_I := \{1,\ x\} \cup \{\varphi,\ x\,\varphi :
    \varphi \in \cFc_I\}
\]
is the list of the depth-one entries in one variable. If $0 \notin I$,
$\cFc_I = \cFc$ and $|\mathcal{U}_I| = 134$. If $0 \in I$, $\cFc_I$
consists of the $45$ atoms \texttt{atan}, \texttt{exp}, \texttt{trig},
$\mathrm{inv}(c, 2)$, $\ln(c + x^2)$, $\mathrm{pow}_s(3)$,
$\mathrm{pow}_u(2)$, $\mathrm{pow}_u(3)$, $\mathrm{pow}_u(4)$ and
$\mathrm{id}$, and $|\mathcal{U}_I| = 92$. A \emph{relation} on a list
of functions is a vector of coefficients of a linear combination that
vanishes identically.

The relations are of three kinds: a function that the list contains twice (such as $\mathrm{id}$ and $x$, or, for several variables, the product $x_l x_j$);
$x$ times a power equal to another power; and $x/(c + x) = 1 - c/(c + x)$ for the five atoms
$1/(c + |x|)$.

\begin{theorem}[Linear relations among the depth-one entries]\label{th:depth_one}
On the grid of the experiments, the relations among the depth-one
entries are spanned by finitely many algebraic identities, listed below
\extp{Proposition~\ref{prop:depth_one_list}}; no atom of the families
\texttt{trig}, \texttt{exp}, \texttt{log} and \texttt{atan}, alone or
multiplied by a state variable, enters them. More precisely:
\begin{enumerate}\sloppy
\item[(i)] if $I \subset (0, \infty)$, the relations on
$\mathcal{U}_I$ form a space of dimension $15$, and $\dim
\Span\,\mathcal{U}_I = 119$;
\item[(ii)] if $I \subset (-\infty, 0)$, the relations on
$\mathcal{U}_I$ are those of~(i) after the substitution $x \mapsto
-x$, that is, up to the signs of the coefficients, and $\dim \Span\,\mathcal{U}_I = 119$;
\item[(iii)] if $0 \in I$, the relations on $\mathcal{U}_I$ form a
space of dimension $6$, spanned by the relations of~(i) that involve
only atoms of $\cFc_I$, and $\dim \Span\,\mathcal{U}_I = 86$;
\item[(iv)] for $n$ state variables, let $I_j$ be the projection of
$\Omega_{\mathrm{reach}}$ on the $x_j$-axis, $m_j := |\cFc_{I_j}|$,
$r_j$ the dimension of the space of the relations given by (i)--(iii) for $I_j$, and $a_j$ the
dimension of $\Span\,\cFc_{I_j}$, so that $(m_j, r_j, a_j) = (66, 15,
64)$ if $0 \notin I_j$ and $(45, 6, 44)$ if $0 \in I_j$.
\end{enumerate}
With these,
\[
    \dim V_1 \;=\; 1 + \sum_{j=1}^{n} \bigl(1 + 2 m_j - r_j + (n - 1)\, a_j\bigr) - \binom{n}{2} .
\]
\end{theorem}

The dimension of $V_1$ is therefore known in closed form: it is $364$
for $n = 2$ and $736$ for $n = 3$ when no $I_j$ contains the origin,
and $258$ for $n = 2$ when both do. For one variable, the first statement of the theorem extends to other finite grids under conditions on them, with the algebraic relations and the dimensions recomputed
(end of this subsection).

\phantomsection\label{app:depth_one_proofs}%
The proof of Theorem~\ref{th:depth_one} and
Proposition~\ref{prop:depth_one_list} has three parts. Lemma~\ref{lem:transcendental} shows that a
relation involves only the algebraic entries, Lemma~\ref{lem:algebraic} settles these by a
partial-fraction argument, confirmed by an exact computation, and Lemma~\ref{lem:separation} reduces
several variables to one. The first lemma rests on the theorem
of Kolchin and Ostrowski on the algebraic independence of primitives
and exponentials~\citep{Ostrowski1946Relations}, in the form
of~\citet[Section~2, p.~1156]{Kolchin1968Algebraic}:
\emph{let $F \subset E$ be differential fields of characteristic zero
with the same field of constants $C$, and let
$y_1, \ldots, y_p \in E$ and $e_1, \ldots, e_q \in E \setminus \{0\}$
satisfy $y_i' \in F$ and $e_j'/e_j \in F$; then either $y_1, \ldots,
y_p, e_1, \ldots, e_q$ are algebraically independent over $F$, or
$\sum_i c_i y_i \in F$ for some $(c_i) \in C^p \setminus \{0\}$, or
$\prod_j e_j^{r_j} \in F$ for some $(r_j) \in \mathbb{Z}^q \setminus
\{0\}$.}

\begin{propositionE}[The relations at depth one]\label{prop:depth_one_list}
On the grid of the experiments the relations of Theorem~\ref{th:depth_one}
are spanned by the following identities.
\begin{enumerate}\sloppy
\item[(i)] If $I \subset (0, \infty)$, on $\mathcal{U}_I$:
\[
\begin{array}{@{}l@{\qquad}l@{\qquad}l@{}}
 \mathrm{id} = x, & \mathrm{pow}_s(2) = \mathrm{pow}_u(2), & \mathrm{pow}_s(3) = \mathrm{pow}_u(3), \\[2pt]
 x\,\mathrm{id} = \mathrm{pow}_u(2), & x\,\mathrm{pow}_s(2) = \mathrm{pow}_u(3), & x\,\mathrm{pow}_u(2) = \mathrm{pow}_u(3), \\[2pt]
 x\,\mathrm{pow}_s(3) = \mathrm{pow}_u(4), & x\,\mathrm{pow}_u(3) = \mathrm{pow}_u(4), & x\,\mathrm{pow}_s(0.5) = \mathrm{pow}_s(1.5), \\[2pt]
 x\,\mathrm{pow}_s(1.5) = \mathrm{pow}_s(2.5), &
 \multicolumn{2}{@{}l@{}}{x\,\mathrm{inv}(c,1) + c\,\mathrm{inv}(c,1) = 1, \quad c \in \{0.5,\ 1,\ 2,\ 4,\ 8\}.}
\end{array}
\]
\item[(ii)] If $I \subset (-\infty, 0)$, on $\mathcal{U}_I$: the
identities of~(i) after the substitution $x \mapsto
-x$, that is the same list, with $\mathrm{pow}_s(2) = -\mathrm{pow}_u(2)$,
$x\,\mathrm{pow}_s(2) = -\mathrm{pow}_u(3)$, $x\,\mathrm{pow}_s(0.5) =
-\mathrm{pow}_s(1.5)$, $x\,\mathrm{pow}_s(1.5) = -\mathrm{pow}_s(2.5)$
and $x\,\mathrm{inv}(c,1) - c\,\mathrm{inv}(c,1) = -1$ in place of the
corresponding lines.
\item[(iii)] If $0 \in I$, on $\mathcal{U}_I$: the identities of~(i)
that involve only atoms of $\cFc_I$, $\mathrm{id} = x$, $\mathrm{pow}_s(3) =
\mathrm{pow}_u(3)$, $x\,\mathrm{id} = \mathrm{pow}_u(2)$,
$x\,\mathrm{pow}_u(2) = \mathrm{pow}_u(3)$, $x\,\mathrm{pow}_s(3) =
\mathrm{pow}_u(4)$ and $x\,\mathrm{pow}_u(3) = \mathrm{pow}_u(4)$.
\item[(iv)] For $n$ state variables, among the compatible entries of
$\mathcal{E}_1$ on $\mathcal{D}_0$, with $I_j$ the projection of
$\Omega_{\mathrm{reach}}$ on the $x_j$-axis: the identities of
(i)--(iii) in each variable, their
consequences $x_l\,\mathrm{pow}_s(p)(x_j) = \pm\, x_l\,
\mathrm{pow}_u(p)(x_j)$, $l \neq j$, and $x_l\,\mathrm{id}(x_j) =
x_j\,\mathrm{id}(x_l)$, $j < l$.
\end{enumerate}
\end{propositionE}

\begin{lemmaE}[The transcendental entries carry no relation]\label{lem:transcendental}
Let $I \subset (0, \infty)$. In every relation on $\mathcal{U}_I$ the
coefficients of $\varphi$ and of $x\,\varphi$ are zero for every atom
$\varphi$ of the families \texttt{atan}, \texttt{exp}, \texttt{log}
and \texttt{trig}.
\end{lemmaE}

\begin{proof}
Let $\Omega := \{z \in \mathbb{C} : \operatorname{Re} z > 0\}$, let $E$
be the field of the meromorphic functions on $\Omega$ with the
derivation $d/dz$, let $s := \sqrt{z}$ be the principal branch, and $F
:= \mathbb{C}(s) \subset E$. Since $s' = 1/(2s)$, $F$ is a
differential subfield; the constants of $E$ and of $F$ are
$\mathbb{C}$, $\Omega$ being connected. On $(0, \infty)$ every element
of $\mathcal{U}_I$ is the restriction of an element of $E$: the atoms
of the families \texttt{pow} and \texttt{inv} are rational functions
of $s$, so they and their products by $z = s^2$ belong to $F$, and for
the others we set
\begin{align*}
 & e_1 := e^{z/10}, \qquad e_2 := e^{iz/2}, \\
 & y_1 := \ln z, \quad y_2 := \ln(1 + z), \quad
   y_{2+k} := \ln(c_k + z^2),\ c_k \in \{0.1,\ 0.5,\ 1,\ 2\}, \\
 & y_{6+k} := \arctan(b_k z),\ b_k \in \{0.5,\ 1,\ 2,\ 3,\ 5\},
\end{align*}
with the branches that are real on $(0, \infty)$; they are holomorphic
on $\Omega$, which is simply connected and contains none of the points
$0$, $-1$, $\pm i\sqrt{c_k}$, $\pm i/b_k$. Then $e_j'/e_j \in
\mathbb{C} \subset F$ and $y_i' \in \mathbb{C}(z) \subset F$, and
\[
    e^{cz} = e_1^{10c}, \qquad
    \sin(cz) = \tfrac{1}{2i}\bigl(e_2^{2c} - e_2^{-2c}\bigr), \qquad
    \cos(cz) = \tfrac12\bigl(e_2^{2c} + e_2^{-2c}\bigr),
\]
where $10c \in A_e := \{\pm1, \pm3, \pm5, \pm10, \pm15, \pm20,
\pm30\}$ for the grid of \texttt{exp} and $2c \in A_t := \{1, 2, 3, 4,
6, 10\}$ for that of \texttt{trig}.

\emph{No power product of $e_1, e_2$ is in $F$.} For $(a, b) \in
\mathbb{Z}^2 \setminus \{0\}$, $e_1^a e_2^b = e^{\lambda z}$ with
$\lambda = a/10 + ib/2 \neq 0$. If $e^{\lambda z} = R(s)$ with $R \in
\mathbb{C}(s)$, the logarithmic derivative gives $\lambda =
R_s/(2sR)$, that is $R_s/R = 2\lambda s$; but $R_s/R$ is a sum of terms
$m/(s - s_0)$ over the zeros and poles of $R$ and tends to zero at
infinity.

\emph{No combination of the $y_i$ is in $F$.} Let $\sum_i c_i y_i =
R(s)$ with $R \in \mathbb{C}(s)$. Differentiating,
\[
    \sum_i c_i\,y_i'(z) \;=\; \sum_{\beta \in B}
    \frac{\rho_\beta}{z - \beta} \;=\; \frac{R_s(s)}{2s},
\]
where $B$ is the set of the points $0$, $-1$, $\pm i\sqrt{c_k}$, $\pm
i/b_k$, and, from $y_{2+k}' = (z - i\sqrt{c_k})^{-1} + (z +
i\sqrt{c_k})^{-1}$ and $y_{6+k}' = \tfrac{1}{2i}\bigl((z - i/b_k)^{-1}
- (z + i/b_k)^{-1}\bigr)$, the residues are $\rho_0 = c_1$,
$\rho_{-1} = c_2$, $\rho_{\pm i\sqrt{c_k}} = c_{2+k}$ for $c_k \neq
1$, $\rho_{\pm i/b_k} = \pm c_{6+k}/(2i)$ for $b_k \neq 1$, and
$\rho_{\pm i} = c_L \pm c_A/(2i)$, where $c_L$ and $c_A$ are the
coefficients of $\ln(1 + z^2)$ and of $\arctan z$; the values
$\sqrt{c_k}$ and $1/b_k$ have no other coincidence. With $z = s^2$,
\[
    R_s(s) \;=\; \frac{2\rho_0}{s} + \sum_{\beta \in B \setminus \{0\}}
    \rho_\beta \Bigl( \frac{1}{s - \sigma_\beta} +
    \frac{1}{s + \sigma_\beta} \Bigr), \qquad \sigma_\beta^2 = \beta ,
\]
and the points $0$, $\pm\sigma_\beta$ are distinct. The derivative of
a rational function has residue zero at each of its poles, so every
$\rho_\beta$ is zero, and all the $c_i$ are zero.

By the theorem of Kolchin and Ostrowski, $e_1$, $e_2$, $y_1, \ldots,
y_{11}$ are algebraically independent over $F$. Hence the functions
$1$, $e_1^{a}$ ($a \in A_e$), $e_2^{\pm b}$ ($b \in A_t$) and $y_1,
\ldots, y_{11}$, which after multiplication by $e_1^{30} e_2^{10}$ are
distinct monomials in $e_1, e_2, y_1, \ldots, y_{11}$, are linearly
independent over $F$. A relation on $\mathcal{U}_I$ holds on $I$,
hence on $\Omega$ by the identity theorem, and reads
\[
    \Bigl(\sum_{u\ \mathrm{algebraic}} \lambda_u\,u\Bigr)\cdot 1
    + \sum_{a \in A_e} (\lambda_a + \lambda_a' z)\,e_1^{a}
    + \sum_{b \in A_t} \bigl(\kappa_b^+\,e_2^{b} + \kappa_b^-\,
      e_2^{-b}\bigr)
    + \sum_{i=1}^{11} (\nu_i + \nu_i' z)\,y_i \;=\; 0 ,
\]
where $\lambda_a, \lambda_a'$ are the coefficients of $e^{cz}$ and $z
e^{cz}$, $\nu_i, \nu_i'$ those of $y_i$ and $z y_i$, and, with
$\alpha, \alpha'$ and $\beta, \beta'$ the coefficients of $\sin$, $z
\sin$ and of $\cos$, $z \cos$ at the frequency $c = b/2$, $\kappa_b^\pm
= \pm\tfrac{1}{2i}(\alpha + \alpha' z) + \tfrac12(\beta + \beta' z)$.
All the brackets are elements of $F$, hence zero: $\lambda_a =
\lambda_a' = 0$, $\nu_i = \nu_i' = 0$, and from $\kappa_b^+ =
\kappa_b^- = 0$, $\alpha = \alpha' = \beta = \beta' = 0$.
\end{proof}

\begin{lemmaE}[The algebraic entries]\label{lem:algebraic}
Let $I \subset (0, \infty)$. The relations on the $60$ functions $1$,
$x$, $\varphi$, $x\,\varphi$, with $\varphi$ in the families
\texttt{pow} and \texttt{inv}, form a space of dimension $15$, spanned
by the relations listed in Proposition~\ref{prop:depth_one_list}(i).
\end{lemmaE}

\begin{proof}
Put $s = \sqrt{x}$. The $20$ functions $1$, $x$, $\varphi$,
$x\,\varphi$ with $\varphi$ in the family \texttt{pow} are monomials
$s^k$ with $k \in \{0, 1, \ldots, 8, 10\}$, and $\mathrm{inv}(c, p) =
1/(c + s^{q})$ with $q = 2p \in \{2, 3, 4, 6\}$. Each of the $15$
relations of the statement is an identity, by inspection, and its
first entry appears in no other of them: the $15$ relations are
linearly independent, and they express their first entries through
the other $45$ functions. These are the ten monomials $s^k$, $k \in
\{0, 1, \ldots, 8, 10\}$, each written once ($1$,
$\mathrm{pow}_s(0.5)$, $x$, $\mathrm{pow}_s(1.5)$, $\mathrm{pow}_u(2)$,
$\mathrm{pow}_s(2.5)$, $\mathrm{pow}_u(3)$, $x\,\mathrm{pow}_s(2.5)$,
$\mathrm{pow}_u(4)$, $x\,\mathrm{pow}_u(4)$), the $20$ functions $1/(c
+ s^q)$ and the $15$ functions $s^2/(c + s^q)$ with $q \in \{3, 4,
6\}$. It is enough to prove that the $45$ are linearly independent:
the space of the relations has then dimension $60 - 45 = 15$.

Let $c + s^q$ and $c' + s^{q'}$ be two different denominators with a
common complex root $\zeta$. Then $|\zeta|^q = c$, $|\zeta|^{q'} =
c'$, and $q\arg\zeta$ and $q'\arg\zeta$ are odd multiples of $\pi$, so
that $q'k = qk'$ with $k$ and $k'$ odd: $q$ and $q'$ contain the same
power of $2$. If $q = q'$ then $c = c'$; otherwise $\{q, q'\} = \{2,
6\}$ and, with $q = 2$, $c' = c^3$, which on the grid means $c \in
\{1, 2\}$. In these two cases $c^3 + s^6 = (c + s^2)(s^4 - c s^2 +
c^2)$, and the second factor equals $3c^2$ at the roots of $c + s^2$.
Hence every denominator with $q \geq 3$ has at least three roots that
are roots of no other denominator.

Suppose now that a combination of the $45$ functions vanishes on $I$,
hence as a rational function of $s$:
\[
    P(s) + \sum_{c,\,q} \frac{a_{c,q} + b_{c,q}\,s^2}{c + s^q} = 0 ,
    \qquad b_{c,2} = 0 ,
\]
with $P$ a combination of the ten monomials. At a root $\zeta$ of $c +
s^q$ that is a root of no other denominator all the other terms are
finite, so $a_{c,q} + b_{c,q}\,\zeta^2 = 0$. For $q \geq 3$ this
happens at three distinct values of $\zeta$ at least, and a polynomial
of degree at most two in $s$ with three roots is zero: $a_{c,q} =
b_{c,q} = 0$. The denominators $c + s^2$ then share no root with the
terms that are left, and $a_{c,2} = 0$. What remains is $P = 0$, a
combination of distinct powers of $s$, whose coefficients are
therefore zero.

The dimension is confirmed by an exact computation (script
\texttt{campaigns/E-49/e49\_algebraic.py} and output in the code
repository, Appendix~\ref{sec:code}). The matrix of the values of the
$60$ functions at $90$ of the points $s = 1, 2, \ldots, 120$, drawn by
the script with a fixed seed, has rank $45$ modulo the prime $2^{61} -
1$. The values are rational numbers whose denominators divide $2c +
2s^{2p} \leq 16 + 2 \cdot 120^{6} < 2^{61} - 1$, so they have a
residue modulo the prime, and a minor that is not zero modulo the
prime is not zero: the rank over the rationals is at least $45$. The
$15$ relations vanish in exact rational arithmetic at the $120$
points; multiplied by the product of the $20$ denominators, of degree
$5\,(2 + 3 + 4 + 6) = 75$, a combination of the $60$ functions is a
polynomial in $s$ of degree at most $85$, which vanishes identically
if it vanishes at $86$ points.
\end{proof}

\begin{lemmaE}[Separation of the variables]\label{lem:separation}
Let $J_1, \ldots, J_n$ be open intervals and, for each $j$, let $A_j$
be a finite-dimensional space of real-analytic functions on $J_j$
whose only affine elements are the multiples of $x_j$. Suppose that
on $J_1 \times \cdots \times J_n$
\[
    \sum_{j=1}^{n} u_j(x_j) + \sum_{j=1}^{n} \sum_{l \neq j}
    x_l\,a_{jl}(x_j) + c_0 + \sum_{l=1}^{n} c_l x_l \;=\; 0 ,
\]
with $a_{jl} \in A_j$ and $u_j$ real-analytic on $J_j$. Then $a_{jl} =
\kappa_{jl}\,x_j$ with $\kappa_{jl} = -\kappa_{lj}$, and $u_j(x_j) +
c_j x_j$ is constant for every $j$, the constants adding up to $-c_0$.
\end{lemmaE}

\begin{proof}
For $l \neq j$, applying $\partial^2/\partial x_l \partial x_j$ leaves
$a_{jl}'(x_j) + a_{lj}'(x_l) = 0$: the two terms depend on different
variables, so both are constant, $a_{jl}' = \kappa_{jl} =
-\kappa_{lj}$. Thus $a_{jl}$ is affine, and by hypothesis $a_{jl} =
\kappa_{jl}\,x_j$. The mixed products cancel in pairs, $x_l
\kappa_{jl} x_j + x_j \kappa_{lj} x_l = 0$, and what remains is a sum
of functions of one variable each, $\sum_j (u_j(x_j) + c_j x_j) + c_0
= 0$, which forces every term to be constant.
\end{proof}

\begin{proof}[Proof of Proposition~\ref{prop:depth_one_list} and of Theorem~\ref{th:depth_one}]
We prove the proposition, part by part.
\emph{(i)} Lemma~\ref{lem:transcendental} and
Lemma~\ref{lem:algebraic}.

\emph{(ii)} For $I \subset (-\infty, 0)$ put $t = -x \in -I \subset
(0, \infty)$. The grids of \texttt{exp} and of the phases are
symmetric, and as functions of $t$ the elements of $\mathcal{U}_I$ are,
up to the sign, those of $\mathcal{U}_{-I}$: $\arctan(cx) =
-\arctan(ct)$, $e^{cx} = e^{-ct}$, $\sin(cx) = -\sin(ct)$, $\cos(cx) =
\cos(ct)$, \texttt{inv} and \texttt{log} depend on $|x| = t$,
$\mathrm{pow}_s(p)(x) = -t^p$, $\mathrm{pow}_u(p)(x) = (-1)^p t^p$,
and the product by $x$ is the product by $-t$. The relations
correspond, with the signs of the statement.

\emph{(iii)} Let $0 \in I$. The elements of $\mathcal{U}_I$ are
real-analytic on an open interval $\tilde I \supseteq I$, and a
relation on $I$ holds on $\tilde I \cap (0, \infty)$; it is therefore
a relation of~(i) with zero coefficients on the entries built on the
$21$ atoms outside $\cFc_I$. Of the $15$ relations of~(i), nine
contain an entry of this kind that appears in no other relation
($\mathrm{pow}_s(2)$, $x\,\mathrm{pow}_s(2)$, $x\,\mathrm{pow}_s(0.5)$,
$x\,\mathrm{pow}_s(1.5)$ and the five $x\,\mathrm{inv}(c, 1)$), so
their coefficients are zero, and the relation is a combination of the
other six. Conversely these six are identities between polynomials and
hold on $\R$.

\emph{(iv)} A relation among the compatible entries of $\mathcal{E}_1$
holds on $\mathcal{D}_0$, in particular on an open box $J_1 \times
\cdots \times J_n \subseteq \mathcal{D}_0$, with $J_j$ contained in an
open interval on which the atoms of $\cFc_{I_j}$ are real-analytic. It
has the form of Lemma~\ref{lem:separation}, with $u_j \in
\Span(\mathcal{U}_{I_j} \setminus \{1, x_j\})$ collecting the entries
$\varphi(x_j)$ and $x_j\,\varphi(x_j)$, and $a_{jl} \in A_j :=
\Span\,\cFc_{I_j}$ collecting the entries $x_l\,\varphi(x_j)$. By
(i)--(iii) the relations on $\{1, x_j\} \cup \cFc_{I_j}$ are spanned by
$\mathrm{id} = x_j$ and by the equalities between $\mathrm{pow}_s$ and
$\mathrm{pow}_u$, each of the other relations containing a product
$x_j\,\varphi$ that appears in no other; so the only affine elements
of $A_j$ are the multiples of $x_j$, and $a_j = \dim A_j = m_j - 2$ if
$0 \notin I_j$, $m_j - 1$ if $0 \in I_j$. Lemma~\ref{lem:separation}
then gives the three kinds of relations of the statement: those among
the entries $x_l\,\varphi(x_j)$ that express $a_{jl} = \kappa_{jl}
x_j$, which are the equalities between powers and the relation
$x_l\,\mathrm{id}(x_j) = x_j\,\mathrm{id}(x_l)$; and, for each $j$, a
relation on $\mathcal{U}_{I_j}$. For the dimension, the functions of
$x_j$ alone span a space of dimension $2 + 2m_j - r_j$ that contains
the constants, the products $x_l\,\varphi(x_j)$ with $l \neq j$ span,
for each of the $n - 1$ values of $l$, a space of dimension $a_j$, and
the only relations between these spaces are the $\binom{n}{2}$
identities $x_l\,\mathrm{id}(x_j) = x_j\,\mathrm{id}(x_l)$.

Theorem~\ref{th:depth_one} follows. The relations are spanned by the
identities of the proposition, which are algebraic, and no atom of the
families \texttt{trig}, \texttt{exp}, \texttt{log} and \texttt{atan}
occurs in them, alone or multiplied by a state variable. The space of
the relations has dimension $15$ in~(i) by Lemma~\ref{lem:algebraic},
the same in~(ii), where the relations correspond to those of~(i), and
$6$ in~(iii), the six relations being among the $15$ independent ones
of~(i); with $|\mathcal{U}_I| = 134$ and $92$, the spans have dimensions
$119$ and $86$. In~(iv), adding the dimensions above, the constants
counted once, gives the formula of the theorem.
\end{proof}

\emph{Other grids.} The grid enters the proof in three places. For one variable, the first statement of the theorem holds, with the list of Lemma~\ref{lem:algebraic} recomputed, for every finite grid with exponents $p, q \in \tfrac{1}{m}\mathbb{Z}$
such that: (a)~the exponents of \texttt{exp} are distinct and non-zero
and the frequencies of \texttt{trig} are distinct and positive, so that
$e^{cz}$ and $e^{\pm icz}$ are distinct monomials in the exponentials of
a basis of the group generated by the exponents, no power product of
which is algebraic; (b)~the atoms of \texttt{log} and \texttt{atan} are
linearly independent modulo $\mathbb{C}(z^{1/m})$, that is, the residue
vectors of the differentials $y'\,dz$, written in the variable
$z^{1/m}$, are linearly independent; (c)~the relations among the atoms
of \texttt{pow} and \texttt{inv} and their products by $x$ are computed
as in Lemma~\ref{lem:algebraic}. Part~(ii) of
Proposition~\ref{prop:depth_one_list} also uses the symmetry of the
grids of \texttt{exp} and of the phases; without it the relations on a
negative interval are those of the reflected grid, for which (a) and
(b) hold as well. The dimensions in (i)--(iv) are recomputed for each grid: steps (iii) and (iv) of the proof use entries that appear in one relation only, and the term $\binom{n}{2}$ uses the identity as an atom.

At depth $d \geq 2$ the entries are towers of exponentials and
logarithms of height up to $d$, with several thousand composition
types per variable, and the classification of their linear relations
is open; some of these relations are listed in
\extt{Appendix~\ref{ssec:identities}}.

\section{Excitation}
\label{sec:excitation}

A family of functions of the state is \emph{excited} by the data when
its Gram matrix on the samples is positive-definite in the limit, so
that least squares on that family is well posed for large
samples. This section
says when this holds for a family of analytic functions, with independent initial conditions and on a single orbit.

\subsection{Sampling regime}
\label{ssec:structural}\label{ssec:PE}

\renewcommand{\theassumption}{A1}
\begin{assumption}[Sampling regime]\label{ass:sampling}
With $\mathcal{X}_0$, $T$ and $\Omega_{\mathrm{reach}}$ as in
Definition~\ref{def:reachable}, the data consist of $N$ trajectories
of~\eqref{eq:system} with initial
conditions $x_0^{(1)}, \ldots, x_0^{(N)}$ drawn independently from a
probability density $\rho_0$ on $\mathcal{X}_0$ with $\rho_0 \geq c_0
> 0$ on $\mathcal{X}_0$, each sampled at the same $K$ instants $0 \leq
t_1 < \cdots < t_K \leq T$: $x^{(j,k)} := \Psi_{t_k}(x_0^{(j)})$, with
$\Psi_t$ the flow of~\eqref{eq:system}, so that $M = NK$. The same
samples are written $x^{(k)}$, $k = 1, \ldots, M$, when the trajectory
index is not needed. The asymptotics $M \to \infty$ are taken with $K$
fixed and $N \to \infty$.
\end{assumption}

\begin{definition}[Occupation measure]\label{def:occupation}
The \emph{limiting occupation measure} of the state samples is
$\muinf := \tfrac{1}{K}\sum_{k=1}^{K}
(\Psi_{t_k})_{\#}\,\rho_0$,
a probability measure on $\Omega_{\mathrm{reach}}$, with $(\Psi_{t})_{\#}\,\rho_0$ the law of $\Psi_{t}(x_0)$ for $x_0$ of density $\rho_0$. We write $\inner{g}{h}_{\muinf} = \int g
h \, d\muinf$ and $\Ltwo{\muinf}$ for the associated Hilbert space.
\end{definition}

\begin{lemma}[Law of large numbers in the sampling regime]\label{lem:sampling}
Under Assumption~\ref{ass:sampling}, for
every pair of functions $g, h$ continuous on $\Omega_{\mathrm{reach}}$, in
particular for compatible entries, almost surely
\[
    \frac{1}{M}\sum_{k=1}^{M} g(x^{(k)})\,h(x^{(k)})
    \;\to\; \inner{g}{h}_{\muinf} .
\]
\end{lemma}
\begin{proof}
With $K$ fixed and $M = NK$, the sum groups by trajectory,
the left-hand side of the claim being $\tfrac{1}{N}\sum_{j=1}^{N}
Z_j$ with
\[
    Z_j := \frac{1}{K}\sum_{k=1}^{K} (g h)\bigl(\Psi_{t_k}(x_0^{(j)})\bigr) ,
\]
and $Z_1, \ldots, Z_N$ are independent and identically distributed,
bounded because $g$ and $h$ are continuous on the compact
$\Omega_{\mathrm{reach}}$, with mean $\inner{g}{h}_{\muinf}$ by the
definition of $\muinf$; the strong law of large numbers applies.
\end{proof}

\subsection{Excitation of an analytic family}
\label{ssec:excitation}

\begin{proposition}[Excitation of an analytic family]\label{prop:excitation}
Let $\mathcal{D} \subseteq \R^n$ be open and connected, let $g_1,
\ldots, g_r$ be real-analytic on $\mathcal{D}$, and let $\mu$ be a
finite Borel measure whose support $S$ is a compact subset of
$\mathcal{D}$. Let $\Sigma \in \R^{r \times r}$ be the Gram matrix of
$g_1, \ldots, g_r$ in $\Ltwo{\mu}$.
\begin{enumerate}\sloppy
\item[(a)] $\Sigma$ is positive-definite if and only if the
restrictions of $g_1, \ldots, g_r$ to $S$ are linearly independent,
that is, if no combination $\sum_k v_k g_k$ with $v \neq 0$ vanishes
on $S$.
\item[(b)] If $S$ is not contained in the zero set of any non-zero
real-analytic function on $\mathcal{D}$, in particular if $S$ has
non-empty interior, then $\Sigma$ is positive-definite if and only if
$g_1, \ldots, g_r$ are linearly independent on $\mathcal{D}$.
\item[(c)] Under Assumption~\ref{ass:sampling}, the support of
$\muinf$ contains the non-empty open set $U_0 := \bigcup_{k=1}^{K}
\Psi_{t_k}(\mathcal{X}_0^\circ)$. Hence, for $\mu = \muinf$ and
$\mathcal{D} \supseteq \Omega_{\mathrm{reach}}$, part~(b) applies, and
the empirical Gram matrix $\tfrac{1}{M}\sum_{k=1}^{M}
g(x^{(k)})\,g(x^{(k)})^\top$, $g := (g_1, \ldots, g_r)^\top$,
converges to $\Sigma$ almost surely.
\end{enumerate}
\end{proposition}

\begin{proof}
\emph{(a).} For $v \in \R^r$ and $g_v := \sum_k v_k g_k$, $v^\top
\Sigma v = \int g_v^2 \, d\mu \geq 0$. If $g_v$ vanishes on $S$ the
integral is zero, $\mu$ being carried by $S$. Conversely, if the
integral is zero, the open set $\{g_v \neq 0\}$ has $\mu$-measure zero,
hence does not meet the support: $g_v = 0$ on $S$. So $v^\top \Sigma v
= 0$ if and only if $g_v$ vanishes on $S$.

\emph{(b).} If the family is linearly dependent on $\mathcal{D}$,
some $g_v$ with $v \neq 0$ vanishes on $\mathcal{D}$, hence on $S$, and
$\Sigma$ is singular by~(a). If it is linearly independent, every $g_v$
with $v \neq 0$ is a non-zero real-analytic function on $\mathcal{D}$,
which by hypothesis does not vanish on $S$, and $\Sigma$ is
positive-definite by~(a). If $S$ has non-empty interior the hypothesis
holds: a real-analytic function that vanishes on a non-empty open
subset of the connected open set $\mathcal{D}$ vanishes on
$\mathcal{D}$~\citep{KrantzParks2002Primer}.

\emph{(c).} The measure $\muinf$ is carried by the compact set
$\Omega_{\mathrm{reach}}$. Fix $k$ and $y = \Psi_{t_k}(x)$ with $x \in
\mathcal{X}_0^\circ$, and let $V$ be an open neighbourhood of $y$. By
continuity of $\Psi_{t_k}$, the set $\{x' \in \mathcal{X}_0^\circ :
\Psi_{t_k}(x') \in V\}$ is an open neighbourhood of $x$, of positive
probability under $\rho_0$, so $\muinf(V) > 0$: $y$ belongs to the
support. The set $\Psi_{t_k}(\mathcal{X}_0^\circ)$ is open, being the
set of the points $y$ in the open domain of $\Psi_{-t_k}$ with
$\Psi_{-t_k}(y) \in \mathcal{X}_0^\circ$. The convergence is
Lemma~\ref{lem:sampling} applied to each pair $(g_k, g_l)$.
\end{proof}

The mechanism is known in other regimes: for
analytic features along one trajectory of a discrete-time system
driven by noise and inputs~\citep{Musavi2024Identification}, for
dictionaries none of whose non-trivial combinations vanishes on a set
of positive measure for the sampling
measure~\citep{KordaMezic2018Convergence}, for monomials on attractors
of Hausdorff dimension greater than two~\citep{TranWard2017Exact}, and for
Legendre polynomials from random initial conditions and short
bursts~\citep{SchaefferTranWard2018Extracting}. Part~(c) states it in
the regime of Assumption~\ref{ass:sampling}, where the randomness is in
the initial conditions of an autonomous system and only the support of
$\muinf$ enters, not its density.

\begin{corollary}[Candidate-level excitation]\label{cor:Gram_PD}
Let Assumption~\ref{ass:sampling} hold and let $e \in
\mathcal{E}_{d_{\max}}$ be an entry compatible with
$\Omega_{\mathrm{reach}}$ (Definition~\ref{def:compatible_library})
and not an affine function on $\mathcal{D}_0$. Then the Gram matrix
$\Sigma_e^\infty \in \R^{(n+2) \times (n+2)}$ of $\{1, x_1, \ldots,
x_n, e\}$ in $\Ltwo{\muinf}$ is positive-definite, and the empirical
Gram matrix of the candidate design, $\tfrac{1}{M}[\bm{1}_M \mid \bm X \mid e(\bm X)]^\top[\bm{1}_M \mid \bm X \mid e(\bm X)]$ with $\bm X \in \R^{M \times n}$ the matrix whose rows are the samples, converges to
it almost surely.
\end{corollary}

\begin{proof}
The functions $1, x_1, \ldots, x_n$ are linearly independent on
$\mathcal{D}_0$ and $e$ is not in their span, so the $n + 2$ functions
are linearly independent on $\mathcal{D}_0$, and
Proposition~\ref{prop:excitation}(b)--(c) applies with $\mathcal{D} =
\mathcal{D}_0$.
\end{proof}

Corollary~\ref{cor:Gram_PD} is an asymptotic form of persistency of
excitation~\citep{Ljung1999,Padoan2017Persistence} for one candidate
at a time. For one candidate the least eigenvalue is at most the squared $\Ltwo{\muinf}$ distance of the entry from the affine functions, the quantity that enters the signal-to-noise
condition and the rates of Theorem~\ref{th:D2B}.\ Indeed, the Rayleigh quotient of the Gram matrix at the coefficient vector of the entry minus its affine projection is this squared distance divided by the squared norm of that vector, and this norm is at least one (the columns are not normalised).
\begin{proposition}[Finite samples]\label{rem:finite_sample}
Let Assumption~\ref{ass:sampling} hold, and let $g_1, \ldots, g_r$ be
real-analytic and linearly independent on a connected open set
$\mathcal{D} \supseteq \Omega_{\mathrm{reach}}$. Then for every $N
\geq r$ the empirical Gram matrix of
Proposition~\ref{prop:excitation}(c) is positive-definite with
probability one.
\end{proposition}
\begin{proof}\phantomsection\label{app:excitation_proofs}%
This is the observation
of~\citet{KordaMezic2018Convergence} for independent samples, extended
to independent trajectories. Indeed, $f$ being real-analytic, the
flow $(t, x) \mapsto \Psi_t(x)$ is real-analytic in a neighbourhood of
$(0, y)$ for every $y \in \mathcal{O}$, by
\citet[Theorem~4.2]{Teschl2012ODE} applied to the holomorphic
extension of $f$. If $t_1 = 0$, $\Psi_{t_1}$ is the identity; otherwise, for $x_0 \in \mathcal{X}_0$ the orbit segment
$\{\Psi_t(x_0) : 0 \leq t \leq t_1\}$ is compact, so there is $m$ such
that $\Psi_{t_1/m}$ is real-analytic near each of its points; by the
group property $\Psi_{t_1}$ is the composition of $m$ copies of
$\Psi_{t_1/m}$, hence real-analytic near $x_0$. In both cases $\Psi_{t_1}$ is
real-analytic on a connected open neighbourhood $W$ of $\mathcal{X}_0$,
which can be taken so small that $\Psi_{t_1}(W) \subseteq \mathcal{D}$,
and the functions
$h_k := g_k \circ \Psi_{t_1}$ are real-analytic on $W$; they are
linearly independent there, since a combination that vanishes on $W$
gives a combination of the $g_k$ that vanishes on the open set
$\Psi_{t_1}(W)$, hence on $\mathcal{D}$. The vectors $(h_1(z), \ldots,
h_r(z))$, $z \in W$, therefore span $\R^r$, and there are $z_1,
\ldots, z_r \in W$ with $\det[h_k(z_m)]_{k,m} \neq 0$. The function
$(z_1, \ldots, z_r) \mapsto \det[h_k(z_m)]_{k,m}$ is real-analytic and
not identically zero on the connected open set $W^r \subseteq
\R^{nr}$, so its zero set has Lebesgue measure
zero~\citep{Mityagin2020Zero}, and the initial conditions
$(x_0^{(1)}, \ldots, x_0^{(r)})$, which have a density on
$\mathcal{X}_0^r$, avoid it with probability one. The $r$ samples
$\Psi_{t_1}(x_0^{(1)}), \ldots, \Psi_{t_1}(x_0^{(r)})$ then give $r$
linearly independent rows of the design.
\end{proof}

\subsection{Data on a single orbit}
\label{ssec:single_orbit}

\begin{proposition}[Data on one orbit]\label{prop:single_orbit}
Let $f$ be real-analytic on the connected open set $\mathcal{D}$, let
$\gamma : [0, T] \to \mathcal{D}$ be a solution of~\eqref{eq:system},
let $g_1, \ldots, g_r$ be real-analytic on $\mathcal{D}$, and let $\mu$
be a finite Borel measure on $\gamma([0,T])$ whose support is an
infinite set. Then the Gram matrix of $g_1, \ldots, g_r$ in
$\Ltwo{\mu}$ is positive-definite if and only if $g_1 \circ \gamma,
\ldots, g_r \circ \gamma$ are linearly independent on $[0, T]$. In
particular, if $\Span\{g_1, \ldots, g_r\}$ contains the constants and
a first integral $H$ of~\eqref{eq:system} that is not constant on
$\mathcal{D}$, the Gram matrix is singular for every solution, every
horizon and every such measure, and so is the empirical Gram matrix of
any finite sample taken on solutions that lie on one level set of $H$.
\end{proposition}

\begin{proof}
A solution of an analytic system is real-analytic in time, so each
$g_v \circ \gamma$, $g_v := \sum_k v_k g_k$, is real-analytic on a
neighbourhood of $[0, T]$. By Proposition~\ref{prop:excitation}(a) the
Gram matrix is singular if and only if some $g_v$ with $v \neq 0$
vanishes on the support $S$ of $\mu$. If $g_v \circ \gamma = 0$ on
$[0, T]$, then $g_v$ vanishes on the orbit, which contains $S$.
Conversely, if $g_v$ vanishes on $S$, the set of the times $t \in [0,
T]$ with $\gamma(t) \in S$ is infinite, hence has an accumulation
point, and $g_v \circ \gamma = 0$ on $[0, T]$ by the identity theorem
in one variable. For the last statement, let $h$ be the value of $H$
on the level set: $H - h$ is a non-zero element of the span, $H$ not
being constant on $\mathcal{D}$, and it vanishes at every point of
every solution in that level set.
\end{proof}

On a single orbit the excitation of a family is thus a property of the
orbit and not of the functions alone, which is why
Assumption~\ref{ass:sampling} takes the initial conditions from a set
with interior. For equations linear in a set of known functions, a
single solution determines the equation if and only if these
functions, evaluated on it, are linearly independent, and algebraic
relations among them cause
non-uniqueness~\citep{Scholl2026Symbolic}; for linear and
linear-in-parameters systems, identifiability from one error-free
trajectory is characterised by geometric conditions on the
trajectory~\citep{Stanhope2014Identifiability}.
Proposition~\ref{prop:single_orbit} restates this for Gram matrices of
any measure with infinite support on one orbit and identifies first
integrals in the span as an obstruction, also for finite samples.
Null vectors of matrices built from a library evaluated
on the data are used to discover conserved
quantities~\citep{Kaiser2018Conservation}; for a
regression on the library such a vector is an obstruction.

\begin{example}[Lotka--Volterra]\label{ex:LV_orbit}
For the Lotka--Volterra system of the benchmark (LV,
Section~\ref{ssec:setup}), $\dot x_1 = 1.5\,x_1 - x_1 x_2$, $\dot x_2 =
-x_2 + 0.5\,x_1 x_2$ on the positive quadrant, $H(x) = 0.5\,x_1 - \ln
x_1 + x_2 - 1.5\,\ln x_2$ is a first integral: $\dot H = (0.5 -
1/x_1)\,\dot x_1 + (1 - 1.5/x_2)\,\dot x_2 = 0$. The five entries $1$,
$x_1$, $x_2$, $\ln x_1$, $\ln x_2$ of the depth-one catalogue are
linearly independent on the quadrant and, by
Proposition~\ref{prop:single_orbit}, linearly dependent on every
orbit; the data are in
Section~\ref{ssec:general_layer}.
\end{example}

\begin{propositionE}[Candidates on a closed planar orbit]\label{prop:closed_orbit}
Let $n = 2$, let $f$ be real-analytic on the connected open set
$\mathcal{D}$, let $\Gamma \subset \mathcal{D}$ be a closed orbit
of~\eqref{eq:system}, not an equilibrium, and let $e$ be of the form
$\psi(x_j)$ or $x_l\,\psi(x_j)$, $j, l \in \{1, 2\}$, with $\psi$
real-analytic on an open interval containing the projection of
$\Gamma$ on the $x_j$-axis. If $e$ is not an affine function, then $1$,
$x_1$, $x_2$, $e$ are linearly independent on $\Gamma$, and their Gram
matrix is positive-definite for every finite Borel measure on $\Gamma$
with infinite support.
\end{propositionE}
\begin{proof}
Let $j = 1$; the case $j = 2$ is symmetric. The orbit $\Gamma$ is a
simple closed curve. Its projection on the $x_1$-axis is a compact
interval $[p, q]$ with $p < q$, a simple closed curve not being
contained in a line. Let $a, b \in \Gamma$ have first coordinates $p$
and $q$: they divide $\Gamma$ into two arcs with no other common
point, and on each arc $x_1$ takes every value $\xi \in (p, q)$.
Hence
\begin{equation*}\tag{$\ast$}\label{eq:two_points}
    \text{for every } \xi \in (p, q), \text{ the line } x_1 = \xi
    \text{ meets } \Gamma \text{ in at least two points.}
\end{equation*}
Suppose $a_0 + a_1 x_1 + a_2 x_2 + a_3\,e = 0$ on $\Gamma$.

\emph{Case $e = \psi(x_1)$}, which includes $e = x_1\,\psi_0(x_1)$. If
$a_2 \neq 0$, then on $\Gamma$ the coordinate $x_2$ is a function of
$x_1$, against~\eqref{eq:two_points}. So $a_2 = 0$ and $a_0 + a_1 \xi
+ a_3\,\psi(\xi) = 0$ for $\xi \in [p, q]$. If $a_3 \neq 0$, $\psi$ is
affine on $[p, q]$, hence on its interval of analyticity, and $e$ is
affine; so $a_3 = 0$, and then $a_0 = a_1 = 0$.

\emph{Case $e = x_2\,\psi(x_1)$.} The relation reads $a_0 + a_1 x_1 +
x_2\,\kappa(x_1) = 0$ on $\Gamma$, with $\kappa := a_2 + a_3\,\psi$
real-analytic. If $\kappa$ is not identically zero, it has finitely
many zeros in $[p, q]$; for $\xi \in (p, q)$ with $\kappa(\xi) \neq 0$
the relation determines $x_2$ on the line $x_1 = \xi$,
against~\eqref{eq:two_points}. So $\kappa = 0$ on its interval, and
$a_0 + a_1 \xi = 0$ on $[p, q]$ gives $a_0 = a_1 = 0$. If $a_3 \neq 0$,
$\psi$ is constant and $e$ is affine; so $a_3 = 0$ and $a_2 = 0$.

The statement on the Gram matrix is
Proposition~\ref{prop:single_orbit}, applied on a connected open
neighbourhood of $\Gamma$ contained in $\mathcal{D}$ and in the strip
where $e$ is real-analytic, with $T$ a period of the orbit.
\end{proof}

\section{One nonlinear term per equation}\label{sec:one_term}

\subsection{From the library to one candidate at a time}
\label{ssec:restriction}

At depth one the general picture is complete: the linear relations of
the library are known, its span has a basis in closed form (Theorem~\ref{th:depth_one}; the basis is written in the proof of Corollary~\ref{cor:classes_depth_one}), and under Assumption~\ref{ass:sampling}
the data excite that basis (Proposition~\ref{prop:excitation}). With
a basis of the span at every depth, selecting the depth of composition
by the Bayesian information criterion
of the full design would be consistent by the classical
results~\citep[see Proposition~\ref{rem:full_library}; ][]{Nishii1984,Shao1997}.

Even the depth-one basis cannot be used numerically: evaluated at points of the box
of initial conditions of LV, it gives a matrix that is singular in
double precision (end of this subsection).
At depth three, moreover, the
candidates number in the hundreds of thousands, against tens of
thousands of training rows
\extp{Tables~\ref{tab:compat_check} and~\ref{tab:computational_cost}}. The
method therefore uses the library one candidate at a time, in designs
of $n + 2$ columns that the data excite
(Corollary~\ref{cor:Gram_PD}); Theorem~\ref{th:D2B} concerns the
selector that scans the candidates.

\phantomsection\label{app:full_library}%
\begin{definitionE}[Basis of the compatible library]\label{def:basis}
Let the entries of $\mathcal{E}_d$ (Definition~\ref{def:sigpi_lib}) be
listed in a fixed total order, the reference order, in which $1, x_1, \ldots, x_n$ come first and an entry with fewer atoms precedes one with more (within a depth: by type, parameters and variable). The basis $\Phi_d$ of $V_d$ is obtained by scanning the
compatible entries of $\mathcal{E}_d$
(Definition~\ref{def:compatible_library}) in this order and retaining
an entry if and only if it is not a linear combination, on
$\mathcal{D}_0$, of the entries retained before it. We write $p_d :=
|\Phi_d| = \dim V_d$, $\Lib_d \in \R^{M \times p_d}$ for the depth-$d$
design matrix, with rows $\Phi_d(x^{(k)})^\top$, and $\Sigma_d^\infty
:= \mathbb{E}_{\muinf}\bigl[\Phi_d(x)\,\Phi_d(x)^\top\bigr]$.
\end{definitionE}

The bases are nested, $\Phi_{d-1} \subseteq \Phi_d$, and the entries
$1, x_1, \ldots, x_n$ are always retained. The spaces $V_d$ do not
depend on the order of enumeration; the representatives retained in
$\Phi_d$ do. At depth one the retention rule can be carried out
(Proposition~\ref{prop:depth_one_list}, with $p_1 = \dim V_1$ given by the formula of Theorem~\ref{th:depth_one}); for $d \geq 2$ the linear independence
of $\Phi_d$ on $\mathcal{D}_0$ holds by the definition of the rule,
which cannot be carried out, the relations at depth $d \geq 2$ being
unknown (Section~\ref{ssec:depth_one}).

\begin{propositionE}[Excitation of the full basis]\label{prop:Gram_full}
Let Assumption~\ref{ass:sampling} hold. Then, for every $d \in \{1,
\ldots, d_{\max}\}$:
\begin{enumerate}
\item[(i)] $\Sigma_d^\infty$ is positive-definite, with
$\lambda_d^* := \lambda_{\min}(\Sigma_d^\infty) > 0$;
\item[(ii)] $\lambda_{\min}\bigl(\tfrac{1}{M}\Lib_d^\top\Lib_d\bigr)
\to \lambda_d^*$ almost surely; in particular, with probability tending to
one as $M \to \infty$, the empirical Gram matrix is invertible with
$\lambda_{\min}(\tfrac{1}{M}\Lib_d^\top\Lib_d) \geq \lambda_d^*/2$.
\end{enumerate}
\end{propositionE}

\begin{proof}
By Definition~\ref{def:basis} the elements of $\Phi_d$ are
real-analytic on $\mathcal{D}_0$ and no non-trivial combination of
them vanishes there (the last retained element with a non-zero
coefficient would be a combination of the earlier ones), so (i) is
Proposition~\ref{prop:excitation}(b)--(c) with $\mathcal{D} =
\mathcal{D}_0$. By the same proposition $\tfrac{1}{M}\Lib_d^\top\Lib_d
\to \Sigma_d^\infty$ almost surely, and Weyl's inequality for the
eigenvalues of symmetric matrices gives the convergence of the least
eigenvalue, hence (ii).
\end{proof}

\begin{propositionE}[Full-library criterion]\label{rem:full_library}
Let Assumption~\ref{ass:sampling} and Assumption~\ref{ass:noise} of
Section~\ref{sec:problem} hold, for a separable CFF system that
satisfies the hypotheses of Proposition~\ref{cor:repr}. For each
equation $i$, the smallest depth that minimises the
criterion~\eqref{eq:BIC_def} of Section~\ref{sec:method} on the full
designs $\Lib_d$, $d = 1, \ldots, d_{\max}$, with $k = p_d$, equals
$\max\{d^*(f_i), 1\}$ with probability tending to one as $M \to \infty$.
\end{propositionE}

\begin{proof}
Conditionally on the states, of which the noise is independent
(Assumption~\ref{ass:noise}), the design is deterministic, the models
are nested Gaussian linear models, and the penalty $p_d \ln M$
diverges with $p_d \ln M / M \to 0$: the classical
results~\citep{Nishii1984,Shao1997} give the statement, with the
conditional probability in place of the probability, for every
sequence of states along which their two hypotheses hold. They hold
almost surely.
(a)~The true model is in the family, and the models that omit it are
at a positive distance: $f_i \in V_d$ for $d \geq d^*(f_i)$ and, for $d <
d^*(f_i)$, $f_i \notin V_d$ on $\mathcal{D}_0$, so that $\Phi_d \cup
\{f_i\}$ is linearly independent on $\mathcal{D}_0$, hence in
$\Ltwo{\muinf}$ by Proposition~\ref{prop:excitation}(b)--(c), and the
distance of $f_i$ from $V_d$ in $\Ltwo{\muinf}$ is positive; by
Lemma~\ref{lem:sampling} it is the limit of $(\RSS(\Lib_d)/M)^{1/2}$
computed on the noise-free target.
(b)~The limit of $\tfrac{1}{M}\Lib_d^\top\Lib_d$ exists and is
positive-definite (Proposition~\ref{prop:Gram_full}).
The conditional probability thus tends to one almost surely, and the
probability tends to one by dominated convergence. Designs of equal
size are the same design, so the minimiser is unique up to such ties.
\end{proof}

Numerically the basis is out of reach. For $n = 2$ on the box of LV,
Gaussian elimination with $1500$ digits finds the $364$ elements of
$\Phi_1$ and meets pivots below $10^{-120}$ with each of two choices of
the evaluation points. In double precision the retention rule of
Definition~\ref{def:basis}, applied to the full catalogue $\mathcal{E}_1$ (all $66$ atoms on every variable) with threshold $10^{-10}$ on the residual, keeps between $116$ and $602$ columns on the training data of the
eleven systems ($142$, $116$ and $201$ on LV, Sel and Gdw (systems of Section~\ref{ssec:setup}), against
dimensions $364$, $364$ and $736$), and the retained set has a ratio of
extreme singular values between $5.0 \times 10^{-18}$ and $3.6 \times
10^{-17}$, the floor of double precision (Table~\ref{tab:library_rank}).

\subsection{Problem formulation}\label{sec:problem}

The problem is to determine the $f_i$ of~\eqref{eq:system}, each a
separable CFF (Definition~\ref{def:separable}) of unknown type and
unknown parameters, from trajectories. The data are the $M$ state samples $\{x^{(k)}\}_{k=1}^{M} \subset \R^n$ of Assumption~\ref{ass:sampling}. For each equation $i$ the regression
target $y_{i,k}$, an estimate of the derivative $\dot x_i$ at
$x^{(k)}$, satisfies
\begin{equation}\label{eq:target}
    y_{i,k} \;=\; f_i(x^{(k)}) + \varepsilon_{i,k},
    \qquad k = 1, \ldots, M,
\end{equation}
where $\varepsilon_{i,k}$ is the error of this estimate; we write
$d^*_i := d^*(f_i)$. The recovery theory treats~\eqref{eq:target} as a
regression with exact regressors, under the following assumption.

\renewcommand{\theassumption}{A2}
\begin{assumption}[Gaussian independent noise]\label{ass:noise}
The noise $\varepsilon_{i,k}$ in~\eqref{eq:target} is
independent and identically distributed with distribution
$\mathcal{N}(0, \sigma_w^2)$, independent of the state samples
$\{x^{(k)}\}_{k=1}^{M}$, with $\sigma_w^2 > 0$ fixed.
\end{assumption}

At depth $d$ the \emph{candidate set} is
\begin{alignat*}{2}
    \Cd &:= \bigl\{\varphi_d \circ \cdots \circ \varphi_1(x_j)\bigr\}
    \cup \bigl\{x_l\,\varphi(x_j)\bigr\}, &\qquad d &\leq 2, \\
    \Cd &:= \bigl\{\varphi_d \circ \cdots \circ \varphi_1(x_j)\bigr\},
    &\qquad d &\geq 3,
\end{alignat*}
with $\varphi_1, \ldots, \varphi_d, \varphi \in \cFc$ and $j, l \in
\{1, \ldots, n\}$,
a subset of $\mathcal{E}_d$, restricted to the entries compatible with $\Omega_{\mathrm{reach}}$
(Definitions~\ref{def:sigpi_lib} and~\ref{def:compatible_library}) and
not affine on $\mathcal{D}_0$, under restriction~(c) of the
\emph{Scope} below. A chain has exactly $d$ positions and the identity
is an atom, so that for $d \geq 2$ the chains of $\Cd$ include
the shorter compositions that restriction~(c) allows; the cross-terms, with a single atom, are
candidates at depths one and two only. The equations searched for
are those made of an affine part and one candidate.

\begin{definition}[Single-composition equations and systems]
\label{def:single_comp}
An equation $f_i$ of a separable CFF system
(Definition~\ref{def:separable}) is \emph{single-composition} if
$f_i(x) = \alpha^*_{i,0} + \langle \alpha^*_i, x \rangle + \xi^*_i\,
\phi^*_i(x)$,
with $\alpha^*_{i,0} \in \R$, $\alpha^*_i \in \R^n$, $\xi^*_i \in \R$
and, when $\xi^*_i \neq 0$, $\phi^*_i \in \Cd[d^*_i]$ a candidate of
the search at the $\sigpi$-depth $d^*_i$ of $f_i$, $1 \leq d^*_i \leq
d_{\max}$; when $\xi^*_i = 0$ the equation is affine, $d^*_i = 0$
and no $\phi^*_i$ is specified. A system is \emph{single-composition}
if every equation is. The condition $\phi^*_i \in \Cd[d^*_i]$ means
that the nonlinear term has on-grid parameters, is compatible with the
reachable set, is among the entries that the scan enumerates and has a
length equal to the $\sigpi$-depth of $f_i$, at most $d_{\max}$.
\end{definition}

\emph{Scope.} Besides Definition~\ref{def:single_comp}, the class of systems treated is
narrower than the CFF class in three respects: (a)~the system is
autonomous, the whole state is measured and there is no input; (b)~a
chain of atoms has no sums or shifts inside it; (c)~cross-terms are
scanned only with a single atom, and two atoms whose families form one of the ordered pairs (outer, inner) $(\texttt{log},\texttt{exp})$, $(\texttt{exp},\texttt{log})$, $(\texttt{atan},\texttt{trig})$, $(\texttt{trig},\texttt{atan})$, $(\texttt{pow},\texttt{pow})$, $(\texttt{inv},\texttt{inv})$ are not adjacent in a chain \extp{Appendix~\ref{ssec:param_grid}}.

\section{The $\sigpi$-SINDy method}\label{sec:method}

\phantomsection
\label{ssec:oneshot_search}\label{ssec:sindy}%
SINDy~\citep{Brunton2016} formulates identification as sparse
regression of a derivative target $\bm{B} \in \R^{M \times n}$ on a
library of candidate functions evaluated on the state samples,
the rows of $\bm{X} \in \R^{M \times n}$.
$\sigpi$-SINDy performs, for each equation~$i$, a one-shot search
(each candidate enters a single least-squares fit, with the affine
part) in five steps, the fourth specific to depth~$1$, in the order of
Algorithm~\ref{alg:pipeline}.
\begin{algorithm}[t]
\caption{$\sigpi$-SINDy (depth-adaptive)}
\label{alg:pipeline}
\begin{algorithmic}[1]
\REQUIRE Data $\bm{X} \in \R^{M \times n}$, derivative target
  $\bm{B} \in \R^{M \times n}$, atom catalogue $\cFc$, estimates of the state ranges $I_1, \ldots, I_n$ (Section~\ref{ssec:compatible_library}), maximal depth $d_{\max}$,
  Filter~B threshold $\tau$ (default $0.9$).
\ENSURE Identified model $\hat{f}_i$ for each equation.
\FOR{each equation $i = 1,\ldots,n$}
  \STATE Fit the affine model $[\,\bm{1} \mid \bm X\,]$ (Step~2).
  \FOR{$d = 1, \ldots, d_{\max}$}
    \STATE Build the candidate set $\Cd$ (the depth-$d$
      compositions and, for $d \leq 2$, cross-terms; Step~1) and record
      the count of Step~5; then apply Filter~A.
    \STATE Fit $[\,\bm{1} \mid \bm X \mid \phi_c\,]$ by least squares for each
      $\phi_c \in \Cd$; scan (Step~3); retain $\hat\phi_{i,d}$ if it
      passes Filter~B; otherwise retain the affine model.
    \IF{$d = 1$}
      \STATE Depth-one arbitration between the retained model and
        the affine model (Step~4).
    \ENDIF
    \STATE Record $\EBIC_{i,M}(d) = \BIC_{i,M}(d) + 2\ln \Xi_d$, with
      $\BIC_{i,M}(d)$ the depth criterion of the retained model
      (Step~2).
  \ENDFOR
  \STATE Select $\hat d_{i,M}$ by~\eqref{eq:depth_selector}, ties to the
    smallest depth (Step~5); output the model retained at that depth.
\ENDFOR
\end{algorithmic}
\end{algorithm}

\emph{Step 1: candidates and Filter~A.} The candidates are those of
$\Cd$ (Section~\ref{sec:problem}). Filter~A discards
the candidates that are numerically undefined or constant on the data,
or whose component outside the affine span is numerically zero
\extp{Appendix~\ref{ssec:numerical_rules}}.

\emph{Step 2: one-shot fit and criterion.}
Fitted models are scored by the Bayesian information
criterion \citep{Schwarz1978Estimating}: for a design $Z$ with $k$
columns and least-squares residual sum of squares $\RSS(Z)$,
\begin{equation}\label{eq:BIC_def}
    \BIC(Z) \;:=\; M\,\ln\!\left(\frac{\RSS(Z)}{M}\right) \;+\; k \ln M .
\end{equation}
The \emph{candidate criterion} $\BIC_c$ is \eqref{eq:BIC_def} on the
candidate design $[\,\bm{1}_M \mid \bm X \mid \phi_c\,]$, with $k = n + 2$ for every candidate, so that
ranking by $\BIC_c$ at fixed $d$ is ranking by residual. The depth
criterion $\BIC_{i,M}(d)$ is~\eqref{eq:BIC_def} on the model retained
at depth~$d$ by Steps~3 and~4, with $k$ the number of its
coefficients: $n + 2$ with a candidate, $n + 1$ for the affine model.

\emph{Step 3: selection and Filter~B (parsimony filter).} The
candidates of $\Cd$ are scanned in a fixed order, starting
from $\BIC_{\mathrm{best}} = +\infty$; the current best is replaced
only by a candidate whose criterion is lower by more than $2$ units,
$\BIC_c < \BIC_{\mathrm{best}} - 2$, and $\hat\phi_{i,d}$ is the
candidate held at the end of the scan. Two properties follow, and they
are all that the proofs of Section~\ref{sec:pipeline_recovery} use: no
candidate has a criterion lower than that of $\hat\phi_{i,d}$ by more
than $2$ units, and a candidate is never displaced by a later one with
the same criterion.
Filter~B is the
acceptance rule, applied at every depth:
$\hat\phi_{i,d}$ is retained if $\RSS_{\mathrm{best}} \leq
\tau\,\RSS_{\mathrm{lin}}$ ($\tau = 0.9$), with
$\RSS_{\mathrm{best}}$ its residual and $\RSS_{\mathrm{lin}}$ that
of the affine model; otherwise the equation is declared affine at
depth~$d$ and the affine model is retained.

\emph{Step 4: depth-one arbitration.} At depth $1$ the model retained
by Step~3 is compared with the affine model by~\eqref{eq:BIC_def},
with the depth criterion of Step~2, and the one with the lower value
is retained; for $M\ln(1/\tau) > \ln M$ ($M \geq 34$ at $\tau = 0.9$)
a candidate that passes Filter~B always has the lower value.

\emph{Step 5: depth selection.} Every candidate model has $n+2$
parameters at every depth, so the criterion~\eqref{eq:BIC_def} of the
retained models does not penalise depth, while the number of
candidates grows with the depth, and with it the chance that a
deeper candidate fits the noise better. The depth criterion therefore
carries a \emph{search penalty}, twice the logarithm of the number of
candidates at that depth, as in the extended BIC of
\citet{ChenChen2008EBIC} with $\gamma = 1$, the classes being here the
depths. For each equation independently, the selected depth is
\begin{equation}\label{eq:depth_selector}
\begin{aligned}
    \hat d_{i,M} \;&:=\;
    \arg\min_{d \in \{1, \ldots, d_{\max}\}}\; \EBIC_{i,M}(d), \\
    \EBIC_{i,M}(d) \;&:=\; \BIC_{i,M}(d) + 2\ln \Xi_d .
\end{aligned}
\end{equation}
The count $\Xi_d$ is the number of candidates that the scan enumerates at depth $d$
\extp{Appendix~\ref{ssec:param_grid}}, taken before Filter~A; the entries that are numerically affine on the data, a test separate from Filter~A, are not counted. Two chains that write the same function count twice, so that $\Xi_d$ need not be $|\Cd|$.
When the model retained at the selected
depth is the affine model, the equation is returned as affine, of
depth zero (Definition~\ref{def:single_comp}), whatever the value of
$\hat d_{i,M}$.

With noise-free data the residuals approach the rounding level, where the criterion~\eqref{eq:BIC_def} no longer discriminates. Two rules, which act on the residuals and are not in Algorithm~\ref{alg:pipeline}, then set the depth. Depth one is selected outright when the relative
training residual of its model, $(\RSS/\sum_k y_{i,k}^2)^{1/2}$, is
below $\sqrt{\varepsilon_{\mathrm{mach}}}$, with
$\varepsilon_{\mathrm{mach}}$ the rounding unit. Two depths are tied,
the tie going to the smaller, when their residuals are both below the
floor $M(\kappa\,
\varepsilon_{\mathrm{mach}}\,\|y_i\|_{\mathrm{rms}})^2$, with $\kappa =
300$ and $\|y_i\|_{\mathrm{rms}}$ the root mean square of the target
\extp{Appendix~\ref{ssec:numerical_rules}}. On the
benchmark neither rule fires under noise.

\section{Composition recovery}
\label{sec:pipeline_recovery}

This section states what the selector of Section~\ref{sec:method}
recovers: first the target, then the theorem, then the depth. The
target is the class of the terms that the data cannot tell apart: no
method that compares residuals on the same data can resolve it
(Proposition~\ref{prop:quotient_necessary}), and at depth one it
is listed explicitly
(Corollary~\ref{cor:classes_depth_one}).

\subsection{What can be recovered}
\label{ssec:recovery_assumptions}

\begin{definition}[Linear-baseline equivalence]\label{def:equiv}
Two entries $\phi, \phi' \in \mathcal{E}_{d_{\max}}$, compatible with
$\Omega_{\mathrm{reach}}$ and neither affine on
$\mathcal{D}_0$, are \emph{linear-baseline equivalent}, written
$\phi \sim_{\mathrm{lin}} \phi'$, if
\[
    \Span\{1, x_1, \ldots, x_n, \phi\} = \Span\{1, x_1, \ldots, x_n, \phi'\}
    \quad \text{in } \Ltwo{\muinf}.
\]
The equivalence class of $\phi^*$ is denoted $\eqclass{\phi^*}$.
\end{definition}

\begin{proposition}[Necessity of the equivalence quotient]
\label{prop:quotient_necessary}
Let $\muinf$ be the measure of Definition~\ref{def:occupation}, under
Assumption~\ref{ass:sampling}, and let the grid contain the
exponential atoms $\exp(\pm x)$ and the inverse-power atom
$(1 + |x|^2)^{-1}$, as the grid of the experiments does. Then there
exist distinct candidates $\phi \neq \phi'$ in $\Cd[2]$
with $\Span\{1, x_1, \ldots, x_n, \phi\} = \Span\{1, x_1, \ldots, x_n, \phi'\}$ in
$\Ltwo{\muinf}$.
Consequently no selector that depends on the data only through the
regression residual can distinguish $\phi$ from $\phi'$, which belong to the same equivalence class of Definition~\ref{def:equiv}.
\end{proposition}
\begin{proof}
The depth-two entries $\phi = \mathrm{inv}(1,2)\circ\exp(-1)$ and
$\phi' = \mathrm{inv}(1,2)\circ\exp(1)$ applied to the same variable
are $1/(1+e^{-2x})$ and $1/(1+e^{2x})$, so $\phi = 1 - \phi'$
identically and the two spans coincide. Both atoms are real-analytic
on $\R$, so both entries are compatible with every reachable set
(Definition~\ref{def:compatible_library}) and belong to $\Cd[2]$. A
selector that sees the data only through the residual of a model built
on $\Span\{1, x_1, \ldots, x_n, \phi\}$ sees identical residuals for
$\phi$ and $\phi'$. The pair belongs to the class of the first equation of the
system FHNs of the benchmark (Section~\ref{ssec:setup};
\extt{Appendix~\ref{app:hill_identity}}).
\end{proof}

\begin{lemma}[Equivalent formulations]\label{prop:equiv_main}
Let $P_{\mathrm{lin}}$ denote the orthogonal projection onto
$\Span\{\bm 1, x_1, \ldots, x_n\}$ in $\Ltwo{\muinf}$, and for an entry
$\phi$ write $\phi_\perp := \phi - P_{\mathrm{lin}}\phi$.
Under Assumption~\ref{ass:sampling}, for
$\phi, \phi' \in \mathcal{E}_{d_{\max}}$ compatible with
$\Omega_{\mathrm{reach}}$ and not affine on $\mathcal{D}_0$ the
following
are equivalent:
(a)~$\phi \sim_{\mathrm{lin}} \phi'$;
(b)~$\phi'(x) = a\,\phi(x) + b + \langle u, x\rangle$ for
$\muinf$-almost every $x$, with $a \in \R \setminus \{0\}$,
$b \in \R$, $u \in \R^n$;
(c)~$\phi'_\perp = a\,\phi_\perp$ with $a \neq 0$.
\end{lemma}
\begin{proof}\phantomsection\label{app:recovery_proofs}%
$(b \Rightarrow a)$ If $\phi' = a\phi + b + \langle u,x \rangle$
with $a \neq 0$, then $\phi \in \Span\{1,x_1,\ldots,x_n,\phi'\}$ via
$\phi = a^{-1}(\phi' - b - \langle u,x\rangle)$ and conversely
$\phi' \in \Span\{1,x_1,\ldots,x_n,\phi\}$ by definition; the two
spans coincide.

$(a \Rightarrow b)$ If the two spans coincide, then $\phi'$ lies in
the subspace spanned by $\{\bm{1}, x_1,\ldots, x_n, \phi\}$, so
there exist $a$, $b$, $u$ with
$\phi' = a\phi + b + \langle u, x\rangle$ (in $\Ltwo{\muinf}$, hence
$\muinf$-a.e.).
The condition $a \neq 0$ holds because, by
Corollary~\ref{cor:Gram_PD}, the Gram matrix of
$\{\bm{1}, x_1, \ldots, x_n, \phi'\}$ is positive-definite, so $\phi'$
does not lie in $\Span\{1, x_1, \ldots, x_n\}$ in $\Ltwo{\muinf}$;
hence $\phi'_\perp \neq 0$, which forces $a \neq 0$.

$(b \Leftrightarrow c)$ $\phi' = a\phi + b + \langle u, x\rangle$
with $a \neq 0$ iff, applying $I - P_{\mathrm{lin}}$,
$\phi'_\perp = a\,\phi_\perp$ (the affine part is recovered as
$P_{\mathrm{lin}}(\phi' - a\phi)$).
\end{proof}

\begin{corollary}[Equivalence classes at depth one]\label{cor:classes_depth_one}
Under Assumption~\ref{ass:sampling}, on the grid of the experiments,
two compatible non-affine entries of $\mathcal{E}_1$ are equivalent if
and only if they are the same function written in two ways, up to
sign, or they are $1/(c + |x_j|)$ and $x_j/(c + |x_j|)$; every other
non-affine entry is alone in its class, and the number of classes is
$\dim V_1 - n - 1$. The classes are listed after the statement.\end{corollary}

\phantomsection\label{par:classes_list}%
The classes of Corollary~\ref{cor:classes_depth_one} are the following
sets, where $x = x_j$, $I_j$ is the projection of $\Omega_{\mathrm{reach}}$
on the $x_j$-axis and $l \neq j$.
\begin{enumerate}\sloppy
\item[(a)] if $0 \notin I_j$:
$\{\mathrm{pow}_u(2),$ $\mathrm{pow}_s(2),$ $x\,\mathrm{id}\}$;
$\{\mathrm{pow}_u(3),$ $\mathrm{pow}_s(3),$ $x\,\mathrm{pow}_u(2),$
$x\,\mathrm{pow}_s(2)\}$;
$\{\mathrm{pow}_u(4),$ $x\,\mathrm{pow}_u(3),$ $x\,\mathrm{pow}_s(3)\}$;
$\{\mathrm{pow}_s(1.5),$ $x\,\mathrm{pow}_s(0.5)\}$;
$\{\mathrm{pow}_s(2.5),$ $x\,\mathrm{pow}_s(1.5)\}$;
$\{\mathrm{inv}(c,1),$ $x\,\mathrm{inv}(c,1)\}$ for $c \in \{0.5, 1, 2,
4, 8\}$; and $\{x_l\,\mathrm{pow}_u(p)(x_j),$
$x_l\,\mathrm{pow}_s(p)(x_j)\}$ for $p \in \{2, 3\}$;
\item[(b)] if $0 \in I_j$:
$\{\mathrm{pow}_u(2),$ $x\,\mathrm{id}\}$;
$\{\mathrm{pow}_u(3),$ $\mathrm{pow}_s(3),$ $x\,\mathrm{pow}_u(2)\}$;
$\{\mathrm{pow}_u(4),$ $x\,\mathrm{pow}_u(3),$ $x\,\mathrm{pow}_s(3)\}$;
and $\{x_l\,\mathrm{pow}_u(3)(x_j),$ $x_l\,\mathrm{pow}_s(3)(x_j)\}$;
\item[(c)] for every pair $j < l$: $\{x_l\,\mathrm{id}(x_j),$
$x_j\,\mathrm{id}(x_l)\}$.
\end{enumerate}
The only affine entries are $1$, $x_j$ and $\mathrm{id}(x_j)$.

\begin{proof}[Proof of Corollary~\ref{cor:classes_depth_one}]
By Lemma~\ref{prop:equiv_main}(b) and
Proposition~\ref{prop:excitation}(b)--(c), $e \sim_{\mathrm{lin}} e'$
if and only if $e' = a\,e + b + \langle u, x\rangle$ on
$\mathcal{D}_0$ with $a \neq 0$; since neither entry is affine, this
holds if and only if the functions $1, x_1, \ldots, x_n, e, e'$ are
linearly dependent on $\mathcal{D}_0$. Call two non-affine entries
\emph{proportional} if they are so modulo the affine functions; this
is $\sim_{\mathrm{lin}}$.

Each relation of Proposition~\ref{prop:depth_one_list}(i)--(iv) either states
that an entry is affine ($\mathrm{id} = x_j$) or that two entries are
proportional; the sets (a)--(c) are the classes of the equivalence
generated by these statements, as one reads from the list, so two
entries of the same set are proportional. Conversely, choose one entry
in each set and add the non-affine entries that belong to no set: the
entries so chosen, with $1, x_1, \ldots, x_n$, span $V_1$, every entry
being affine or proportional to one of them. Their number is $\dim
V_1$. Indeed, in one variable with $0 \notin I_j$ the $131$ non-affine
entries of $\mathcal{U}_{I_j}$ fall into $131 - 14 = 117$ sets and
single entries, and $117 + 2 = 119$; with $0 \in I_j$, $89 - 5 = 84$
and $84 + 2 = 86$; the products $x_l\,\varphi(x_j)$, $l \neq j$, give
$m_j - 2 = a_j$ of them if $0 \notin I_j$ and $m_j - 1 = a_j$ if $0
\in I_j$, for each $l$, and (c) removes one for each pair: the total
is the dimension given by the formula of Theorem~\ref{th:depth_one}. The chosen entries
and $1, x_1, \ldots, x_n$ are therefore a basis of $V_1$, and two of
them are not proportional; so entries of different sets, or outside
the sets, are not proportional. The count of the classes is the count
of the chosen entries. The form of the equivalent entries is read from the relations:
all are equalities, up to the sign on a negative interval, except
those of $\mathrm{inv}(c, 1)$.
\end{proof}

On the benchmark (Section~\ref{ssec:setup}) the count $\dim V_1 - n - 1$ gives $361$ classes on LV
and Sel ($394$ non-affine compatible entries), $255$ on VdP, Duf, Hill,
FHNs, FHNp and Pen, whose two intervals $I_j$ contain the origin ($268$
entries; for Hill only as an endpoint of the box of initial conditions,
$[0, 3]^2$), $308$ on Gom ($331$), $586$ on Lor ($621$) and $732$ on
Gdw ($789$). On Lor the code also withholds $4$, $6$ and $8$
exponential atoms on the three variables by a saturation test
(Table~\ref{tab:compat_check}), and the count is then $514$ classes on
$549$ entries.

\subsection{Structured composition recovery}
\label{sssec:depth_d_recovery}

Let $\mathcal{C} := \bigcup_{d=1}^{d_{\max}} \Cd \subseteq
\mathcal{E}_{d_{\max}}$ be the pooled candidate set of the one-shot
search; every $c \in \mathcal{C}$ is compatible with
$\Omega_{\mathrm{reach}}$ and non-affine on $\mathcal{D}_0$ by the
definition of $\Cd$ (Section~\ref{sec:problem}). Three
constants of each equation enter the rates.

\begin{definition}[Signal strength and separation margin]
\label{ass:CSC}
For a single-composition equation with $\xi^*_i \neq 0$, the
\emph{signal strength} is $|\xi^*_i|$ and the \emph{separation margin}
is
\begin{equation}\label{eq:CSC}
    \eta_i \;:=\; 1 - \max_{\phi}\;
    \frac{|\langle \phi_\perp, \phi^*_{i,\perp} \rangle_{\muinf}|}
         {\|\phi_\perp\|_{\muinf}\,\|\phi^*_{i,\perp}\|_{\muinf}} ,
\end{equation}
the maximum being over the candidates $\phi \in \mathcal{C} \setminus
\eqclass{\phi^*_i}$, where $\phi_\perp = \phi - P_{\mathrm{lin}}\phi$
is the component orthogonal to the affine span
(Lemma~\ref{prop:equiv_main}). With the maximum restricted to
$\Cd \setminus \eqclass{\phi^*_i}$ we write $\eta_{i,d} \geq \eta_i$
for the margin at depth $d$ (a margin over an empty set is $1$),
and $\gamma^*_i := \|\phi^*_{i,\perp}\|^2_{\muinf}$.
\end{definition}
The margin measures how far the true term is, in angle, from every
competitor outside its class once the affine part is removed;
$\gamma^*_i$ is the energy of the true term outside the affine span.
Under Assumption~\ref{ass:sampling} these constants are positive:
$\|\phi_\perp\|_{\muinf} > 0$ for every $\phi \in \mathcal{C}$ by
Corollary~\ref{cor:Gram_PD}, the quotient in~\eqref{eq:CSC} equals one
only on the class (Lemma~\ref{prop:equiv_main}), and $\mathcal{C}$ is
finite.

For equation $i$ and a candidate $\phi_c \in \Cd$, the candidate model
is $\mathcal M_c : y_i = L\,\alpha_c + \xi_c\,\phi_c(\bm X) +
\varepsilon_i$,
where $y_i$, $\varepsilon_i$ and $\phi_c(\bm X)$ are the vectors of the $y_{i,k}$, $\varepsilon_{i,k}$ and $\phi_c(x^{(k)})$, and $L := [\bm 1_M \mid \bm X]$ is the affine design; candidate-level
quantities carry the candidate subscript, with $i$ and $M$ understood.
We write $P_L$ and $P_c$ for the orthogonal projections onto the
column spaces of $L$ and of $[\,L \mid \phi_c(\bm X)\,]$,
\begin{align*}
    b_c &:= \inf_{g \in \Span\{\bm 1, x_1, \ldots, x_n, \phi_c\}}
    \norm{f_i - g}_{\muinf}^{2}, \\
    \hat b_{c,M} &:= \tfrac{1}{M}\|(I_M - P_c) f_i(\bm X)\|^2
\end{align*}
for the asymptotic and the empirical bias of $\mathcal M_c$.

The statements of this subsection and of the next concern the
\emph{one-shot selector} $\mathcal S$: Steps~2 to~5 of
Section~\ref{sec:method}, run on all $M$
rows and on the candidate sets $\Cd$, with $\tau \in (0,1)$ fixed,
without Filter~A and without the rules for noise-free data.
At depth $d$ the scan of Step~3 over $\Cd$, with the candidate
criterion $\BIC_c$ of~\eqref{eq:BIC_def}, holds a candidate $\hat c_d$.
$\mathcal S$ returns $\hat c_d$, with $\BIC_{i,M}(d) := \BIC_{\hat
c_d}$, if $\RSS_{\hat c_d} \leq \tau\,\RSS_{\mathrm{lin}}$
(Filter~B) and, when $d = 1$, $\BIC_{\hat c_1} < \BIC_{\mathrm{lin}}$,
the criterion~\eqref{eq:BIC_def} of the affine model, with $k = n + 1$
(Step~4); otherwise it returns the affine model, with $\BIC_{i,M}(d)
:= \BIC_{\mathrm{lin}}$. Its depth criterion is $\EBIC_{i,M}(d) =
\BIC_{i,M}(d) + \ell_d$, with $(\ell_d)$ fixed before
the data, and $\hat d_{i,M}$ is its smallest minimiser.
The code takes $\ell_d = 2\ln \Xi_d$, a function of the states; its
differences from $\mathcal S$ are listed in
\extt{Appendix~\ref{ssec:code_vs_selector}}.

The idea is the following (index $i$ dropped). A candidate outside the
class cannot represent a part of the true term: by~\eqref{eq:CSC} its
bias is at least $\eta\,(\xi^*)^2\gamma^*$, so that its residual sum
of squares exceeds that of the class by a quantity of order
$M\,\eta\,(\xi^*)^2\gamma^*$. The noise changes this difference by a
fluctuation that reaches a fixed fraction of $M$ only with a
probability exponentially small in $M$; the class therefore wins every
comparison of the scan with high probability, the union bound over the
candidates costing the factor $|\Cd[d^*]|$. The class passes Filter~B
when its residual, of order $M\sigma_w^2$, is below $\tau$ times that
of the affine model, of order $M(\sigma_w^2 + (\xi^*)^2\gamma^*)$:
this is the signal-to-noise condition $(\xi^*)^2\gamma^* >
\sigma_w^2\,(1-\tau)/\tau$ of the theorem.

\begin{theorem}[Structured composition recovery]\label{th:D2B}
Let equation $i$ be single-composition
(Definition~\ref{def:single_comp}), let Assumption~\ref{ass:noise}
hold, and let $\tau \in (0,1)$ be the threshold of the selector
$\mathcal S$.

\emph{(i) Composition present.} Let Assumption~\ref{ass:sampling}
hold and $\xi^*_i \neq 0$; write $\xi^*$, $\phi^*$, $\gamma^*$, $d^*$
for $\xi^*_i$, $\phi^*_i$, $\gamma^*_i$, $d^*_i$ and $\eta$ for the
margin $\eta_{i,d^*_i}$ at the true depth
(Definition~\ref{ass:CSC}), and assume the signal-to-noise condition
$\Delta_\tau := \tau\,(\xi^*)^2 \gamma^* - (1-\tau)\,\sigma_w^2 > 0$.
Let $\mathcal{H}_M$ be the event, determined by the state samples,
that $L$ has full column rank, $\hat b_{c,M} \geq b_c/2$ for every $c
\in \Cd[d^*] \setminus \eqclass{\phi^*}$, and $\hat\gamma_M :=
\tfrac{1}{M}\|(I_M - P_L)\phi^*(\bm X)\|^2 \geq \gamma^* -
\Delta_\tau/(2\tau(\xi^*)^2)$.
Let $\mathcal{R}^{\circ}_{M}$ be the event that the candidate
$\hat\phi_{i,d^*}$ held by $\mathcal S$ at the end of the scan of
$\Cd[d^*]$ belongs to $\eqclass{\phi^*}$ and passes Filter~B. Then
$\mathbb{P}(\mathcal{R}^{\circ}_{M}) \to 1$ as $M \to \infty$.
Moreover, there are $\omega > 0$ and $M_1$, depending on $n$, $\eta$,
$\xi^*$, $\gamma^*$, $\sigma_w$ and $\tau$ but not on the state
realisation, such that, for all $M \geq M_1$, on $\mathcal{H}_M$,
whose probability tends to one,
\begin{equation}\label{eq:D2B_rate}
    \mathbb{P}\bigl( (\mathcal{R}^{\circ}_{M})^{c} \mid \bm X \bigr)
    \;\leq\; \bigl(|\Cd[d^*]| + 1\bigr)\, e^{-\omega M} .
\end{equation}
When $d^* = 1$, on $\mathcal{R}^{\circ}_{M}$ and for $M \geq M_1$ the
criterion~\eqref{eq:BIC_def} of the model of $\hat\phi_{i,1}$, with $k
= n + 2$, is lower than that of the affine model, with $k = n + 1$.

\emph{(ii) Affine equation.} If $\xi^*_i = 0$ and $M > n + 1$, then,
whatever the state samples, with conditional probability at least $1 -
e^{-(M-n-1)/16} - |\mathcal{C}|\,e^{-(1-\tau)(M-n-1)/4}$, Filter~B rejects
$\hat\phi_{i,d}$ at every scanned depth $d$, and the affine model is
retained at every depth.
\end{theorem}

\begin{proof}
\emph{(i).} By Definition~\ref{def:single_comp}, $f_i = \alpha^*_{i,0}
+ \langle\alpha^*_i, x\rangle + \xi^*\phi^*$.

\emph{Class members.} Let $\phi^\sharp \in \eqclass{\phi^*}$ be a
candidate. By Lemma~\ref{prop:equiv_main}(b), $\phi^\sharp =
a\,\phi^* + b + \langle u, x\rangle$ $\muinf$-almost everywhere, with
$a \neq 0$. The difference $g$ of the two sides is real-analytic on
$\mathcal{D}_0$ and $\int g^2\,d\muinf = 0$; by
Proposition~\ref{prop:excitation}(b)--(c), applied to the single
function $g$, it vanishes on $\mathcal{D}_0$.
The identity therefore holds at every sample: $[\,L \mid
\phi^\sharp(\bm X)\,]$ and $[\,L \mid \phi^*(\bm X)\,]$ have the same
column space, and all candidates in the class share projection,
residual, criterion and Filter~B outcome, denoted $P_{\phi^\sharp}$,
$\RSS_{\phi^\sharp}$, $\BIC_{\phi^\sharp}$. Since $f_i(\bm X)$ lies in
that column space, $\RSS_{\phi^\sharp} = \varepsilon_i^\top(I_M -
P_{\phi^\sharp})\varepsilon_i$. On $\mathcal{H}_M$ the design $[\,L
\mid \phi^*(\bm X)\,]$ has rank $n + 2$, because $L$ has full column
rank and $\hat\gamma_M \geq \gamma^*/2 + (1-\tau)\sigma_w^2/(2\tau
(\xi^*)^2) > 0$; hence, conditionally on the states,
$\RSS_{\phi^\sharp}/\sigma_w^2$ is $\chi^2_{M-n-2}$.

\emph{Bias of the other candidates.} Let $\phi_c \in \Cd[d^*]
\setminus \eqclass{\phi^*}$. The affine part of $f_i$ is reproduced
exactly by $\mathcal M_c$ and only $\xi^*\phi^*$ is projected: with
$\rho_c$ the $\Ltwo{\muinf}$ correlation between $\phi^*_\perp$ and
$\phi_{c,\perp}$, $b_c = \min_{\xi}\|\xi^*\phi^*_\perp -
\xi\,\phi_{c,\perp}\|_{\muinf}^{2} = (\xi^*)^2\,\gamma^*\,(1 -
\rho_c^{2})$. By the definition of $\eta = \eta_{i,d^*}$, $|\rho_c| \leq 1 - \eta$,
hence $1 - \rho_c^{2} \geq \eta$ and $b_c \geq \eta\,(\xi^*)^2\,\gamma^*
> 0$. The candidates are non-affine compatible entries, so the Gram
matrix of $(\bm 1, x_1, \ldots, x_n, \phi_c)$ is positive-definite
(Corollary~\ref{cor:Gram_PD}); by
Lemma~\ref{lem:sampling} the empirical Gram matrices of these
functions and of $\phi^*$ converge almost surely, so $\hat b_{c,M} \to
b_c$ and $\hat\gamma_M \to \gamma^*$ almost surely, the affine design
has full column rank for all $M$ large enough, and $\mathcal{H}_M$
holds almost surely for all $M$ large enough.

\emph{Competition among candidates.} The scan of Step~3 returns a
candidate $\hat c$ with $\BIC_c \geq \BIC_{\hat c} - 2$ for every $c
\in \Cd[d^*]$: a candidate that does not displace the current best is
within $2$ units of it, and every later displacement lowers the best
by more than $2$. Hence $\hat\phi_{i,d^*} \in \eqclass{\phi^*}$ as soon
as $\BIC_c - \BIC_{\phi^\sharp} > 2$ for every candidate $c \notin
\eqclass{\phi^*}$, and it suffices to bound $\mathbb{P}(\BIC_c -
\BIC_{\phi^\sharp} \leq 2 \mid \bm X)$ on $\mathcal{H}_M$ for each such
$c$. All candidate models have $n + 2$ parameters, so this event is
$\{\RSS_c - \RSS_{\phi^\sharp} \leq (e^{2/M} - 1)\RSS_{\phi^\sharp}\}$,
and $(e^{2/M} - 1)\RSS_{\phi^\sharp} \leq 12\sigma_w^2$ for $M \geq 3$
outside the event $\{\RSS_{\phi^\sharp} > 4\sigma_w^2 M\}$, of
conditional probability at most $e^{-M/2}$
\citep[Lemma~1]{LaurentMassart2000}. Write $W := M\hat b_{c,M}$,
$\zeta := 2\varepsilon_i^\top (I_M - P_c) f_i(\bm X)$ and $Q :=
\varepsilon_i^\top P_c\,\varepsilon_i$. Conditionally on the states,
\twopart{%
    \RSS_c - \RSS_{\phi^\sharp} = W + \zeta
    + \varepsilon_i^\top (P_{\phi^\sharp} - P_c)\varepsilon_i}{%
    \;\geq\; W + \zeta - Q ,
}
because $P_{\phi^\sharp}$ is positive semidefinite; $\zeta$ is centred
Gaussian with variance $4\sigma_w^2 W$, and $Q/\sigma_w^2$ is
$\chi^2_r$ with $r = \operatorname{rank} P_c \leq n + 2$. If $W \geq
24\sigma_w^2$, $\zeta > -W/4$ and $Q < W/4$, then $\RSS_c -
\RSS_{\phi^\sharp} > W/2 \geq 12\sigma_w^2$. The Gaussian tail gives
$\mathbb{P}(\zeta \leq -W/4 \mid \bm X) \leq \exp(-W/(128\sigma_w^2))$,
a bound that decreases in $W$, so that a lower bound on $\hat b_{c,M}$
suffices. For the quadratic form, $\mathbb{P}(\chi^2_r \geq 2r + 3x)
\leq e^{-x}$ for $x > 0$ \citep[Lemma~1]{LaurentMassart2000}; with $x
= W/(24\sigma_w^2)$ this gives $\mathbb{P}(Q \geq W/4 \mid \bm X) \leq
\exp(-W/(24\sigma_w^2))$ whenever $W \geq 16(n+2)\sigma_w^2$. On
$\mathcal{H}_M$, $W \geq M b_c/2$, which exceeds both thresholds for
$M \geq 32(n+2)\sigma_w^2/b_c$; since $b_c \geq
\eta\,(\xi^*)^2\,\gamma^*$,
\twopart{%
    \mathbb{P}\bigl(\BIC_c - \BIC_{\phi^\sharp} \leq 2,\;
    \RSS_{\phi^\sharp} \leq 4\sigma_w^2 M \mid \bm X\bigr)}{%
    \;\leq\; 2\,e^{-M b_c/(256\sigma_w^2)} \;\leq\; e^{-\omega M},
}
for every $\omega \leq \omega_{\mathrm{c}} :=
\min\{\eta\,(\xi^*)^2\,\gamma^*/(512\sigma_w^2), \,1/2\}$ and $M \geq
\max\{32(n+2)\sigma_w^2/(\eta(\xi^*)^2 \gamma^*),\, \ln 2/\omega\}$. At
most $|\Cd[d^*]| - 1$ candidates lie
outside the class, which contains $\phi^*$; with the term $e^{-M/2}
\leq e^{-\omega M}$ the competition contributes at most
$|\Cd[d^*]|\,e^{-\omega M}$.

\emph{Filter~B.} The class fails Filter~B on the event
$\{\RSS_{\phi^\sharp} > \tau\,\RSS_{\mathrm{lin}}\}$. One has
\twopart{%
    \RSS_{\mathrm{lin}} = M\,(\xi^*)^2\hat\gamma_M
    + 2\xi^*\,\varepsilon_i^\top(I_M - P_L)\phi^*(\bm X)}{%
    + \varepsilon_i^\top(I_M - P_L)\varepsilon_i ,
}
so that, since $\operatorname{range}(L) \subseteq
\operatorname{range}[\,L \mid \phi^*(\bm X)\,]$, the failure event is
contained in
\twopart{%
    (1-\tau)\,\varepsilon_i^\top(I_M - P_L)\varepsilon_i
    - \varepsilon_i^\top(P_{\phi^\sharp} - P_L)\varepsilon_i}{%
    - 2\tau\xi^*\,\varepsilon_i^\top(I_M - P_L)\phi^*(\bm X)
    \;\geq\; \tau M (\xi^*)^2 \hat\gamma_M .
}
The left-hand side has conditional mean $(1-\tau)\sigma_w^2(M-n-1) -
\sigma_w^2$, so the event requires a deviation of at least
$D := M[\tau(\xi^*)^2\hat\gamma_M - (1-\tau)\sigma_w^2]$, and $D \geq
M\Delta_\tau/2$ on $\mathcal{H}_M$. Splitting it into three parts of
size $D/3$: with $\vartheta := \Delta_\tau/(12(1-\tau)\sigma_w^2)$,
the centred chi-square term reaches $D/3 \geq M\Delta_\tau/6$ with
probability at most $\exp(-M\min\{\vartheta^2/4,\,\vartheta/2\})$
\citep[Lemma~1]{LaurentMassart2000};
the rank-one quadratic form is non-negative, so its contribution cannot
reach $D/3$ once $M > 6\sigma_w^2/\Delta_\tau$; and the
linear term is centred Gaussian with variance
$4\tau^2(\xi^*)^2\sigma_w^2 M\hat\gamma_M = 4\tau\sigma_w^2\,(D +
(1-\tau)\sigma_w^2 M)$, so that its tail
$\exp(-D^2/(72\tau\sigma_w^2(D + (1-\tau)\sigma_w^2 M)))$ decreases in
$D$ and is at most $\exp(-M\Delta_\tau^2/(144\tau\sigma_w^2
(\Delta_\tau + 2(1-\tau)\sigma_w^2)))$.
Hence, with $\omega_{\mathrm{B}} := \min\{\vartheta^2/4,\ \vartheta/2,\
\Delta_\tau^2/(144\tau\sigma_w^2(\Delta_\tau + 2(1-\tau)\sigma_w^2))\}$, the
class fails Filter~B with conditional probability at most
$2e^{-\omega_{\mathrm{B}} M} \leq e^{-\omega M}$ on $\mathcal{H}_M$,
for every $\omega \leq \omega_{\mathrm{B}}/2$ and $M >
\max\{2\ln 2/\omega_{\mathrm{B}},\, 6\sigma_w^2/\Delta_\tau\}$: this is the
last term of~\eqref{eq:D2B_rate}, which holds with $\omega :=
\min\{\omega_{\mathrm{c}},\, \omega_{\mathrm{B}}/2\}$, and $M_1$ is the
largest of the thresholds, $M \geq 3$ and $M > n + 2$ included.
Since $\mathbb{P}(\mathcal{H}_M) \to 1$, $\mathbb{P}(\mathcal
R^{\circ}_M) \to 1$.

\emph{Depth one.} On $\mathcal{R}^{\circ}_M$, $\RSS_{\phi^\sharp} \leq
\tau\,\RSS_{\mathrm{lin}}$, so the criterion of the affine model
exceeds that of the class model by $M\ln(\RSS_{\mathrm{lin}}/
\RSS_{\phi^\sharp}) - \ln M \geq M\ln(1/\tau) - \ln M$, positive for
$M$ beyond a threshold that depends on $\tau$ only (included in $M_1$).

\emph{(ii).} Fix the states. If $\xi^*_i = 0$ then
$f_i(\bm X)$ lies in the column space of $L$, so that
$\RSS_{\mathrm{lin}} = \varepsilon_i^\top(I_M - P_L)\varepsilon_i$
and, for every $c \in \mathcal{C}$, $\RSS_c = \varepsilon_i^\top(I_M -
P_c)\varepsilon_i$. Hence $\RSS_{\mathrm{lin}}/\sigma_w^2$ is
$\chi^2_\nu$ with $\nu \geq M - n - 1$, and $q_c :=
\RSS_{\mathrm{lin}} - \RSS_c = \varepsilon_i^\top(P_c -
P_L)\varepsilon_i$, where $P_c - P_L$ is an orthogonal projection of
rank at most one: $q_c/\sigma_w^2$ is $\chi^2_1$ or zero. Filter~B
retains $\hat\phi_{i,d}$ at some depth only if $q_c \geq
(1-\tau)\,\RSS_{\mathrm{lin}}$ for some $c \in \mathcal{C}$, hence
only if
$\RSS_{\mathrm{lin}} \leq \sigma_w^2\nu/2$ or $q_c \geq
(1-\tau)\sigma_w^2\nu/2$ for some $c$. Since $\mathbb{P}(\chi^2_\nu \leq
\nu - 2\sqrt{\nu x}) \leq e^{-x}$ \citep[Lemma~1]{LaurentMassart2000},
with $x = \nu/16$ the first event has probability at most
$e^{-\nu/16}$; since $\mathbb{P}(|Z| \geq t) \leq e^{-t^2/2}$ for a
standard Gaussian $Z$, each of the others has probability at most
$e^{-(1-\tau)\nu/4}$. The union bound over $\mathcal{C}$ and $\nu \geq M - n
- 1$ give the statement.
\end{proof}

The signal-to-noise condition is also necessary for the acceptance rule, except in the case of equality: if $(\xi^*)^2\gamma^* < \sigma_w^2(1-\tau)/\tau$, then, by the law of large numbers,
$\RSS_{\phi^*}/\RSS_{\mathrm{lin}} \to \sigma_w^2/(\sigma_w^2 +
(\xi^*)^2\gamma^*) > \tau$ and Filter~B rejects the true composition
with probability tending to one. A bound on the probability of the
complement of $\mathcal{H}_M$, exponential in the number of
trajectories, is in \extt{the proof of
Corollary~\ref{cor:pipeline}}.
The constants of the
rate~\eqref{eq:D2B_rate} are loose at the
sample sizes of the experiments: for the first equation of the Gompertz system Gom (Section~\ref{ssec:setup}) the margin at depth one is $2.4 \times 10^{-5}$, and the right-hand side
of~\eqref{eq:D2B_rate} is below one only for $M > 1.6 \times 10^{6}$, at
$\sigma_w = 3.5 \times 10^{-3}$ and with $|\Cd[1]| = 331$.
Here $\xi^* = -2$, $\gamma^* = 2.36\times10^{-4}$ is estimated on the
$20\,000$ training rows, the margin is that of $\mathcal{E}_1$ with all $66$ atoms on every variable,
a lower bound for that of $\Cd[1]$ \extp{Table~\ref{tab:compat_check}}, and $\omega =
\omega_{\mathrm{c}} = 3.6\times10^{-6}$; on the pooled set of all
depths the margin is $6.5\times10^{-8}$ (Table~\ref{tab:csc_muM}).

\subsection{Pipeline consistency}
\label{sssec:pipeline_consistency}

Two candidate models $\mathcal M_c, \mathcal M_{c'}$ are
\emph{equivalent}, $\mathcal M_c \sim \mathcal M_{c'}$, if $c
\sim_{\mathrm{lin}} c'$ (Definition~\ref{def:equiv}); the class of the
true model $\mathcal M^*_i$ of a single-composition equation with
$\xi^*_i \neq 0$ is $[\mathcal M^*_i] := \{\mathcal M_c : c \in
\eqclass{\phi^*_i}\}$, and for an affine equation $\mathcal M^*_i$ is
the affine model. For each equation $i$ let $\hat{\mathcal M}_{i,M}$ be
the model returned at the selected depth $\hat d_{i,M}$, and let
$\mathcal R_{i,M} := \{\hat{\mathcal M}_{i,M} \in [\mathcal M^*_i]\}$
be the recovery event (for an affine equation, $\mathcal R_{i,M} =
\{\hat{\mathcal M}_{i,M} = \text{affine model}\}$).

\begin{corollary}[Pipeline consistency]\label{cor:pipeline}
Let the system be single-composition
(Definition~\ref{def:single_comp}), let
Assumptions~\ref{ass:sampling} and~\ref{ass:noise} hold, let the
signal-to-noise condition of Theorem~\ref{th:D2B}(i) hold for every
equation with $\xi^*_i \neq 0$, and let the depth penalty $(\ell_d)$ of
the one-shot selector $\mathcal S$ be non-decreasing in $d$. Then
\begin{equation}\label{eq:pipeline_consistency}
    \mathbb{P}\bigl(\hat d_{i,M} = d^*_i \text{ and } \mathcal R_{i,M}
    \text{ for all } i \text{ with } \xi^*_i \neq 0,
    \text{ and } \mathcal R_{i,M} \text{ for all } i \text{ with } \xi^*_i = 0\bigr)
    \;\to\; 1
    \quad \text{as } M \to \infty .
\end{equation}
For each equation with $\xi^*_i \neq 0$ there are $\omega_i > 0$ and
$M_1$ such that, for all $M \geq M_1$, on the event $\mathcal{H}_M$ of
Theorem~\ref{th:D2B}(i) with the condition on $\hat b_{c,M}$ required
for every $c \in \mathcal{C} \setminus \eqclass{\phi^*_i}$, the
conditional probability, given $\bm X$, that $\hat d_{i,M} \neq d^*_i$
or $\mathcal R_{i,M}$ fails is at most $(|\mathcal{C}| + 1)\,
e^{-\omega_i M}$. Here $\omega_i$ is the $\omega$ of
Theorem~\ref{th:D2B}(i) with the margin $\eta_i$ over $\mathcal{C}$ in
place of $\eta_{i,d^*_i}$, and $M_1$ depends on the same quantities
and on $\ell^*_i := \ell_{d^*_i} - \ell_1$
\extp{proof of Corollary~\ref{cor:pipeline}}.
\end{corollary}

The zero penalty is allowed. For the penalty $2\ln \Xi_d$ of the
code, a function of the states, the bound holds conditionally on
$\bm X$ on the realisations on which that penalty is non-decreasing
in $d$, with $M_1$ taken at the realised
$\ell^*_i$\ (end of the proof).

\phantomsection\label{app:pipeline_proof}%
We prove the corollary together with the bound announced in its
statement. For every equation with $\xi^*_i \neq 0$ let
$\mathcal{H}^{\mathcal{C}}_{i,M}$ be the event $\mathcal{H}_M$ of
Theorem~\ref{th:D2B}(i) with the bias condition required for every
$c \in \mathcal{C} \setminus \eqclass{\phi^*_i}$. The bound is the
following: there are $\omega_i > 0$ and $M_1$, depending on $n$, on the pooled margin $\eta_i$, on
$\gamma^*_i$, $\sigma_w$, $\tau$, $\xi^*_i$ and on $\ell^*_i = \ell_{d^*_i} - \ell_1$, and not on the state realisation, such that, for all $M \geq M_1$, on
$\mathcal{H}^{\mathcal{C}}_{i,M}$,
\[
    \mathbb{P}\bigl(\hat d_{i,M} \neq d^*_i \text{ or } \mathcal
    R_{i,M}^{c} \mid \bm X\bigr) \;\leq\; (|\mathcal{C}| + 1)\,
    e^{-\omega_i M} .
\]
The depth criterion is $\EBIC_{i,M}(d) = \BIC_{i,M}(d) + \ell_d$ with
$(\ell_d)$ fixed before the data and non-decreasing in $d$, so that
$\ell^*_i \geq 0$; below it is written $\ell^*$;
$\Cd$ and $\mathcal C$, the scan rule with threshold $2$ and Filter~B
are those of Section~\ref{sec:method}.

\begin{proof}[Proof of Corollary~\ref{cor:pipeline}]
Fix an equation $i$ with $\xi^* := \xi^*_i \neq 0$, write $\phi^* :=
\phi^*_i \in \Cd[d^*_i]$, $d^* := d^*_i$ and $\eta := \eta_i$, the
margin over $\mathcal{C}$ (Definition~\ref{ass:CSC}); drop the index
$i$. Let $\omega_{\mathrm{B}}$ be the constant of the proof of
Theorem~\ref{th:D2B}(i), which depends on $\Delta_\tau$, $\tau$ and
$\sigma_w$, and
$\omega_i := \min\{\eta(\xi^*)^2\gamma^*/(512\sigma_w^2),\, 1/2,\,
\omega_{\mathrm{B}}/2\}$.

\emph{Step 1 (class members live at depth $\geq d^*$).} Let $c \in \Cd \cap
\eqclass{\phi^*}$ for some $d$. By Lemma~\ref{prop:equiv_main}(b),
$c = a\phi^* + b + \langle u, x\rangle$ $\muinf$-a.e.\ with $a \neq 0$.
The difference of the two sides is real-analytic on $\mathcal{D}_0$
and vanishes $\muinf$-almost everywhere, hence on all of
$\mathcal{D}_0$ by Proposition~\ref{prop:excitation}(b)--(c), applied
to that single function: the identity holds pointwise on $\mathcal{D}_0$. Thus
$\phi^* = a^{-1}(c - b - \langle u, x\rangle) \in V_d$ and
$f = \alpha^*_0 + \langle \alpha^*, x\rangle + \xi^*\phi^* \in V_d$, so
$d \geq d^*$ by the definition of the $\sigpi$-depth. Conversely
$\phi^* \in \Cd[d^*] \cap \eqclass{\phi^*}$.

\emph{Step 2 (exact ties inside the class).} For $c \in \eqclass{\phi^*}$
the pointwise identity of Step~1 holds at every sample $x^{(k)} \in
\Omega_{\mathrm{reach}} \subseteq \mathcal{D}_0$, so the column spaces of
$[\bm 1_M \mid \bm X \mid c(\bm X)]$ and $[\bm 1_M \mid \bm X \mid \phi^*(\bm X)]$
coincide. Hence $\RSS_c = \RSS_{\phi^*}$, $\BIC_c = \BIC_{\phi^*}$, and
$c$ passes Filter~B if and only if $\phi^*$ does (this is the first step of the proof of Theorem~\ref{th:D2B}(i)).

\emph{Step 3 (out-of-class candidates lose by more than the threshold, at
every depth).} For $c \in \mathcal{C} \setminus \eqclass{\phi^*}$ the
asymptotic bias of $\mathcal M_c$ is $b_c = (\xi^*)^2\gamma^*(1 -
\rho_c^2) \geq \eta\,(\xi^*)^2\,\gamma^*$ by
Definition~\ref{ass:CSC} (the computation in the
proof of Theorem~\ref{th:D2B}(i) uses only that $c$ is a non-affine
entry outside the class, not its depth). Since every candidate model has $n+2$ parameters, the event $\{\BIC_c -
\BIC_{\phi^*} \leq 2 + \ell^*\}$ is $\{\RSS_c - \RSS_{\phi^*} \leq
(e^{(2+\ell^*)/M} - 1)\,\RSS_{\phi^*}\}$. For $M \geq 2(2+\ell^*)$,
$e^{(2+\ell^*)/M} - 1 \leq 2(2+\ell^*)/M$, so that, outside the event
$\{\RSS_{\phi^*} > 4\sigma_w^2 M\}$, of conditional probability at most
$e^{-M/2}$ \citep[Lemma~1]{LaurentMassart2000}, the right-hand side is
at most $t^* := 8(2+\ell^*)\sigma_w^2$. As in the proof of
Theorem~\ref{th:D2B}(i), with $W := M\hat b_{c,M}$, $\zeta :=
2\varepsilon_i^\top(I_M - P_c)f_i(\bm X)$ and $Q := \varepsilon_i^\top
P_c\,\varepsilon_i$, where $P_c$ is the projection onto the candidate
design, $\RSS_c - \RSS_{\phi^*} \geq W + \zeta - Q$; conditionally on the
states $\zeta$ is centred Gaussian with variance $4\sigma_w^2 W$ and
$Q/\sigma_w^2$ is $\chi^2_r$ with $r \leq n + 2$. If $W \geq 2t^*$, $\zeta
> -W/4$ and $Q < W/4$, then $\RSS_c - \RSS_{\phi^*} > W/2 \geq t^*$.
On the event $\mathcal{H}^{\mathcal{C}}_{i,M}$, on which $\hat b_{c,M}
\geq b_c/2$ for every $c \in \mathcal{C} \setminus \eqclass{\phi^*}$,
one has $W \geq M b_c/2 \geq \max\{2t^*,\, 16(n+2)\sigma_w^2\}$ for all
\[
  M \;\geq\; M_{\mathrm{c}} := \max\bigl\{\lceil 2(2+\ell^*)\rceil,\;
    \lceil 32(n+2+\ell^*)\sigma_w^2/(\eta(\xi^*)^2\gamma^*)\rceil,\;
  \lceil \ln 2/\omega_i \rceil\bigr\},
\]
with $\omega_i$ as defined above,
which does not depend on the realisation. The two tail bounds
of that proof, $\mathbb{P}(\zeta \leq -W/4 \mid \bm X) \leq
\exp(-W/(128\sigma_w^2))$ and $\mathbb{P}(Q \geq W/4 \mid \bm X) \leq
\exp(-W/(24\sigma_w^2))$, then give, outside $\{\RSS_{\phi^*} >
4\sigma_w^2 M\}$, $\mathbb{P}(\BIC_c - \BIC_{\phi^*} \leq 2 + \ell^*
\mid \bm X) \leq 2e^{-M b_c/(256\sigma_w^2)} \leq e^{-\omega_i M}$ for
$M \geq M_{\mathrm{c}}$. A union bound over $\mathcal{C} \setminus
\eqclass{\phi^*}$, with the term $e^{-M/2} \leq e^{-\omega_i M}$, gives
$\mathbb{P}(G_1'^{\,c} \mid \bm X) \leq
|\mathcal{C}|\,e^{-\omega_i M}$ for
\[
  G_1' := \bigl\{\BIC_c - \BIC_{\phi^*} > 2 + \ell^* \text{ for all } c
  \in \mathcal{C} \setminus \eqclass{\phi^*}\bigr\} .
\]

The event $\mathcal{H}^{\mathcal{C}}_{i,M}$ depends on the state samples only. By
Lemma~\ref{lem:sampling} the empirical biases $\hat b_{c,M} :=
\tfrac{1}{M}\min_{\theta}\|f_i(\bm X) - [\bm 1_M \mid \bm X \mid c(\bm
X)]\theta\|^2$ converge almost surely to $b_c$ for each of the finitely
many $c \in \mathcal{C}$. The empirical signal $\hat\gamma_M$ converges to $\gamma^*$ in the same
way, and the affine design has full column rank for all $M$ large
enough because its Gram matrix converges to a positive-definite limit
(Corollary~\ref{cor:Gram_PD}); so $\mathcal{H}^{\mathcal{C}}_{i,M}$ holds almost
surely for all $M$ large enough.

Under Assumption~\ref{ass:sampling} the
probability of $(\mathcal{H}^{\mathcal{C}}_{i,M})^{c}$ is bounded at the level of the
candidates, without the full library. For $c \in \mathcal{C}$ let
$\Sigma_c$ and $G_{c,M}$ be the population and the empirical Gram
matrices of the $n+3$ functions $(1, x_1, \ldots, x_n, c, \phi^*)$,
whose entries are bounded by $\Lambda_\Phi^2$ ($\Lambda_\Phi$ a bound on the compatible entries of $\mathcal{E}_{d_{\max}}$ over $\Omega_{\mathrm{reach}}$),
and let $\lambda_{\mathcal{C}} > 0$ be the smallest, over the finite set
$\mathcal{C}$, of the least eigenvalues of the population Gram matrices
of $(1, x_1, \ldots, x_n, c)$, positive by
Corollary~\ref{cor:Gram_PD}. Suppose $\|G_{c,M} - \Sigma_c\| \leq
\delta \leq \lambda_{\mathcal{C}}/2$ in operator norm for every $c$.
Then the affine design has full column rank (Weyl). A minimiser
$\hat\theta$ of $\theta \mapsto \tfrac1M\|\phi^*(\bm X) - [\bm 1_M \mid \bm X \mid c(\bm X)]\theta\|^2$ has a fit of squared norm at most
$4M\Lambda_\Phi^2$, hence $\|\hat\theta\|^2 \leq
8\Lambda_\Phi^2/\lambda_{\mathcal{C}}$, and the empirical and the
population quadratic forms differ at $\hat\theta$ by at most
$\delta(1 + \|\hat\theta\|^2)$; therefore
\[
  \hat b_{c,M} \;\geq\; b_c - (\xi^*)^2\,\delta\,
  \bigl(1 + 8\Lambda_\Phi^2/\lambda_{\mathcal{C}}\bigr),
  \qquad
  \hat\gamma_M \;\geq\; \gamma^* - \delta\,
  \bigl(1 + 8\Lambda_\Phi^2/\lambda_{\mathcal{C}}\bigr),
\]
the second by the same argument on the affine design. Since $b_c \geq
(\xi^*)^2\gamma^*\eta$, the event $\mathcal{H}^{\mathcal{C}}_{i,M}$ holds as soon as
$\delta \leq \delta_0$,
\[
  \delta_0 \;:=\; \min\Bigl\{\frac{\lambda_{\mathcal{C}}}{2},\;
  \frac{\eta\,\gamma^*}{2\,(1 + 8\Lambda_\Phi^2/\lambda_{\mathcal{C}})},\;
    \frac{\Delta_\tau}{2\tau(\xi^*)^2\,
  (1 + 8\Lambda_\Phi^2/\lambda_{\mathcal{C}})}\Bigr\} .
\]
Each entry of $G_{c,M}$ is the mean of $N = M/K$ independent
variables with values in $[-\Lambda_\Phi^2, \Lambda_\Phi^2]$ and mean
the corresponding entry of $\Sigma_c$ (the averages $Z_j$ of the proof
of Lemma~\ref{lem:sampling}, one per trajectory); Hoeffding's inequality with deviation
$\delta_0/(n+3)$ and a union bound over the $(n+3)^2$ entries and over
$\mathcal{C}$ give
\[
  \mathbb{P}((\mathcal{H}^{\mathcal{C}}_{i,M})^{c}) \;\leq\;
  2\,|\mathcal{C}|\,(n+3)^2
  \exp\!\Bigl(-\frac{M\,\delta_0^2}{2K\,(n+3)^2\,\Lambda_\Phi^4}\Bigr),
\]
with constants that involve the candidates one at a time and not
$p_{d_{\max}}$. The unconditional bound is the conditional one plus
$\mathbb{P}((\mathcal{H}^{\mathcal{C}}_{i,M})^{c})$; since
$\mathcal{H}^{\mathcal{C}}_{i,M} \subseteq \mathcal{H}_M$, the same
bound holds for the complement of $\mathcal{H}_M$. The bound
$\Lambda_\Phi$ enters the proof only here; for a catalogue with chains
such as $\exp\circ\exp\circ\exp$ it is so large that this bound is not
informative at the sample sizes of the experiments.

\emph{Step 4 (the true composition passes Filter~B; the affine model
loses).} Let $G_2 := \{\RSS_{\phi^*} \leq \tau\,\RSS_{\mathrm{lin}}\}$. As
in the Filter~B part of the proof of Theorem~\ref{th:D2B}(i),
$\RSS_{\phi^*}/\RSS_{\mathrm{lin}}$ converges to a limit below $\tau$
under the signal-to-noise condition $\Delta_\tau > 0$, and the
probability of $G_2^{c}$ is bounded there by
$2e^{-\omega_{\mathrm{B}} M}$ conditionally on the states, on the event $\hat\gamma_M
\geq \gamma^* - \Delta_\tau/(2\tau(\xi^*)^2)$ (part of
$\mathcal{H}^{\mathcal{C}}_{i,M}$) and for $M > 6\sigma_w^2/\Delta_\tau$. Since $\omega_i
\leq \omega_{\mathrm{B}}/2$ and $M \geq M_{\mathrm{c}} \geq \ln 2/\omega_i$,
$\mathbb{P}(G_2^{c} \mid \bm X) \leq e^{-\omega_i M}$
on $\mathcal{H}^{\mathcal{C}}_{i,M}$. On $G_2$,
$\BIC_{\mathrm{lin}} - \BIC_{\phi^*} = M\ln(\RSS_{\mathrm{lin}}/\RSS_{\phi^*})
- \ln M \geq M\ln(1/\tau) - \ln M > 0$ for $M$ beyond a threshold that depends on $\tau$ only; hence on $G_2$ the affine model has a strictly larger criterion than
$\mathcal M_{\phi^*}$ and, since $M\ln(1/\tau) - \ln M \to \infty$, the
margin exceeds $2 + \ell^*$ for $M \geq M_{\mathrm{B}}$, a threshold that
depends on $\tau$ and on $\ell^*$.

\emph{Step 5 (depth scores on $G_1' \cap G_2$).} At $d = d^*$: by Step~2
every member of $\Cd[d^*] \cap \eqclass{\phi^*}$ has $\BIC_c =
\BIC_{\phi^*}$, and by $G_1'$ every other candidate has $\BIC_c >
\BIC_{\phi^*} + 2$. In the scan of $\Cd[d^*]$ the current best is an
out-of-class candidate until the first class member $c_1$ is reached
(unless $c_1$ is the first candidate scanned); $c_1$ replaces it, since
$\BIC_{c_1} = \BIC_{\phi^*} < \BIC_{c_{\mathrm{best}}} - 2$; afterwards no candidate satisfies $\BIC_c < \BIC_{\phi^*} - 2$ (class
members tie exactly, the others exceed $\BIC_{\phi^*} + 2$), so $\hat
c_{d^*} = c_1 \in \eqclass{\phi^*}$: the first class member in enumeration
order. By $G_2$ and Step~2 it passes Filter~B, and $\BIC_{i,M}(d^*) =
\BIC_{\phi^*}$, $\EBIC_{i,M}(d^*) = \BIC_{\phi^*} + \ell_{d^*}$. (When $d^* = 1$ the depth-one arbitration of Step~4 of
Section~\ref{sec:method} compares $\hat c_1$ with the affine model and returns $\hat c_1$, since $\BIC_{\mathrm{lin}} - \BIC_{\phi^*}
> 2$ on $G_2$ for $M \geq M_{\mathrm{B}}$ by Step~4; when $d^* > 1$ it returns
either $\hat c_1$ or the affine model, both losing the depth comparison as shown next.) At $d < d^*$: $\Cd \cap \eqclass{\phi^*} = \varnothing$ by Step~1, so
$\hat c_d \notin \eqclass{\phi^*}$ whatever the scan returns, and
$\BIC_{i,M}(d) \in \{\BIC_{\hat c_d}, \BIC_{\mathrm{lin}}\}$ with both
values above $\BIC_{\phi^*} + 2 + \ell^*$ by $G_1'$ and Step~4; since
$\ell_{d^*} - \ell_d \leq \ell^*$, $\EBIC_{i,M}(d) - \EBIC_{i,M}(d^*)
> 2$. At $d > d^*$: by the same two facts $\BIC_{i,M}(d) \geq
\BIC_{\phi^*}$, with equality if and only if $\hat c_d \in
\eqclass{\phi^*}$ and it passes Filter~B, and $\ell_d \geq \ell_{d^*}$;
hence $\EBIC_{i,M}(d) \geq \EBIC_{i,M}(d^*)$, with equality only if
moreover $\ell_d = \ell_{d^*}$.

\emph{Step 6 (smallest minimiser).} By Step~5 the function $d \mapsto
\EBIC_{i,M}(d)$ attains its minimum at $d^*$, strictly larger values at
every $d < d^*$, and values at least as large at every $d > d^*$
(strictly larger when $\ell_d > \ell_{d^*}$); the first minimum in increasing depth order is therefore
$d^*$: $\hat d_{i,M} = d^*$ and $\hat{\mathcal M}_{i,M} = \mathcal
M_{\hat c_{d^*}} \in [\mathcal M^*_i]$. Steps~3--4 give the rate
$(|\mathcal{C}| + 1)e^{-\omega_i M}$, conditionally on the states on
$\mathcal{H}^{\mathcal{C}}_{i,M}$ for $M \geq \max\{M_{\mathrm{c}}, M_{\mathrm{B}}\}$.
The largest of $M_{\mathrm{c}}$, $M_{\mathrm{B}}$, $6\sigma_w^2/\Delta_\tau$ and $n+3$ is the
threshold called $M_1$ in the bound above. With $\ell_d
\equiv 0$, the unpenalised criterion, the over-depth ties are exact
and $d^*$ is their smallest minimiser.

Steps~1 to~6 use the penalty only through the inequalities $\ell_1
\leq \ell_d$ for $d < d^*$ and $\ell_d \geq \ell_{d^*}$ for $d > d^*$
and through the value of $\ell^*$, and their probabilities are
conditional on $\bm X$. They therefore apply to a penalty that is a
function of the states, $\ell_d = \ell_d(\bm X)$: the bound holds for
every realisation in $\mathcal{H}^{\mathcal{C}}_{i,M}$ on which
$\ell_d(\bm X)$ is non-decreasing in $d$ and $M \geq
M_1(\ell^*(\bm X))$, where $M_1(\cdot)$ is the threshold above as a
function of $\ell^*$, which is non-decreasing. This is the selector
$\mathcal S$, on the sets $\Cd$, with the penalty of the code, not
the code (Appendix~\ref{ssec:code_vs_selector}). For that penalty,
$2\ln \Xi_d$ with $1 \leq \Xi_d \leq \bar\Xi_d$, the number of entries
enumerated when all the atoms are offered on every variable,
$\ell^*(\bm X) \leq 2\ln \bar\Xi_{d^*}$, and $M_1(2\ln
\bar\Xi_{d^*})$ is a threshold that does not depend on the
realisation.

\emph{Step 7 (affine equations).} If $\xi^*_i = 0$, by Theorem~\ref{th:D2B}(ii),
whose bound tends to one because $|\mathcal{C}|$ is fixed, with probability tending to one
$\RSS_{\hat c_d} > \tau\RSS_{\mathrm{lin}}$ at every scanned depth $d \in \{1, \ldots, d_{\max}\}$. On
this event $\BIC_{i,M}(d) = \BIC_{\mathrm{lin}}$ for every
$d$, so $\EBIC_{i,M}(d) = \BIC_{\mathrm{lin}} + \ell_d$ is smallest at $d = 1$ (if $\ell_d = \ell_1$ for some $d > 1$, depth $1$ is still the smallest minimiser),
$\hat d_{i,M} = 1$ and the output is the affine model:
$\mathcal R_{i,M}$ holds with probability tending to one.

\emph{Step 8 (joint statement).} A union bound over the $n$ equations
combines Steps~6 and~7.
\end{proof}

When $d^* = 1$, the event $\mathcal{R}^{\circ}_M$ of
Theorem~\ref{th:D2B}(i) says that the selected candidate belongs to
$\Cd[1] \cap \eqclass{\phi^*}$, and this set is described by
Corollary~\ref{cor:classes_depth_one}: it contains $\phi^*$ and at
most three other entries
\extp{Section~\ref{par:classes_list}}, all of which give the
model of $\phi^*$. For
an equation of depth one the class determines the term up to its
sign, except in the pairs $1/(c + |x_j|)$, $x_j/(c + |x_j|)$.

With noise-free data, $y_i = f_i(\bm X)$, on an equation with
$\xi^*_i \neq 0$ of a single-composition system and under
Assumption~\ref{ass:sampling}, the candidates with zero residual are,
almost surely for all $M$ large enough, the members of
$\eqclass{\phi^*_i}$, which occur only at depths $d \geq d^*_i$: for
every other candidate $\RSS_c/M \to b_c = (\xi^*_i)^2 \gamma^*_i
(1 - \rho_c^2) > 0$ (Lemma~\ref{prop:equiv_main}), with no condition
on the margin or on the signal strength. In floating point the choice
among them is made by the rules for noise-free data of
Section~\ref{sec:method} (Appendix~\ref{par:guard_evidence}).

\section{Numerical experiments}\label{sec:numerics}

The experiments are in five parts: the benchmark and the protocol
(Section~\ref{ssec:setup}), the library on one trajectory and on the
whole depth-one dictionary{} (Section~\ref{ssec:general_layer}), the verification of the theory
with exact regressors (Section~\ref{ssec:theory_check}), the comparison
with other methods without noise (Section~\ref{ssec:noiseless}), and
measured states (Section~\ref{ssec:noise}).

\subsection{Benchmark and protocol}\label{ssec:setup}

All data are synthetic; the benchmark systems, the protocol and the
tables are in \extt{Appendix~\ref{app:experiments}}. The benchmark has $11$ systems of dimension at most three,
six polynomial (Lotka--Volterra LV, Van der Pol VdP, Duffing Duf,
Sel'kov Sel, Lorenz Lor, FitzHugh--Nagumo in classical form FHNp) and
five non-polynomial (a Hill-type gene-regulation model Hill, Gompertz
Gom, FitzHugh--Nagumo in sigmoid form FHNs, Goodwin Gdw, a damped
pendulum with a Gaussian force Pen), of nominal depth $1$ and~$2$, the length of the nonlinear term as written.
Nine systems are single-composition with on-grid parameters
(Definition~\ref{def:single_comp}; for Hill and FHNs, \extt{Appendix~\ref{app:hill_identity}}). In the other two the true term is
not a candidate: in Gdw the constant $0.0625$ of its Hill-type term is not
on the grid, and in Pen the second equation has two non-polynomial
mechanisms.

The trajectories are integrated with an explicit Runge--Kutta method of order $5(4)$ (relative tolerance $10^{-10}$, absolute tolerance $10^{-12}$, maximum step $0.05$). Models are fitted on $20$ training trajectories and scored
on $5$ held-out trajectories by the relative test error
$e_{\mathrm{test}} = \|\hat{\bm B} - \bm B\|_F/\|\bm B\|_F$ between
reference and predicted derivatives. Without measurement noise on the states ($\sigma = 0$, with $\sigma$ its standard deviation) target and
reference are the vector field evaluated at the exact states, so that
no derivative is estimated.{}
We use $d_{\max} = 3$ and $|\cFc| = 66$
atoms per variable; the threshold $\tau$, the search penalty and the
constant $\kappa$ of the rounding floor
\extp{Appendix~\ref{ssec:numerical_rules}} were fixed once for all
systems, on this benchmark, and no system was held out. Under noise the counts of Table~\ref{tab:noise_class} are the same for
every $\tau$ between $0.70$ and $0.90$; at $\tau = 0.95$ three affine equations accept a non-affine term on $3$ to $5$ of $30$ seeds
\extp{Appendix~\ref{app:benchmarks}}. With the true parameter swept over $16$ values on four systems ($\sigma = 0$), the six that are on the grid are recovered; on the ten off the grid the returned entry is the one most correlated with the true term at its depth, each
time a chain of another structure
\extp{Appendix~\ref{ssec:grid_sensitivity}, Table~\ref{tab:offgrid}}; the test error on
the equation is between $5.2 \times 10^{-5}$ and $8.3 \times 10^{-3}$
(Appendix~\ref{ssec:grid_sensitivity}).

The compared methods are the \emph{Oracle} (least squares with the true
nonlinear terms of each equation supplied as columns{} beside the affine
part), \emph{Poly~$D$} (polynomial SINDy: sequentially thresholded
least squares, STLSQ, on the monomials of degree at most $D = 5$) and
\emph{PySR} (symbolic regression, median of five seeds; configuration
in \extt{Appendix~\ref{ssec:pysr_config}}). $\sigpi$-SINDy
takes between $66$ and $824$ seconds per system, against $0.1$ to $0.8$
for the polynomial baseline
\extp{Table~\ref{tab:computational_cost}}; the number of chains at
depth $d$ grows as $n\,|\cFc|^d$, and the experiments stop at $n = 3$
and $d_{\max} = 3$. The code of the experiments was written and
checked with the assistance of Claude (Anthropic); all results are
produced by running this code, which is in the archive with the result
files.

\subsection{The library on one trajectory and on the whole dictionary}
\label{ssec:general_layer}

On single trajectories of LV the five-entry design of
Example~\ref{ex:LV_orbit} is singular to the accuracy of the
integration while the candidate designs are not, and $\sigpi$-SINDy
recovers both equations from each trajectory alone
\extp{Table~\ref{tab:LV_orbit}}. By contrast, the whole depth-one
dictionary, reduced
to a basis of its span by removing the exact
relations of Theorem~\ref{th:depth_one}, has $258$ to $736$ columns and
numerical rank $70$ to $378$ on the data, which therefore do not excite
it in double precision (Section~\ref{ssec:restriction}). On this basis we run two standard sparse regressions that are not constrained to an affine part and a single term: forward regression orthogonal least squares (FROLS)~\citep{ChenBillingsLuo1989FROLS,Billings2013} and STLSQ. Without noise they return the support of the Oracle on $0$ and $3$ of the $10$ nonlinear equations whose Oracle entry is in $V_1$ (STLSQ also with its threshold chosen a posteriori), and under noise only on affine equations \extp{Appendix~\ref{ssec:baselines_E1}}.

\subsection{Verification of the theory}\label{ssec:theory_check}

Within the regression model of Assumption~\ref{ass:noise} we examine the
implemented selector conditionally on the states, at the sample sizes of the experiments. The states of the
noiseless data set are
held fixed, at fixed $N$, with exact regressors and
$30$ realisations of independent Gaussian noise on the target. On
three equations (FHNp, Hill, VdP), at four sample sizes, class and
depth are recovered on all realisations, with and without the search
penalty (Table~\ref{tab:theory_check}(a)). Two affine equations (the second of Hill, the first of VdP)
are returned as affine on all realisations, with and without the
penalty, the case of Theorem~\ref{th:D2B}(ii).

On the first equation
of Gom (Table~\ref{tab:theory_check}(b)), whose margin is small
(Section~\ref{sssec:depth_d_recovery}), recovery depends on the sample size: with all $20\,000$
rows it holds on $30$, $30$ and $29$ of $30$ realisations at the three
noise levels below the threshold $\sigma_{w,\mathrm{crit}}$ (defined below), the largest being three times the
level induced by $\sigma = 10^{-2}$; with one row in $33$ at that
level it falls to $4$ of $30$ \extp{Table~\ref{tab:gom_grid}}. Every
realisation lost in that cell fails in the depth-one scan, none at Filter~B or
in the depth selection. Without the search penalty a depth
above the true one is selected on $6$ to $27$ of $30$ realisations in eight of the nine cells. Above the threshold $\sigma_{w,\mathrm{crit}} =
|\xi^*|(\hat\gamma_M\tau/(1-\tau))^{1/2}$ of the signal-to-noise
condition of Section~\ref{sssec:depth_d_recovery}, with $\xi^* = -2$
and $\tau = 0.9$ ($0.092$, $0.11$ and $0.086$ at the three values of
$M$), the equation is
returned as affine on every realisation, with and without the penalty,
as that condition predicts.

In Table~\ref{tab:theory_check}, where $d_{\max} = 3$, the rows used
in~(a) are an eighth, a quarter, half and all of the $M$ training
rows of the system (FHNp: $1500$, $3000$, $6000$, $M = 12\,000$; Hill
and VdP: $3750$, $7500$, $15\,000$, $M = 30\,000$); for the two affine equations the count is of the
realisations returned as affine. In~(a) and at the two lower levels of~(b),
$\sigma_w$ is the standard deviation{} $\sigma_{\mathrm{eff}}${} that the measurement noise
induces on a weak-form target row (Section~\ref{ssec:noise}): $\sigma = 10^{-2}$ in~(a), $\sigma = 10^{-3}$ and $10^{-2}$ in~(b) \extp{Appendices~\ref{sec:robustness} and~\ref{ssec:estimator_scope}}. The cells of~(b) are detailed in
\extt{Table~\ref{tab:gom_grid}}.

\begin{table}[t]
\centering
\caption{The selector, as implemented, conditionally on the states: exact regressors, Gaussian noise of standard deviation $\sigma_w$ on the target, $30$ realisations per cell.}
\label{tab:theory_check}
\vspace{2.5pt}%
\small
\setlength{\tabcolsep}{4pt}
\nointerlineskip
\noindent\begin{minipage}[t]{0.51\linewidth}
\begin{tabular*}{\linewidth}[t]{@{\extracolsep{\fill}}llcccc@{}}
\toprule
\multicolumn{6}{@{}l@{}}{\makebox[0pt][l]{\parbox[t]{\linewidth}{\raggedright (a) Class and depth recovered with\,/\,without the search penalty
(realisations, of $30$)\strut}}} \\
\midrule
 & & \multicolumn{4}{c}{rows used} \\
\cmidrule(l){3-6}
Equation & $\sigma_w$ & $M/8$ & $M/4$ & $M/2$ & $M$ \\
\midrule
FHNp (1) & $1.5\times10^{-3}$ & 30/30 & 30/30 & 30/30 & 30/30 \\
Hill (1) & $1.9\times10^{-3}$ & 30/30 & 30/30 & 30/30 & 30/30 \\
VdP (2) & $1.9\times10^{-3}$ & 30/30 & 30/30 & 30/30 & 30/30 \\
Hill (2), affine & $1.9\times10^{-3}$ & 30/30 & 30/30 & 30/30 & 30/30 \\
VdP (1), affine & $1.9\times10^{-3}$ & 30/30 & 30/30 & 30/30 & 30/30 \\
\bottomrule
\end{tabular*}
\end{minipage}\hfill
\begin{minipage}[t]{0.44\linewidth}
\begin{tabular*}{\linewidth}[t]{@{\extracolsep{\fill}}lccc@{}}
\toprule
\multicolumn{4}{@{}l@{}}{\makebox[0pt][l]{\parbox[t]{\linewidth}{\raggedright (b) Gom (1): recovered with the penalty\,/\,\allowbreak over-depth without it
(realisations, of $30$)\strut}}} \\
\midrule
$\sigma_w$ & $M = 20\,000$ & $M = 2000$ & $M = 607$ \\
\midrule
$3.5\times10^{-4}$ & 30/0 & 30/6 & 30/15 \\
$3.5\times10^{-3}$ & 30/19 & 29/21 & 15/25 \\
$1.1\times10^{-2}$ & 29/25 & 25/15 & 4/27 \\
$1.8\times10^{-1}$ & affine & affine & affine \\
\bottomrule
\end{tabular*}
\end{minipage}
\end{table}

\subsection{Comparison with other methods}\label{ssec:noiseless}

Class membership is decided numerically: the returned model is in the class of the
Oracle when their correlation, after removal of the affine parts,
exceeds $1 - 10^{-10}$
\extp{Appendix~\ref{app:benchmarks}}; Table~\ref{tab:main} reports
this test.
In the table ``$\checkmark$'' marks the systems on which the class of
every equation is recovered and ``$\approx$'' the two systems whose true term is not a candidate, where the test fails on the nonlinear equation. The last column gives the median outcome of the same test over five PySR seeds; where the
equations of a system differ, the marks are given equation by equation
($\times$: not recovered). At
$\sigma = 0$ the Oracle is exact to rounding on every system, and its
column is omitted; $e$ is the test error $e_{\mathrm{test}}$ of Section~\ref{ssec:setup}.

\begin{table}[t]
\centering
\caption{Noiseless regime ($\sigma = 0$, exact derivatives, $d_{\max}=3$; polynomial baseline: STLSQ at $D=5$); symbols in Section~\ref{ssec:noiseless}.}
\label{tab:main}
\vspace{2.5pt}%
\small
\begin{minipage}{0.82\linewidth}
\begin{tabular*}{\linewidth}{@{\extracolsep{\fill}} l c c c c c @{}}
\toprule
 & \multicolumn{3}{c}{test error $e$} & \multicolumn{2}{c}{recovered} \\
\cmidrule(lr){2-4}\cmidrule(l){5-6}
ID & Poly & $\sigpi$-SINDy & PySR & $\sigpi$-SINDy & PySR \\
\midrule
\multicolumn{6}{@{}l}{\emph{Polynomial}} \\
LV & $<10^{-13}$ & $<10^{-13}$ & $<10^{-13}$ & $\checkmark$ & $\checkmark$ \\
VdP & $<10^{-13}$ & $<10^{-13}$ & $<10^{-13}$ & $\checkmark$ & $\checkmark$ \\
Duf & $<10^{-13}$ & $<10^{-13}$ & $<10^{-13}$ & $\checkmark$ & $\checkmark$ \\
Sel & $<10^{-13}$ & $<10^{-13}$ & $2.8\times10^{-8}$ & $\checkmark$ & $\checkmark$ \\
Lor & $<10^{-13}$ & $<10^{-13}$ & $8.8\times10^{-9}$ & $\checkmark$ & $\checkmark$ \\
FHNp & $<10^{-13}$ & $<10^{-13}$ & $1.7\times10^{-7}$ & $\checkmark$ & $\checkmark$ \\
\midrule
\multicolumn{6}{@{}l}{\emph{Non-polynomial}} \\
Hill & $1.2\times10^{-2}$ & $<10^{-13}$ & $1.4\times10^{-4}$ & $\checkmark$ & $\times$/$\checkmark$ \\
Gom & $1.5\times10^{-4}$ & $<10^{-13}$ & $6.5\times10^{-8}$ & $\checkmark$ & $\checkmark$ \\
FHNs & $2.3\times10^{-2}$ & $<10^{-13}$ & $4.7\times10^{-4}$ & $\checkmark$ & $\times$/$\checkmark$ \\
Gdw & $1.5\times10^{-1}$ & $5.2\times10^{-3}$ & $1.1\times10^{-2}$ & $\approx$ & $\times$/$\checkmark$/$\checkmark$ \\
Pen & $2.2\times10^{-1}$ & $8.1\times10^{-2}$ & $1.2\times10^{-8}$\,$^{\dagger}$ & $\approx$ & $\checkmark$ \\
\bottomrule
\end{tabular*}

\smallskip
{\footnotesize $^\dagger$ Pen: the median-seed
expression recovers both mechanisms exactly. A mark in the last column is the median over five seeds: on Pen, and on the first equation of FHNp, three are in the class, and on Pen two and four in two other campaigns \extp{Table~\ref{tab:pysr_rec}, Appendix~\ref{ssec:pysr_config}}.\par}
\end{minipage}
\end{table}

$\sigpi$-SINDy recovers the nine single-composition systems exactly,
the composed nonlinearities of Hill, $2/(1 + x_2^4)$, and of FHNs,
$2/(1 + e^{-2x_2})$, among them; on Gdw and Pen it returns an
approximation from the library
(Table~\ref{tab:main}). Polynomial SINDy is exact on the six polynomial
systems only. With exact data the depth is set by the two rules of
Section~\ref{sec:method}, with which Table~\ref{tab:main} is obtained;
the criterion alone
would select a deeper
surrogate on nine of the twenty equations of depth at most one
\extp{Appendix~\ref{par:guard_evidence}}. In the configuration
of Table~\ref{tab:main}, whose operator set has no unary power or
inverse operator, PySR does not return the composed nonlinearities of
Hill and FHNs; with unary inverse, square and cube operators added it
returns that of Hill on one of five seeds and that of FHNs on none
\extp{Table~\ref{tab:pysr_rec} and
Appendix~\ref{ssec:pysr_config}}. PySR is compared on noise-free
data. Exhaustive symbolic regression is formulated for one variable; FFX and SISSO are not compared.

\subsection{Measured states}\label{ssec:noise}

In the remaining experiments the states are measured with additive noise
of standard deviation $\sigma$, and both target and regressors are
formed through the weak form~\citep{Messenger2021WeakSINDy}: target and
library are integrated against compactly supported test functions
\extp{Appendix~\ref{ssec:weakform_conventions}}. The reference
derivatives of the test error are weak-form estimates from the noisy
trajectories as well, so that the error contains the noise of the
reference. The noise enters the target linearly, as Gaussian noise,
but it also enters the regressors, as an errors-in-variables
perturbation, and the rows are correlated. Assumption~\ref{ass:noise} fails in these two respects, and the training noise is drawn with the seed of the initial conditions \extp{Appendix~\ref{app:benchmarks}}: these experiments are outside the
regime of Section~\ref{sec:pipeline_recovery}. The number of
trajectories is fixed ($N = 20$, with $30$ test functions each: $M =
600$ rows per equation). The library is restricted, and its candidates are counted, once for each system on the noise-free data, from which the state ranges are taken; computed from the noisy states of each seed, the atoms offered and the counts at depths one and two are the same, and the count at depth three changes by at most $19$ entries \extp{Appendix~\ref{ssec:numerical_rules}}. The noise level is absolute, with
signal-to-noise ratios (standard deviation of a state variable over
$\sigma$) from about one hundred to several thousand at $\sigma =
10^{-3}$, ten times smaller at $10^{-2}$.

In the Monte Carlo study at $\sigma \in \{10^{-3}, 10^{-2}\}$ ($30$
seeds; \extt{Table~\ref{tab:noise}}) the test error of $\sigpi$-SINDy is close to
that of the Oracle on the ten systems other than Pen (ratio of the
mean errors: median $1.000$ over the $20$ cells, largest $1.081$, on
Gdw), while the polynomial baseline exceeds the Oracle on every
non-polynomial system; on Pen the error of $\sigpi$-SINDy is $0.152$ at both levels (mean over the $30$ seeds; $8.1\times10^{-2}$ on the draw of Table~\ref{tab:main}), a model
error, the Oracle being given both mechanisms. Under noise this metric does not discriminate
structure: on Gom the ratio is $1.002$ at $\sigma = 10^{-3}$, with the
class lost on $29$ of $30$ seeds.
Table~\ref{tab:noise_class} reports
the seeds on which the class is recovered, for the twelve nonlinear
equations of the single-composition systems: on at least $29$ of $30$ seeds for eleven
of them at $\sigma = 10^{-3}$ and for ten at $10^{-2}$. In the table, $\eta$ is an estimate of the pooled
separation margin of the equation, on the catalogue with all $66$ atoms on every variable and on the noise-free pointwise training
rows \extp{Tables~\ref{tab:structural_ext} and~\ref{tab:csc_muM}}; for Gom the margin at depth one is $2.4\times10^{-5}$
(Section~\ref{sssec:depth_d_recovery}), and on Duf, FHNp, Hill, FHNs and the third equation of Lor the entry that attains $\eta$ contains atoms that are not offered in the runs. The ten affine equations are returned as
affine, no term being added, on all seeds at both levels; on Gdw and
Pen a proxy composition replaces the true one
at both levels \extp{Table~\ref{tab:structural_ext}}.
\begin{table}[t]
\centering
\caption{Measured states: seeds, of $30$, with the class of the nonlinear term recovered at $\sigma = 10^{-3}$ and $10^{-2}$; $\eta$: pooled separation margin, all $66$ atoms, noise-free pointwise rows (Definition~\ref{ass:CSC}).}
\label{tab:noise_class}
\vspace{2.5pt}
\small
\begin{tabular}{@{} l cccccc @{}}
\toprule
Equation & LV (1) & LV (2) & VdP (2) & Duf (2) & Sel (1) & Sel (2) \\
\midrule
$\eta$ & $4.4\times10^{-3}$ & $4.4\times10^{-3}$ & $2.3\times10^{-4}$ & $1.4\times10^{-8}$ & $1.3\times10^{-3}$ & $1.3\times10^{-3}$ \\
$\sigma = 10^{-3}$ & 30 & 30 & 30 & 30 & 30 & 30 \\
$\sigma = 10^{-2}$ & 30 & 30 & 30 & 29 & 30 & 30 \\
\midrule
Equation & Lor (2) & Lor (3) & FHNp (1) & Hill (1) & Gom (1) & FHNs (1) \\
\midrule
$\eta$ & $6.4\times10^{-3}$ & $6.9\times10^{-3}$ & $8.8\times10^{-8}$ & $5.0\times10^{-5}$ & $6.5\times10^{-8}$ & $1.3\times10^{-4}$ \\
$\sigma = 10^{-3}$ & 30 & 30 & 30 & 30 & 1 & 30 \\
$\sigma = 10^{-2}$ & 30 & 30 & 30 & 18 & 0 & 30 \\
\bottomrule
\end{tabular}
\end{table}

Under
state noise, on the nine single-composition systems, the unpenalised
criterion overshoots the true depth on $78$ of the $1140$ equation--seed
pairs of the two levels ($6.8\%$), and the criterion of Step~5 on $6$ ($0.5\%$); on Gdw
and Pen the reference depth is
the nominal one \extp{Table~\ref{tab:overdepth}}. On Hill the loss of the class is
due to the noise of the regressors: on its first equation at $\sigma =
10^{-2}$ the class is recovered on $29$ of $30$ seeds with noise-free
regressors against $18$ with noisy ones, and more trajectories do not
close the gap ($22$ and $24$ of $30$ at $N = 100$ and $N = 200$, where the criterion of Step~5 overshoots the true depth on $7$ and $6$;
\extt{Appendix~\ref{ssec:regressor_noise}}). On Gom, which is of depth one, a depth-one atom of the family
\texttt{inv} replaces the true term on $28$ seeds at $10^{-3}$ and on
$22$ at $10^{-2}$. On the weak-form rows the most frequent
substitute is almost collinear with the true term even without
noise (correlation $0.999996$ after removal of the affine parts,
against $0.999012$ on the pointwise rows on which the margin is
computed), so that the weak-form design separates less; the equation is
also lost when only the target, or only the regressors,
are noisy \extp{Appendix~\ref{ssec:structural_noise}}.
With noise proportional to the standard deviation of each state
variable the outcome on Gom, Hill and Lor is that of $\sigma = 10^{-3}$ and $10^{-2}$
\extp{Table~\ref{tab:rel_noise}}.

\section{Conclusion}\label{sec:conclusion}

We studied a library of compositions of elementary functions in three
steps. By construction, the library represents the separable systems
whose chains have their parameters on the grid. At depth one, on the grid of the experiments, its linear
relations and a basis of its span are known in closed form. Data from initial conditions spread over a set
with interior excite every linearly independent analytic family, with
probability one as soon as the trajectories are as many as the
functions, while data from one orbit need not. A regression on the
whole library being numerically ill-posed, $\sigpi$-SINDy fits one
composition per equation. For an idealised version of its
selector, with exact regressors and Gaussian target noise, and for
single-composition equations above a signal-to-noise threshold, the
depth is recovered, and the composition up to rescaling and affine
shift, with probability tending to one. On the benchmark the method
recovers exactly, from exact data, the nine single-composition
systems, whose parameters are on the grid. With exact regressors and noise on the target, the one equation tested on both sides of the signal-to-noise threshold is recovered below it with all the rows, on at least $29$ of $30$ realisations, and returned as affine above it.
With measured states the class of the nonlinear term is recovered for
all but one
of the twelve nonlinear equations of the single-composition systems at the lower noise
level, and for all but two at the higher (on at least $29$ of $30$
seeds).

The experiments locate the gap between theory and practice in the
weak-form regime, with noisy regressors and few, correlated rows: with
measured states, support recovery is known for a fixed library
containing the true model, below a critical noise level or after
smoothing the data~\citep{MessengerBortz2025Consistency}, not
for the selection of a composition and of its depth. Model selection in this regime, in which Gom and, at the higher level, Hill lose the class, is the first direction of future work; estimation in the weak form under
errors in variables is treated by~\citet{Bortz2023WENDy} for a known
model structure. The other directions are the classification of
the linear relations at depth two, several compositions per equation,
quantitative bounds on the excitation, and a continuous refinement
of the parameters after the discrete
selection~\citep{AdamSINDy2026}. With continuous parameters the classes are no longer
separated as the theorem requires: chains of another
structure than the true one reach a correlation with the true term above $1 -
3\times10^{-9}$ on FHNs and Gom, two of the four systems of the off-grid sweep of Section~\ref{ssec:setup}
\extp{Appendix~\ref{ssec:grid_sensitivity}}.

\section*{Declaration of generative AI and AI-assisted technologies in the manuscript preparation \mbox{process}}

During the preparation of this work the authors used Claude
(Anthropic) in order to assist in drafting and organising the text and
to improve its readability and language, to check derivations, to assist in writing and checking
the code of the experiments, and to assist in the search and
verification of bibliographic references. After using this tool, the
authors reviewed and edited the content as needed and take full
responsibility for the content of the published article.

\section*{Data availability}

The code of the identification pipeline, the benchmark drivers and the
result files behind every table are deposited in a public repository
(Zenodo, \url{https://doi.org/10.5281/zenodo.24687799}).
The archive includes a README that
maps each table to the file and script that produce it
\extp{Appendix~\ref{sec:code}}.
\setcounter{section}{0}
\renewcommand{\thesection}{\Alph{section}}
\setcounter{table}{0}
\renewcommand{\thetable}{S\arabic{table}}
\makeatletter
\@ifundefined{theHsection}{}{\renewcommand{\theHsection}{app.\Alph{section}}%
  \renewcommand{\theHtable}{app.\arabic{table}}}
\makeatother

\refstepcounter{section}
\section*{Appendix~\thesection. Experiments}\label{app:experiments}

\subsection{Benchmark and protocol}\label{app:benchmarks}

Initial conditions are drawn independently from the uniform law on the
box of each system, the $20$ training ones and then the $5$ test ones
from one generator with seed $s$: $s = 42$ in Table~\ref{tab:main} and
in the off-grid sweep, $s = 42, \ldots, 71$ in the noise studies, where
the seed changes both the initial conditions and the noise. In the
experiments with exact regressors (Tables~\ref{tab:theory_check}
and~\ref{tab:gom_grid}) the initial conditions are those of
Table~\ref{tab:main} and the seed changes only the noise on the target.
The training noise uses a second generator with the same seed $s$, hence
the pseudo-random sequence that produced the initial conditions; the noise on the test trajectories uses the seed $s + 1000$. The training noise is therefore not independent of the initial conditions in the sense of Assumption~\ref{ass:noise}; with exact regressors, where the initial conditions are fixed, the question does not arise.

\emph{Class test.} The \emph{deflated correlation} of
two fitted models is $\rho := |a^\top b|/(\|a\|\,\|b\|)$, where $a :=
(I_M - UU^\top)\,Z\hat\xi$ is the fitted value of the first model,
with design $Z$ (the constant, the states and its non-affine columns)
and least-squares coefficients $\hat\xi$, after projection on the
orthogonal complement of the affine span, $U$ being an orthonormal
basis of the column space of $[\,\bm 1_M \mid \bm X\,]$, and $b$ is
the same vector for the second model; $\rho := 1$ when both norms are
below $10^{-12}\,\|y\|$ and $\rho := 0$ when only one is. An equation
is recovered in class
when the deflated correlation of the returned model with the Oracle
exceeds $1 - 10^{-10}$, and in class and support when, in addition, it
has as many non-affine terms as the Oracle; this is a criterion on the
fitted functions, not the equivalence of Definition~\ref{def:equiv}.

\emph{Compared methods.}\phantomsection\label{ssec:poly_baseline} The
polynomial baseline (Poly~$D$) is sequentially thresholded least squares
(STLSQ) on the monomials of degree at most $D$: columns scaled to unit
norm on the training rows, ten iterations, a relative threshold $|\xi_k|
< \lambda \max_k |\xi_k|$ applied to every column, the constant
included, and $\lambda$ chosen by the criterion~\eqref{eq:BIC_def} among
eleven values between $10^{-6}$ and $10^{-1}$.
At $\sigma = 0$ STLSQ reaches the rounding floor on the six polynomial
systems at $D = 3$ and $D = 5$; on the non-polynomial ones $D = 5$
gives the lower test error on every system except Gdw, and it is the
degree used throughout.

\emph{Filter B sensitivity.} The threshold was varied over $\tau \in
\{0.70, 0.75, 0.80, 0.85, 0.90, 0.95\}$. At $\sigma = 0$ and $d_{\max} =
2$ the test error of the eleven systems is the same at every $\tau$. Under
noise, at $d_{\max} = 3$ and with the criterion of Step~5, the campaign
at $\tau = 0.90$ was re-scored at the other thresholds, the scan not
depending on $\tau$. For every $\tau \leq 0.90$ the class count of each
of the $48$ equation--noise cells is that of $\tau = 0.90$, and depth,
selected entry and test error are the same seed by seed on $47$ of them;
the exception is the first equation of Gom at $\sigma = 10^{-2}$, which
is out of class at every $\tau$. At $\tau = 0.95$ four affine cells
accept a non-affine term on $3$ to $5$ of $30$ seeds (the second
equation of Hill and the third of Gdw at $10^{-2}$, the first of Lor at
both levels): $0.9$ is the largest value tested at which the ten affine
equations are returned as affine on every seed.

\emph{Benchmark systems.} For each system, the IC box is the
initial-condition box, $T$ the horizon and $\Delta t$ the sampling step.

\paragraph*{LV --- Lotka--Volterra} \citep{Murray1993MathBio}.
Polynomial, $d^* = 1$, $n = 2$; IC box $[0.5, 3]^2$, $T = 15$,
$\Delta t = 0.01$.
\[
  \dot x_1 = 1.5\,x_1 - x_1 x_2, \qquad
  \dot x_2 = -x_2 + 0.5\,x_1 x_2 .
\]
\paragraph*{VdP --- Van der Pol} \citep{VanDerPol1926Relaxation}.
Polynomial, $d^* = 1$, $n = 2$; IC box $[-2, 2]^2$, $T = 15$,
$\Delta t = 0.01$; $\mu = 1$.
\[
  \dot x_1 = x_2, \qquad
  \dot x_2 = \mu\,(1 - x_1^2)\,x_2 - x_1 .
\]

\paragraph*{Duf --- Duffing}
\citep{Duffing1918Erzwungene, GuckenheimerHolmes1983Nonlinear}.
Polynomial, $d^* = 1$, $n = 2$; IC box $[-1.5, 1.5]^2$, $T = 15$,
$\Delta t = 0.01$; $\delta = 0.3$, $\alpha = -1$, $\beta = 1$.
\[
  \dot x_1 = x_2, \qquad
  \dot x_2 = -\delta x_2 - \alpha x_1 - \beta x_1^3 .
\]

\paragraph*{Sel --- Sel'kov} \citep{Selkov1968Glycolysis}.
Polynomial, $d^* = 1$, $n = 2$; IC box $[0.1, 2]^2$, $T = 30$,
$\Delta t = 0.01$; $a = 0.08$, $b = 0.6$.
\[
  \dot x_1 = -x_1 + a x_2 + x_1^2 x_2, \qquad
  \dot x_2 = b - a x_2 - x_1^2 x_2 .
\]

\paragraph*{Hill --- Hill genetic}
\citep{Griffith1968Negative, Hill1910Possible}.
Non-polynomial (inverse-power composition, Hill), $d^* = 2$, $n = 2$;
IC box $[0, 3]^2$, $T = 15$,
$\Delta t = 0.01$; $\alpha = 2$, $n_H = 4$, $\beta = 1$,
$\gamma = 0.8$, $\delta = 1$.
\[
  \dot x_1 = \frac{\alpha}{1 + x_2^{\,n_H}} - \beta x_1, \qquad
  \dot x_2 = \gamma x_1 - \delta x_2 .
\]

\paragraph*{Gom --- Gompertz}
\citep{Gompertz1825Nature, Gerlee2013Model}.
Non-polynomial (logarithmic), $d^* = 1$, $n = 2$; IC box
$[0.5, 2.5] \times [-1, 1]$, $T = 10$, $\Delta t = 0.01$.
\[
  \dot x_1 = -2\,x_1 \ln x_1 + 0.5\,x_2, \qquad
  \dot x_2 = 0.3\,x_1 - x_2 .
\]
The first equation is the Gompertz law in the differential form $\dot x
= -a\,x \ln(x/K)$ with $K = 1$ and $a = 2$; the coupling term $0.5\,x_2$
and the second equation are introduced here.

\paragraph*{FHNs --- FitzHugh--Nagumo, sigmoid form}
\citep{FitzHugh1961Impulses, Nagumo1962Active}.
Non-polynomial (exponential composition, sigmoid), $d^* = 2$,
$n = 2$; IC box $[-2, 2]^2$, $T = 30$,
$\Delta t = 0.05$; $\varepsilon = 0.08$, $a = 0.7$, $b = 0.8$, $A = 2$, $k = 2$,
$\theta = 0$, $I = 0.5$; $v = x_1$, $w = x_2$.
\[
  \dot v = -v + \frac{A}{1 + e^{-k(w - \theta)}} + I, \qquad
  \dot w = \varepsilon\,(v + a - b w) .
\]

\paragraph*{Lor --- Lorenz} \citep{Lorenz1963Deterministic}.
Polynomial, $d^* = 1$, $n = 3$; IC box
$[-15, 15] \times [-20, 20] \times [10, 40]$, $T = 10$,
$\Delta t = 0.01$; $\sigma = 10$, $\rho = 28$, $\beta = 8/3$.
\[
  \dot x_1 = \sigma(x_2 - x_1), \quad
  \dot x_2 = x_1(\rho - x_3) - x_2, \quad
  \dot x_3 = x_1 x_2 - \beta x_3 .
\]

\paragraph*{FHNp --- FitzHugh--Nagumo, classical form}
\citep{FitzHugh1961Impulses, Nagumo1962Active}.
Polynomial, $d^* = 1$, $n = 2$; IC box
$[-2, 2] \times [-1, 2]$, $T = 30$, $\Delta t = 0.05$;
$I = 0.5$, $a = 0.7$, $b = 0.8$, $\varepsilon = 0.08$; $v = x_1$, $w = x_2$.
\[
  \dot v = v - \tfrac{1}{3} v^3 - w + I, \qquad
  \dot w = \varepsilon\,(v + a - b w) .
\]

\paragraph*{Gdw --- Goodwin} \citep[\S6.4]{Murray1993MathBio}.
Non-polynomial (inverse-power with the off-grid constant $K^4 = 0.0625$;
nominal depth $2$, the length of the chain as written), $n = 3$;
IC box
$[0.1, 2]^3$, $T = 30$,
$\Delta t = 0.05$; $V = 1$, $K = 0.5$, $p = 4$,
$k_1 = k_2 = k_3 = 0.5$.
\[
  \dot x_1 = \frac{V K^p}{K^p + x_3^{\,p}} - k_1 x_1, \quad
  \dot x_2 = k_1 x_1 - k_2 x_2, \quad
  \dot x_3 = k_2 x_2 - k_3 x_3 . \]
No on-grid inverse-power entry reproduces the nonlinearity: the poles
of $(K^4 + x_3^4)^{-1}$ are the four fourth roots of $-K^4$, while an
on-grid entry $(c + x^{r})^{-k}$, from the \texttt{inv} and $\exp \circ
\log$ families composed with powers, is either not a rational function
(non-integer $r$ or exponent) or has its poles at the $r$-th roots of
$-c$, which coincide with those of $(K^4 + x_3^4)^{-1}$ only for $r =
4$ and $c = K^4 \notin \Tgrid$.

\paragraph*{Pen --- Damped pendulum with a Gaussian position-dependent force}
(introduced here).
Non-polynomial (trigonometric and exponential, two mechanisms in one
equation; nominal depth $2$), $n = 2$; IC box
$[-\pi, \pi] \times [-2, 2]$, $T = 20$, $\Delta t = 0.01$;
$c = 0.2$, $\alpha = 0.5$, $\beta = 1$.
\[
  \dot x_1 = x_2, \qquad
  \dot x_2 = -\sin(x_1) - c\,x_2 - \alpha\,e^{-\beta x_1^2} .
\]

\paragraph*{Numerical implementation}
Four right-hand sides carry numerical guards that are part of the
effective definition. In Hill the Hill denominator uses the positive
part, $\max(x_2, 0)^4$; in Gdw likewise $\max(x_3, 0)$, with the
denominator regularised by $+10^{-15}$; in Gom the logarithm is
evaluated at $\max(x_1, 10^{-10})$; in FHNs the argument of the
exponential is saturated to $\pm 30$.

\paragraph*{Classes of the composed nonlinearities}\label{app:hill_identity}
\emph{Hill.} The nonlinearity of the first equation is $1/(1 +
x_2^4)$. On the full catalogue three depth-two entries compute it:
$\mathrm{inv}(1,1) \circ \mathrm{pow}_u(4)$; $\mathrm{inv}(1,2) \circ
\mathrm{pow}_s(2)$, a reparametrisation, $(1 + (x_2^{2})^{2})^{-1}$;
and $\mathrm{inv}(1,2) \circ \mathrm{pow}_u(2)$, which coincides with
the second on $\R$ because $\mathrm{inv}$ is evaluated on $|\cdot|$
(Definition~\ref{def:atoms}). The three compute the same function,
hence span the same subspace with the affine functions
(Lemma~\ref{prop:equiv_main}(b) with $a = 1$, $b = 0$, $u =
0$), and form one class on the full catalogue. In the runs $0 \in J_2$ ($J_j$ being the range of $x_j$ used by the code, Appendix~\ref{ssec:param_grid}),
the atoms $\mathrm{inv}(1,1)$ and $\mathrm{pow}_s(2)$ are not offered
(Table~\ref{tab:compat_check}), and among the candidates of depth at
most $2$ the class has the single member $\mathrm{inv}(1,2) \circ
\mathrm{pow}_u(2)$, which the search returns.

\emph{FHNs.} The nonlinearity of the first equation is $1/(1 +
e^{-2x_2})$, and $0 \in J_2$ as well. Among the candidates of depth at
most $2$ the class has two members, $\mathrm{inv}(1,2) \circ \exp(-1)$
and $\mathrm{inv}(1,2) \circ \exp(1)$, each of which is $1$ minus the other (the pair of
Proposition~\ref{prop:quotient_necessary}); the search returns the
second.

On both equations no class member has depth $1$. For Hill this is
proved: $1/(1 + x_2^4)$ is a rational function, so by the argument of
Lemma~\ref{lem:transcendental} and by Lemma~\ref{lem:separation} a
depth-one member of its class would give a relation between it and
the algebraic entries in $x_2$, on the positive part of the interval. There is none: with $s =
\sqrt{x_2}$ the function is $1/(1 + s^8)$, and $8$ contains a power of
$2$ that none of $2, 3, 4, 6$ contains, so that, by the argument on
the common roots in the proof of Lemma~\ref{lem:algebraic}, its eight
poles are poles of no entry and its coefficient in a relation is
zero. The exact computation of that proof confirms it, the rank
rising by one (script \texttt{campaigns/E-49/e49\_algebraic.py} in the
code repository, Appendix~\ref{sec:code}). For FHNs it follows from the
proof of Lemma~\ref{lem:transcendental}. In its notation, $\sigma :=
1/(1 + e^{-2z}) = e_1^{20}/(1 + e_1^{20})$. Suppose $\lambda\,\sigma +
g = 0$ on a positive interval $I$, with $g \in
\Span\,\mathcal{U}_I$. Then $g = \sum_k g_k\,e_1^{k}$ is a Laurent
polynomial in $e_1$ with coefficients $g_k \in F[e_2^{\pm 1}, y_1,
\ldots, y_{11}]$, and $\lambda\,e_1^{20} + (1 + e_1^{20})\,g = 0$;
since $e_1, e_2, y_1, \ldots, y_{11}$ are algebraically independent
over $F$, the coefficient of every power of $e_1$ vanishes. If $g \neq
0$, with lowest and highest degrees $k_- \leq k_+$, the product $(1 +
e_1^{20})\,g$ has non-zero coefficients in the degrees $k_-$ and $k_+ +
20 > k_-$, and the monomial $\lambda\,e_1^{20}$ cancels at most one of
them. So $g = 0$ and $\lambda = 0$: $\sigma \notin
\Span\,\mathcal{U}_I$. If the first equation were in $V_1$,
Lemma~\ref{lem:separation}, with the term in $\sigma(x_2)$ included in
$u_2$, would give $\sigma \in \Span\,\mathcal{U}_{I_2}$ on $I_2$, hence
on a positive subinterval, where the atoms of $\cFc_{I_2}$ are among
those of the positive case: a contradiction. Hence $f_1 \notin V_1$,
$d^*_1 = 2$, and no member of the class has depth one. These offered entries
are the $\phi^*_i$ of Definition~\ref{def:single_comp}. On the other seven single-composition systems the nonlinear
equations have depth $1$ and the entry returned is the true term
itself.

\subsection{Parameter grid and compatible library}\label{ssec:param_grid}

The parameter grid $\Tgrid$ is that of Table~\ref{tab:grid}.
The \texttt{trig} phase grid is restricted to $\{0, \pi/2\}$, which
spans $\{\sin(cv), \cos(cv)\}$ at fixed frequency; further phases are
linear combinations of these two.

Table~\ref{tab:compat_check} reports the compatible library of the
runs (Definition~\ref{def:compatible_library}, implemented as follows). For the state variable $x_j$,
$J_j$ is the interval spanned by the initial-condition box and the
training data. An atom is offered on $x_j$ when it is real-analytic on
$J_j$ and, for an exponential atom $e^{c x_j}$, when $|c\,x_j| \leq 30$
on $J_j$, the saturation range of the code. When $0 \in J_j$ the $21$ atoms that are not analytic at the origin are
excluded; the $45$ offered are those listed in
Section~\ref{ssec:depth_one}. A composition or a cross-term is offered when each of its atoms is
offered on its variable: the test is made on $J_j$ for every atom of a
chain, and not on the range of the inner chain. For compositions this
rule is not that of Definition~\ref{def:compatible_library}. It
withholds chains that are compatible although one of their atoms is
not (an outer atom singular at $0$ composed with an inner chain that
does not vanish on $J_j$), which only shrinks the candidate set. When
$0 \notin J_j$ it also offers chains whose outer atom is singular at a
value that the inner chain takes on $J_j$ ($231$--$294$ chains on each
positive variable at depth two); such entries are not compatible
(difference~(1) of Appendix~\ref{ssec:code_vs_selector}).
A chain is likewise offered when the argument of an inner exponential
leaves $\pm 30$ on $J_j$, and is then evaluated saturated ($12$--$184$
chains per variable at depth two, $1554$--$9334$ at depth three). On the training rows every offered entry is finite,
the largest reaching $1.3 \times 10^{52}$ at depth three. The list of
the entries so offered at depth $d$ is the $\hat{\mathcal{C}}_d$ of
Appendix~\ref{ssec:code_vs_selector}; $\Cd$ is the set of the theory. In the tables and in the penalty of the runs, $\Xi_d$ denotes the number
of entries enumerated by the scans, duplicates included, less the
entries that are numerically affine on the data
(Appendix~\ref{ssec:numerical_rules}; none at depths $1$ and $2$, where
the only rule is that the identity atom is not enumerated at depth $1$). With $\hat m_j$ the number of atoms offered on $x_j$, the
identity included, $\Xi_1 = \sum_j (\hat m_j - 1) + n\sum_j \hat m_j +
n(n-1)/2$: the single atoms without the identity, the products
$x_m\,\varphi(x_l)$ with the identity, and the mixed products $x_m
x_l$, which the scan enumerates once more. The scan does not place in adjacent positions of a chain
two atoms whose families form one of the six ordered pairs of restriction~(c) of the \emph{Scope} (Section~\ref{sec:problem}). With
$P_j$ the number of such pairs among the atoms offered on $x_j$ ($P_j
= 769$ when all $66$ atoms are offered, $282$ with the $45$ atoms
offered when $0 \in J_j$),
\begin{align*}
  \Xi_2 &= \sum_j (\hat m_j^2 - P_j) + n\sum_j \hat m_j - \mathrm{aff}_2 , \\
  \Xi_3 &= \sum_j \sum_{m} O_j(m)\,I_j(m) - \mathrm{aff}_3 ,
\end{align*}
where the second term of $\Xi_2$ counts the products
$x_m\,\varphi(x_l)$, which the depth-two scan repeats, $m$ ranges over
the atoms offered on $x_j$, $O_j(m)$ and $I_j(m)$ are the numbers of
offered outer and inner atoms that do not form an excluded pair with
$m$, and $\mathrm{aff}_d$ is the number of depth-$d$ entries that are
affine on the data ($\mathrm{aff}_2 = 0$ on every system;
$\mathrm{aff}_3 = 228$, $249$, $130$, $54$ and $381$ on LV, Sel, Gom,
Lor and Gdw, and $0$ on the others).

\emph{Identities beyond depth one.}\phantomsection\label{ssec:identities}
On the grid of Table~\ref{tab:grid} the following identities hold among
entries of depth two and three (verified symbolically; script in the
code repository, Appendix~\ref{sec:code}).
Linear relations:
$\mathrm{exp}(3) \circ \ln(1 + |x|) = (1 + x)^3 = 1 + 3x +
3\,\mathrm{pow}_u(2)(x) + \mathrm{pow}_u(3)(x)$ on $x > 0$;
$\mathrm{inv}(1,1)\circ\exp(c) + \mathrm{inv}(1,1)\circ\exp(-c) = 1$
on $\R$ for every $c$ of the grid of \texttt{exp};
$\mathrm{pow}_u(2)\circ\sin(c\,\cdot) = \tfrac12 - \tfrac12\cos(2c\,\cdot)$
on $\R$ for $c \in \{0.5, 1, 1.5\}$.
Affine entries, which the candidate sets $\Cd$ exclude by definition:
$\ln|\cdot| \circ \exp(c) = c\,x$ on $\R$ for every grid $c$;
$\exp(1) \circ \ln|x| = |x|$ and $\exp(1) \circ \ln(1 + |x|) = 1 + |x|$
on each half-line;
$\mathrm{pow}_u(2) \circ \mathrm{pow}_s(0.5) = \mathrm{pow}_s(0.5) \circ
\mathrm{pow}_u(2) = |x|$ on each half-line; $\mathrm{pow}_s(2) \circ
\mathrm{pow}_s(0.5) = \mathrm{pow}_s(0.5) \circ \mathrm{pow}_s(2) = x$
on $\R$.
Powers through the logarithm: $\exp(c) \circ \ln|x| = |x|^{c}$ for
every grid $c$, which duplicates $\mathrm{pow}_s(c)$ on $x > 0$ for
$c \in \{0.5, 1.5\}$ and $\mathrm{pow}_u(c)$ for $c \in \{2, 3\}$, and
is not an atom of the catalogue for $c \in \{\pm 0.1, \pm 0.3, -0.5,
-1, -1.5, -2, -3\}$; $\exp(c) \circ \ln(1 + |x|) = (1 + |x|)^{c}$, a
polynomial in $\Span\{1, x, \mathrm{pow}_u(2)\}$ on $x > 0$ for $c = 2$
and the cubic identity above for $c = 3$.

\emph{Order and repetitions of the scan.} The code enumerates the
candidates in this order: at depth $1$, for each variable, the atoms
in the order of the catalogue (the $20$ inverse-power, $9$ power, $12$
trigonometric, $14$ exponential, $6$ logarithmic and $5$
inverse-trigonometric atoms), then the products $x_m\,\varphi(x_l)$,
then the bilinear terms; at depth $2$, variable, outer atom, inner
atom, then the cross-terms; at depth $3$, variable, inner, middle and
outer atom. This is not the reference order of
Definition~\ref{def:basis}, and by the margin of $2$ units of Step~3
the candidate held can depend on the order
(Section~\ref{sec:method}). Of the six pairs that are not composed, $(\texttt{log},\texttt{exp})$
and $(\texttt{exp},\texttt{log})$ contain the affine entries and the
powers listed above, together with entries that are neither ($\ln(1 +
e^{cx})$, $\ln(c' + e^{2cx})$, $(1 + |x|)^{c}$, $(c' + x^2)^{c}$); a
chain in $(\texttt{pow},\texttt{pow})$ is $\pm|x|^{pq}$ on each
half-line, a power whose exponent need not be on the grid. Excluding the
six pairs whole, for adjacent atoms, is restriction~(c) of the \emph{Scope}; at depth $3$ a chain with the identity in the middle position composes the atoms of an excluded pair other than $(\texttt{pow},\texttt{pow})$, on $688$ chains per variable with the $66$ atoms and on $257$ with the $45$. The repetitions are these: at depth $1$
each mixed product is enumerated three times ($2$ extra copies when $n
= 2$, $6$ when $n = 3$); at depth $2$ the cross-terms of depth $1$ are
enumerated again ($180$ entries on the systems with $\Xi_1 = 269$,
$222$ on Gom, $264$ on LV and Sel, $414$ on Lor and $594$ on Gdw).
Without the repetitions the penalty $\ell_1$ would be lower by $0.010$
to $0.022$ and $\ell_2$ by $0.07$ to $0.15$, and at $\sigma = 0$ no
returned model changes. At depth $3$ the non-compatible chains offered
are counted by a flag; of $360$ flagged chains checked exactly, $40$ per variable, $313$ are not analytic and $47$ are undetermined, $40$ of them on $x_3$ of Lor.
The $24$ models returned at $\sigma = 0$ are real-analytic on an open
interval containing $J_j$. Under noise seven returned models are not,
all at $\sigma = 10^{-2}$ and none in the true class: three on the
first equation of Gdw and four on that of Gom (tables in the
code repository, Appendix~\ref{sec:code}).

\begin{table}[t]
\centering
\caption{Compatible library on the $11$ benchmark systems. $J_j$:
interval spanned by the initial-condition box and the training data;
offered and excluded: atoms of the $66$-atom catalogue on $x_j$ (in
parentheses, the exponential atoms excluded by the saturation range);
$\Xi_d$: candidates counted at depth $d$ in the restricted library; $\ell_d =
2\ln \Xi_d$; full: $\Xi_3$ without the restriction.}
\label{tab:compat_check}
\vspace{2.5pt}%
\small
\setlength{\tabcolsep}{4pt}
\begin{tabular}{@{} l c c c l r r r c c c r @{}}
\toprule
System & & $J_j$ & offered & excluded & $\Xi_1$ & $\Xi_2$ & $\Xi_3$ & $\ell_1$ & $\ell_2$ & $\ell_3$ & full \\
\midrule
LV & $x_1$ & $[0.32,\, 6.25]$ & $66$ & $0$ & $395$ & $7\,438$ & $394\,606$ & $11.96$ & $17.83$ & $25.77$ & $394\,606$ \\
 & $x_2$ & $[0.36,\, 3.93]$ & $66$ & $0$ &  &  &  &  &  &  &  \\
VdP & $x_1$ & $[-2.05,\, 2.15]$ & $45$ & $21$ & $269$ & $3\,666$ & $136\,046$ & $11.19$ & $16.41$ & $23.64$ & $394\,593$ \\
 & $x_2$ & $[-2.83,\, 3.17]$ & $45$ & $21$ &  &  &  &  &  &  &  \\
Duf & $x_1$ & $[-1.57,\, 1.60]$ & $45$ & $21$ & $269$ & $3\,666$ & $136\,046$ & $11.19$ & $16.41$ & $23.64$ & $394\,582$ \\
 & $x_2$ & $[-1.50,\, 1.50]$ & $45$ & $21$ &  &  &  &  &  &  &  \\
Sel & $x_1$ & $[0.10,\, 2.68]$ & $66$ & $0$ & $395$ & $7\,438$ & $394\,585$ & $11.96$ & $17.83$ & $25.77$ & $394\,585$ \\
 & $x_2$ & $[0.10,\, 2.60]$ & $66$ & $0$ &  &  &  &  &  &  &  \\
Hill & $x_1$ & $[0.00,\, 3.00]$ & $45$ & $21$ & $269$ & $3\,666$ & $136\,046$ & $11.19$ & $16.41$ & $23.64$ & $394\,588$ \\
 & $x_2$ & $[0.00,\, 3.00]$ & $45$ & $21$ &  &  &  &  &  &  &  \\
Gom & $x_1$ & $[0.50,\, 2.50]$ & $66$ & $0$ & $332$ & $5\,552$ & $265\,310$ & $11.61$ & $17.24$ & $24.98$ & $394\,578$ \\
 & $x_2$ & $[-1.00,\, 1.00]$ & $45$ & $21$ &  &  &  &  &  &  &  \\
FHNs & $x_1$ & $[-2.00,\, 2.50]$ & $45$ & $21$ & $269$ & $3\,666$ & $136\,046$ & $11.19$ & $16.41$ & $23.64$ & $394\,597$ \\
 & $x_2$ & $[-2.00,\, 3.63]$ & $45$ & $21$ &  &  &  &  &  &  &  \\
Lor & $x_1$ & $[-18.53,\, 18.12]$ & $41$ & $25$ ($4$ exp) & $552$ & $5\,823$ & $220\,143$ & $12.63$ & $17.34$ & $24.60$ & $592\,101$ \\
 & $x_2$ & $[-25.16,\, 24.41]$ & $39$ & $27$ ($6$ exp) &  &  &  &  &  &  &  \\
 & $x_3$ & $[4.14,\, 45.79]$ & $58$ & $8$ ($8$ exp) &  &  &  &  &  &  &  \\
FHNp & $x_1$ & $[-2.17,\, 2.10]$ & $45$ & $21$ & $269$ & $3\,666$ & $136\,046$ & $11.19$ & $16.41$ & $23.64$ & $394\,585$ \\
 & $x_2$ & $[-1.00,\, 2.00]$ & $45$ & $21$ &  &  &  &  &  &  &  \\
Gdw & $x_1$ & $[0.10,\, 2.00]$ & $66$ & $0$ & $792$ & $11\,355$ & $591\,870$ & $13.35$ & $18.67$ & $26.58$ & $591\,870$ \\
 & $x_2$ & $[0.10,\, 2.00]$ & $66$ & $0$ &  &  &  &  &  &  &  \\
 & $x_3$ & $[0.10,\, 2.00]$ & $66$ & $0$ &  &  &  &  &  &  &  \\
Pen & $x_1$ & $[-7.92,\, 8.09]$ & $45$ & $21$ & $269$ & $3\,666$ & $136\,046$ & $11.19$ & $16.41$ & $23.64$ & $394\,632$ \\
 & $x_2$ & $[-2.00,\, 2.21]$ & $45$ & $21$ &  &  &  &  &  &  &  \\
\bottomrule
\end{tabular}
\end{table}

Filter~A of Step~1 is distinct from this restriction. At depth $1$
neither test discards an entry on any of the eleven systems, on the
pointwise data ($\sigma = 0$, all training rows) or in the weak form
($\sigma = 10^{-2}$, seed $42$, $600$ rows). At depth $2$ the first test
discards $5$ entries on Lor, on both data sets, and $2$ on Gom in the
weak form; at depth $3$, between $2$ and $1713$ entries per system on
the pointwise data and between $3$ and $1839$ in the weak form, of the
$136\,046$ to $592\,251$ offered. At depth $3$ the second test compares
squared norms that are at the level of rounding, so that which of the
numerically affine entries it discards is not determined beyond
rounding.

\emph{Numerical rank of the depth-one design.}
Table~\ref{tab:library_rank} concerns the depth-one catalogue
$\mathcal{E}_1$ on the noise-free training data, with unit-norm columns.
Its first columns give the number of entries, the numerical rank at
relative threshold $10^{-10}$, the ratio of the smallest to the largest
singular value and the number of singular values below $10^{-12}$
relative to the largest: the design matrices are rank-deficient, as the
identities of Proposition~\ref{prop:depth_one_list} imply. The last
three columns concern the retention rule of Definition~\ref{def:basis} applied to this catalogue: the number of columns retained in double precision (residual
on the span of the entries already retained above $10^{-10}$), which
depends on the data and is a lower bound for the dimension of the span
of $\mathcal{E}_1$ (Section~\ref{app:full_library}); the ratio of the
extreme singular values of the retained set; and the number of columns
of a basis retained with condition ratio at least $10^{-10}$ instead
(order of the code\,/\,reference order of Definition~\ref{def:basis}).

\begin{table}[!t]
\caption{Numerical rank of the depth-one design matrices (full catalogue $\mathcal{E}_1$, noise-free training data, unit-norm columns, relative threshold $10^{-10}$), and columns retained numerically by the rule of Definition~\ref{def:basis} on this catalogue (residual above $10^{-10}$ on the training rows).}
\label{tab:library_rank}
\vspace{2.5pt}%
\centering
\small
\setlength{\tabcolsep}{4pt}
\begin{tabular}{lccccccc}
\toprule
System & $|\mathcal{E}_1|$ & rank & $\sigma_{\min}/\sigma_{\max}$ & $\#\{\sigma_k < 10^{-12}\sigma_{\max}\}$ & retained & $\sigma_{\min}/\sigma_{\max}$ (retained) & well-conditioned \\
\midrule
LV & 399 & 96 & $5.1\times10^{-34}$ & 288 & 142 & $5.8\times10^{-18}$ & 24 / 30 \\
VdP & 399 & 168 & $8.0\times10^{-35}$ & 202 & 218 & $1.5\times10^{-17}$ & 48 / 81 \\
Duf & 399 & 148 & $3.0\times10^{-33}$ & 230 & 192 & $3.5\times10^{-17}$ & 56 / 61 \\
Sel & 399 & 82 & $3.8\times10^{-33}$ & 303 & 116 & $6.1\times10^{-18}$ & 27 / 33 \\
Lor & 796 & 520 & $4.2\times10^{-34}$ & 231 & 602 & $2.2\times10^{-17}$ & 62 / 114 \\
FHNp & 399 & 149 & $2.2\times10^{-35}$ & 226 & 195 & $1.4\times10^{-17}$ & 25 / 57 \\
Hill & 399 & 83 & $9.2\times10^{-34}$ & 301 & 117 & $5.0\times10^{-18}$ & 43 / 48 \\
Gom & 399 & 91 & $8.8\times10^{-35}$ & 295 & 122 & $6.0\times10^{-18}$ & 17 / 35 \\
FHNs & 399 & 152 & $8.9\times10^{-34}$ & 222 & 202 & $1.3\times10^{-17}$ & 32 / 49 \\
Gdw & 796 & 143 & $3.5\times10^{-34}$ & 625 & 201 & $6.1\times10^{-18}$ & 28 / 43 \\
Pen & 399 & 198 & $9.6\times10^{-34}$ & 173 & 246 & $3.6\times10^{-17}$ & 51 / 76 \\
\bottomrule
\end{tabular}
\end{table}

\subsection{The library on one trajectory and on the whole dictionary}\label{ssec:baselines_E1}

\begin{table}[!t]
\centering
\caption{LV, $\sigma = 0$: ratio $\sigma_{\min}/\sigma_{\max}$ of
designs with unit-norm columns on groups of $N$ consecutive training
trajectories ($1500$ rows each); minimum, median and maximum over the
groups. Five columns: $[1, x_1, x_2, \ln x_1, \ln x_2]$.}
\label{tab:LV_orbit}
\vspace{2.5pt}%
\small
\setlength{\tabcolsep}{4pt}
\begin{tabular}{@{} l c c c c c @{}}
\toprule
Design & $N$ & groups & min & median & max \\
\midrule
five columns & $1$ & $20$ & $3.4\times10^{-12}$ & $9.0\times10^{-12}$ & $4.2\times10^{-11}$ \\
 & $2$ & $10$ & $1.9\times10^{-3}$ & $2.8\times10^{-2}$ & $6.8\times10^{-2}$ \\
 & $5$ & $4$ & $2.0\times10^{-2}$ & $4.3\times10^{-2}$ & $5.2\times10^{-2}$ \\
 & $20$ & $1$ & \multicolumn{3}{c}{$4.3\times10^{-2}$} \\
$[1, x_1, x_2, x_1 x_2]$ & $1$ & $20$ & $1.2\times10^{-3}$ & $3.0\times10^{-2}$ & $1.1\times10^{-1}$ \\
$[1, x_1, x_2, \ln x_1]$ & $1$ & $20$ & $1.2\times10^{-3}$ & $3.0\times10^{-2}$ & $1.2\times10^{-1}$ \\
$[1, x_1, x_2, \ln x_2]$ & $1$ & $20$ & $8.0\times10^{-4}$ & $2.2\times10^{-2}$ & $8.3\times10^{-2}$ \\
\bottomrule
\end{tabular}
\end{table}

On each of the $20$ training trajectories of LV taken alone
(Table~\ref{tab:LV_orbit}), $\sigpi$-SINDy returns depth one and the
class of $x_1 x_2$ for both equations; the depth is fixed by the
depth-one exactness rule of Step~5
(Appendix~\ref{ssec:numerical_rules}).

To separate the contribution of the structured search from that of the
catalogue, two standard sparse regressions are run on the
\emph{depth-one dictionary}: the constant, the states, the single atoms
$\varphi(x_j)$ with $\varphi \neq \mathrm{id}$ and the products
$x_m\,\varphi(x_l)$, the bilinear terms and the squares among them, with
the atoms offered to the search on each variable
(Table~\ref{tab:compat_check}) and columns scaled to unit norm; it has
between $270$ and $790$ columns. As a set of functions its non-affine
columns are the depth-one entries $\hat{\mathcal{C}}_1$ offered to the search, each mixed
product $x_m x_l$ appearing once (Appendix~\ref{ssec:param_grid}); the
constant and the states are columns that the two regressions may drop,
whereas they belong to every candidate model of the search. The two
regressions are FROLS (with the BIC stopping rule and at most $10$
terms) and STLSQ with the rule of Appendix~\ref{ssec:poly_baseline}. At
$\sigma = 0$ the derivatives are exact (one run per system); under noise
the protocol is that of Table~\ref{tab:noise} ($30$ seeds).
Table~\ref{tab:baselines_E1} reports the counts. The two regressions are
not given what $\sigpi$-SINDy is given, an affine part kept in full and
exactly one further term, and the dictionary is numerically
rank-deficient (Table~\ref{tab:library_rank}): forward selection with
the affine part forced and a single step is the depth-one scan of
Step~3, up to its margin.

\begin{table}[htbp]
\centering
\caption{FROLS and STLSQ on the depth-one dictionary offered to the search, over the $24$ equations of the benchmark: equation--seed pairs recovered in class, and in class with the Oracle support size. In parentheses, at $\sigma = 0$: with the rounding floor $\RSS_{\mathrm{floor}}$ (Appendix~\ref{ssec:numerical_rules}) applied to the stopping criterion.}
\label{tab:baselines_E1}
\vspace{2.5pt}%
\small
\begin{tabular}{llccc}
\toprule
Method & $\sigma$ & pairs & class & class and support \\
\midrule
FROLS & $0$ & 24 & 11 (11) & 0 (3) \\
STLSQ & $0$ & 24 & 18 (18) & 7 (8) \\
FROLS & $10^{-3}$ & 720 & 50 & 48 \\
FROLS & $10^{-2}$ & 720 & 48 & 48 \\
STLSQ & $10^{-3}$ & 720 & 4 & 4 \\
STLSQ & $10^{-2}$ & 720 & 3 & 3 \\
\bottomrule
\end{tabular}
\end{table}

Where the residual does not reach the floor FROLS stops at its $10$-term
budget, and at $\sigma = 0$ STLSQ retains a median of $200.5$ non-affine
terms. Under noise all the pairs recovered in class and support are on
affine equations, and STLSQ keeps $124$ and $108$
non-affine terms at the two levels (median over the $720$ runs): the criterion selects a small
threshold.

The dictionary above omits $\mathrm{id}(x_j)$ and the repeated mixed
products, but keeps the other exact relations of
Proposition~\ref{prop:depth_one_list}, between $12$ and $54$ per
system. The comparison was therefore repeated on a basis of the span,
with a column removed for each relation ($258$ to $736$ columns) and the Oracle entries of
depth one kept.
On the basis, without noise, FROLS returns
the Oracle support on none of the $24$ equations and STLSQ on $8$,
among them $3$ of the $10$ nonlinear equations whose Oracle entry is in
$V_1$, also when the threshold is the best of the eleven a posteriori;
under noise both return it on affine equations only (FROLS on $48$ of
the $720$ pairs at each level, STLSQ on $7$ and on $1$). Without noise
STLSQ is in the class on all these $10$ equations, with $36$ to $353$
non-affine terms on seven of them. The numerical rank of the basis, at
relative tolerance $10^{-10}$, is between $70$ and $378$.

\subsection{Verification of the theory}\label{sec:robustness}

\emph{The threshold of Filter~B on one equation.}
Table~\ref{tab:gom_grid} details the cells of
Table~\ref{tab:theory_check}(b). The rows are those of the noiseless
training set: all of them ($M = 20\,000$), one in ten ($M = 2000$) or
one in $33$ ($M = 607$), so that the grid varies the rows
at fixed $N = 20$ (Appendix~\ref{ssec:weakform_conventions}). The first two noise levels are the values of
$\sigma_{\mathrm{eff}}$ induced by $\sigma = 10^{-3}$ and $10^{-2}$
(Appendix~\ref{ssec:estimator_scope}), the third is three times the
second, and the fourth is twice the critical level
$\sigma_{w,\mathrm{crit}}$ of Section~\ref{ssec:theory_check} at $M =
20\,000$, hence above it at the three sample sizes.

The event of Corollary~\ref{cor:pipeline} is the class together with
depth one. With the search penalty every realisation counted in the
column ``class'' is at depth one, so that the column is also the count
of the event; without the penalty the two differ in one cell (second
level, $M = 607$: $4$ realisations in place of $5$). The noise at the
three sample sizes is the same vector sub-sampled.

\begin{table}[htbp]
\centering
\caption{First equation of Gom, exact regressors, independent Gaussian noise of standard deviation $\sigma_w$ on the target, $30$ realisations per cell, $d_{\max} = 3$: realisations with the class recovered, number selecting depth $1$/$2$/$3$, and number returned as affine, with the search penalty of Step~5 and without it.}
\label{tab:gom_grid}
\vspace{2.5pt}%
\small
\setlength{\tabcolsep}{4pt}
\begin{tabular}{llcccccc}
\toprule
 & & \multicolumn{3}{c}{with the search penalty} & \multicolumn{3}{c}{without} \\
\cmidrule(lr){3-5}\cmidrule(lr){6-8}
$\sigma_w$ & $M$ & class & depth $1$/$2$/$3$ & affine & class & depth $1$/$2$/$3$ & affine \\
\midrule
$3.5\times10^{-4}$ & $20\,000$ & 30/30 & 30/0/0 & 0/30 & 30/30 & 30/0/0 & 0/30 \\
 & $2000$ & 30/30 & 30/0/0 & 0/30 & 24/30 & 24/0/6 & 0/30 \\
 & $607$ & 30/30 & 30/0/0 & 0/30 & 15/30 & 15/0/15 & 0/30 \\
\midrule
$3.5\times10^{-3}$ & $20\,000$ & 30/30 & 30/0/0 & 0/30 & 11/30 & 11/0/19 & 0/30 \\
 & $2000$ & 29/30 & 30/0/0 & 0/30 & 9/30 & 9/0/21 & 0/30 \\
 & $607$ & 15/30 & 28/2/0 & 0/30 & 5/30 & 5/7/18 & 0/30 \\
\midrule
$1.1\times10^{-2}$ & $20\,000$ & 29/30 & 30/0/0 & 0/30 & 4/30 & 5/0/25 & 0/30 \\
 & $2000$ & 25/30 & 30/0/0 & 0/30 & 13/30 & 15/0/15 & 0/30 \\
 & $607$ & 4/30 & 30/0/0 & 0/30 & 0/30 & 3/7/20 & 0/30 \\
\midrule
$1.8\times10^{-1}$ & $20\,000$ & 0/30 & 30/0/0 & 30/30 & 0/30 & 30/0/0 & 30/30 \\
 & $2000$ & 0/30 & 30/0/0 & 30/30 & 0/30 & 30/0/0 & 30/30 \\
 & $607$ & 0/30 & 30/0/0 & 30/30 & 0/30 & 30/0/0 & 30/30 \\
\bottomrule
\end{tabular}
\end{table}

\subsection{Comparison with other methods}\label{app:comparison}

\emph{Depth-one exactness rule.}\label{par:guard_evidence} At $\sigma = 0$ the exactness rule of Step~5
(Appendix~\ref{ssec:numerical_rules}) fires on the
twenty equations of depth at most one (ten affine, of depth $0$, and
ten of depth $1$) and on none of the other four. On nine of the twenty
the strict minimiser over depths lies at depth $2$ or $3$, for the
unpenalised criterion $\BIC_{i,M}(d)$ and for the criterion of Step~5
alike, and the rule selects depth $1$ before the comparison. On all
twenty, however, the floor tie rule of Step~5 alone returns $\hat d =
1$ as well (on ten of them the residuals at the three depths are all
below $\RSS_{\mathrm{floor}}$): on this benchmark the exactness rule is
redundant with the floor tie rule, of which it is an earlier exit. A rule of this kind is needed: between two fits at the rounding floor
the difference of the criteria is of order $M$ and carries no
information, and a penalty that does not depend on $M$ cannot offset it.

In Table~\ref{tab:pysr_rec} the verdict is the median over the five seeds ($\checkmark$: at least three seeds in the class; $\times$: otherwise). A value $0$ of the
error is an exact zero. The class criterion
is the class test of Appendix~\ref{app:benchmarks}, applied to the PySR
prediction and the true term on all training rows of the exact data; for
an affine equation, the projected prediction is at the rounding level
(its norm is at most $1.8\times10^{-14}$ times that of the target on
every seed). On the seeds that fail the criterion, which belong to five
equations, $1 - \rho$ lies between $2.7\times10^{-9}$ and
$1.3\times10^{-2}$. Table~\ref{tab:main} reports instead the error of
the system, the median over the five seeds of the ratio between the
norms of residual and target summed over the equations, which an equation recovered exactly lowers. PySR is fitted on $5000$ of the training rows (Table~\ref{tab:pysr_config}).

\begin{table}[!t]
\centering
\caption{PySR structural recovery per equation ($\sigma = 0$, $10^3$ iterations): median verdict over the seeds, seeds in the equivalence class ($k/5$), median test error.}
\label{tab:pysr_rec}
\vspace{2.5pt}%
\small
\begin{tabular}{llccc}
\toprule
System & equation & verdict & seeds in class & median $e_{\mathrm{test}}$ (equation) \\
\midrule
LV & 1 & $\checkmark$ & 5/5 & $1.7\times10^{-16}$ \\
LV & 2 & $\checkmark$ & 5/5 & $1.1\times10^{-16}$ \\
VdP & 1 & $\checkmark$ & 5/5 & 0 \\
VdP & 2 & $\checkmark$ & 5/5 & $6.6\times10^{-18}$ \\
Duf & 1 & $\checkmark$ & 5/5 & 0 \\
Duf & 2 & $\checkmark$ & 5/5 & $2.8\times10^{-16}$ \\
Sel & 1 & $\checkmark$ & 5/5 & $2.1\times10^{-16}$ \\
Sel & 2 & $\checkmark$ & 5/5 & $3.4\times10^{-8}$ \\
Lor & 1 & $\checkmark$ & 5/5 & 0 \\
Lor & 2 & $\checkmark$ & 5/5 & 0 \\
Lor & 3 & $\checkmark$ & 5/5 & $1.2\times10^{-8}$ \\
FHNp & 1 & $\checkmark$ & 3/5 & $1.8\times10^{-7}$ \\
FHNp & 2 & $\checkmark$ & 5/5 & $1.3\times10^{-16}$ \\
Hill & 1 & $\times$ & 0/5 & $2.9\times10^{-4}$ \\
Hill & 2 & $\checkmark$ & 5/5 & 0 \\
Gom & 1 & $\checkmark$ & 5/5 & 0 \\
Gom & 2 & $\checkmark$ & 5/5 & $9.9\times10^{-8}$ \\
FHNs & 1 & $\times$ & 0/5 & $4.9\times10^{-4}$ \\
FHNs & 2 & $\checkmark$ & 5/5 & $4.3\times10^{-8}$ \\
Gdw & 1 & $\times$ & 0/5 & $1.7\times10^{-2}$ \\
Gdw & 2 & $\checkmark$ & 5/5 & 0 \\
Gdw & 3 & $\checkmark$ & 5/5 & 0 \\
Pen & 1 & $\checkmark$ & 5/5 & 0 \\
Pen & 2 & $\checkmark$ & 3/5 & $1.9\times10^{-8}$ \\
\bottomrule
\end{tabular}
\end{table}

For Sel, Lor, FHNp and Gom, on which PySR identifies the correct terms
without reaching the rounding floor, a least-squares refit of the additive
coefficients of the PySR expression on its training subsample brings
$18$ of the $20$ expressions to the floor of the Oracle; the two
exceptions (FHNp, seeds $1$ and $2$) contain terms foreign to the
structure (table in the code archive, Appendix~\ref{sec:code}).

\paragraph*{A tenfold budget} On the first equations of Hill and FHNs,
the two composed nonlinearities of the single-composition systems, PySR was also run at
$10^4$ iterations (three seeds each, serial execution, time limit of $5$~h per equation, same
configuration otherwise; the run with added unary operators is in
Appendix~\ref{ssec:pysr_config}). None of the six fits is in the equivalence class of the true mechanism,
and the test error decreases by a factor between seven and eight with respect to
$10^3$ iterations (Table~\ref{tab:pysr_1e4}).

\begin{table}[htbp]
\centering
\caption{PySR at $10^4$ iterations on the first equations of Hill and FHNs ($3$ seeds): seeds in the equivalence class, median test error of the equation at $10^4$ and at $10^3$ iterations (Table~\ref{tab:pysr_rec}), complexity of the returned expressions, fits stopped at the time limit, median wall-clock per fit.}
\label{tab:pysr_1e4}
\vspace{2.5pt}%
\small
\begin{tabular}{lcccccc}
\toprule
Equation & in class & $e_{\mathrm{test}}$, $10^4$ & $e_{\mathrm{test}}$, $10^3$ & complexity & at the limit & wall-clock [h] \\
\midrule
Hill (1) & 0/3 & $3.9\times10^{-5}$ & $2.9\times10^{-4}$ & 26--30 & 1/3 & 4.2 \\
FHNs (1) & 0/3 & $6.4\times10^{-5}$ & $4.9\times10^{-4}$ & 27--29 & 3/3 & 5.0 \\
\bottomrule
\end{tabular}
\end{table}

\subsection{Measured states}\label{app:measured}

\subsubsection{Noise model}\label{ssec:estimator_scope}

Measurement noise of standard deviation $\sigma$ on the states enters
the weak-form regression in two ways. On the target it enters
linearly, hence as Gaussian noise of variance
$\sigma_{\mathrm{eff}}^2 = \sigma^2\,\Delta t^2 \sum_k
\dot{\bar\psi}_k^2$, where $\bar\psi_k$ and $\dot{\bar\psi}_k$ are the values of the test function and of its derivative at the samples of its window, the weights of the discretised weak derivative
being $-\dot{\bar\psi}_k\,\Delta t$; this variance scales as
$\sigma^2/(h^2 N_{\mathrm{bump}})$, with $h$ the radius of the test
function and $N_{\mathrm{bump}} = (\sum_k \bar\psi_k)^2/\sum_k
\bar\psi_k^2$ the effective number of samples under it. This is the
noise that Assumption~\ref{ass:noise} models, and the bridge from
$\sigma$ to $\sigma_{\mathrm{eff}}$ used in Tables~\ref{tab:theory_check}
and~\ref{tab:gom_grid}. On
the regressors the noise enters through the nonlinear library
functions: for a noise $\varepsilon$ of variance $\sigma^2$, $\mathbb{E}[\phi(x+\varepsilon)] = \phi(x) +
\tfrac{1}{2}\phi''(x)\sigma^2 + O(\sigma^4)$, an errors-in-variables
bias of order $\sigma^2$ that the weak-form average does not remove
(averaging divides its variance by $N_{\mathrm{bump}}$ and leaves its
mean), together with a variance of order
$\sigma^2/N_{\mathrm{bump}}$. The bias vanishes on the affine library elements.

Two consequences follow. A bias of the regressors that lies outside
the span of the library at depth $d^*_i$ makes the depth-$d^*_i$ model
misspecified: the gain of a deeper candidate can then grow linearly in
$M$, while the search penalty of Step~5 does not depend on $M$, so
consistency in $M$ is not expected. And the weak-form rows are correlated, adjacent
windows overlapping: the row independence of
Assumption~\ref{ass:noise} fails, and the effective sample size, not
$M$, governs the rates.

\subsubsection{Test errors under noise}\label{sec:noise_1em3}

In Table~\ref{tab:noise} the $\sigpi$-SINDy column is the pipeline of
Section~\ref{sec:method}: compatible library
(Table~\ref{tab:compat_check}), every candidate ranked on all rows,
depth selected by $\EBIC$.

Noise is additive in absolute terms. The signal-to-noise ratio of a
state variable (Section~\ref{ssec:noise}; standard deviation over the
noise-free samples of the $20$ training trajectories, median over the
$30$ seeds) ranges at $\sigma = 10^{-3}$ from $98$ (Gom, $x_1$) to
$9.0\times10^{3}$ (Lor, $x_2$); excluding Lor, the largest is
$2.4\times10^{3}$ (Pen, $x_1$).

\begin{table}[!t]
\centering
\caption{Test error at $\sigma=10^{-3}$ and $\sigma=10^{-2}$ ($d_{\max}=3$, $30$ seeds; weak form, full quadrature): Oracle, polynomial baseline (STLSQ, $D = 5$) and $\sigpi$-SINDy, mean $\pm$ std (population) over seeds; ratio: $\sigpi$-SINDy over Oracle (means, that of the Oracle rounded to three figures).}
\label{tab:noise}
\vspace{2.5pt}%
\small
\begin{tabular}{@{}lcccc@{}}
\toprule
ID & Oracle & Poly $D{=}5$ & $\sigpi$-SINDy & ratio \\
\midrule
\multicolumn{5}{c}{$\sigma = 10^{-3}$} \\
\midrule
\multicolumn{5}{@{}l}{\emph{Polynomial}} \\
LV & 0.0003 $\pm$ 0.0000 & 0.0003 $\pm$ 0.0000 & 0.0003 $\pm$ 0.0000 & 0.998 \\
VdP & 0.0002 $\pm$ 0.0000 & 0.0002 $\pm$ 0.0000 & 0.0002 $\pm$ 0.0000 & 1.002 \\
Duf & 0.0009 $\pm$ 0.0001 & 0.0009 $\pm$ 0.0001 & 0.0009 $\pm$ 0.0001 & 1.000 \\
Sel & 0.0004 $\pm$ 0.0000 & 0.0004 $\pm$ 0.0000 & 0.0004 $\pm$ 0.0000 & 1.001 \\
Lor & 0.0001 $\pm$ 0.0000 & 0.0001 $\pm$ 0.0000 & 0.0001 $\pm$ 0.0000 & 0.999 \\
FHNp & 0.0011 $\pm$ 0.0001 & 0.0011 $\pm$ 0.0001 & 0.0011 $\pm$ 0.0001 & 1.000 \\
\midrule
\multicolumn{5}{@{}l}{\emph{Non-polynomial}} \\
Hill & 0.0031 $\pm$ 0.0004 & 0.0177 $\pm$ 0.0625 & 0.0031 $\pm$ 0.0004 & 1.000 \\
Gom & 0.0079 $\pm$ 0.0018 & 0.0093 $\pm$ 0.0050 & 0.0080 $\pm$ 0.0018 & 1.002 \\
FHNs & 0.0019 $\pm$ 0.0002 & 0.0220 $\pm$ 0.0192 & 0.0019 $\pm$ 0.0002 & 1.000 \\
Gdw & 0.0036 $\pm$ 0.0004 & 0.0391 $\pm$ 0.0352 & 0.0039 $\pm$ 0.0004 & 1.081 \\
Pen & 0.0003 $\pm$ 0.0000 & 13.1231 $\pm$ 39.7063 & 0.1518 $\pm$ 0.0862 & 572.8 \\
\midrule
\multicolumn{5}{c}{$\sigma = 10^{-2}$} \\
\midrule
\multicolumn{5}{@{}l}{\emph{Polynomial}} \\
LV & 0.0028 $\pm$ 0.0005 & 0.0028 $\pm$ 0.0005 & 0.0028 $\pm$ 0.0005 & 1.000 \\
VdP & 0.0022 $\pm$ 0.0002 & 0.0022 $\pm$ 0.0002 & 0.0022 $\pm$ 0.0002 & 1.000 \\
Duf & 0.0091 $\pm$ 0.0015 & 0.0091 $\pm$ 0.0015 & 0.0091 $\pm$ 0.0015 & 1.000 \\
Sel & 0.0036 $\pm$ 0.0004 & 0.0037 $\pm$ 0.0005 & 0.0036 $\pm$ 0.0004 & 1.000 \\
Lor & 0.0011 $\pm$ 0.0001 & 0.0010 $\pm$ 0.0001 & 0.0011 $\pm$ 0.0001 & 1.000 \\
FHNp & 0.0113 $\pm$ 0.0011 & 0.0113 $\pm$ 0.0011 & 0.0113 $\pm$ 0.0011 & 1.000 \\
\midrule
\multicolumn{5}{@{}l}{\emph{Non-polynomial}} \\
Hill & 0.0310 $\pm$ 0.0042 & 0.0411 $\pm$ 0.0282 & 0.0325 $\pm$ 0.0082 & 1.048 \\
Gom & 0.0792 $\pm$ 0.0179 & 0.0910 $\pm$ 0.0312 & 0.0820 $\pm$ 0.0231 & 1.036 \\
FHNs & 0.0191 $\pm$ 0.0017 & 0.0268 $\pm$ 0.0114 & 0.0191 $\pm$ 0.0017 & 1.000 \\
Gdw & 0.0357 $\pm$ 0.0042 & 0.1490 $\pm$ 0.1407 & 0.0358 $\pm$ 0.0043 & 1.002 \\
Pen & 0.0027 $\pm$ 0.0003 & 13.1192 $\pm$ 39.6957 & 0.1519 $\pm$ 0.0861 & 57.3 \\
\bottomrule
\end{tabular}
\end{table}

\subsubsection{Structural recovery under noise}\label{ssec:structural_noise}

\emph{Polynomial baseline.} The near match of Poly~$D{=}5$ with the Oracle on the six polynomial systems
(Table~\ref{tab:noise}) is of test error, not of support. At $D = 5$ the
true support is returned on at least $27$ of $30$ seeds on every
equation of LV, VdP, Duf and FHNp at both levels; on the two equations
of Sel on $30$ and $28$ seeds at $\sigma = 10^{-3}$ and on $10$ and
$11$ at $10^{-2}$; on the three equations of Lor on $0$, $2$ and $24$
seeds at $10^{-3}$ and on $0$, $0$ and $3$ at $10^{-2}$, with a median
of $23$, $23$ and $2$ terms and of $24.5$, $25$ and $18$.

The failures of $\sigpi$-SINDy are all on nonlinear equations, and of
three kinds (Table~\ref{tab:structural_ext}). The first is on Gdw (the
constant of its inverse-power term is off the grid) and on the second equation of Pen, where a proxy
stands in place of the true term at both noise levels, exactly as at
$\sigma = 0$. The second is on Gom, which is single-composition, recovered exactly at $\sigma =
0$ and lost at both noise levels: a depth-one atom of the family
\texttt{inv} replaces the true cross-term on $28$ seeds at $10^{-3}$ and
on $22$ at $10^{-2}$, a substitution at the true depth and not an
over-depth (Table~\ref{tab:overdepth}). Over the $30$ seeds $8$ and $12$
distinct models are returned, and the correlation of the returned model
with the true term, after removal of the affine parts, has median
$0.999994$ and $0.998338$ on the weak-form rows. With exact regressors
and independent Gaussian noise of the effective variance on the target
the class of this equation is recovered on all realisations at the lower
level and, at the higher level, on $15$ of $30$ with $M = 607$ rows, close to
the $600$ of the benchmark (Table~\ref{tab:gom_grid}); in the weak form it is
recovered on at most $3$ of $30$ seeds also when only the regressors, or
only the target, are noisy. The pointwise and the weak-form settings
differ in the structure of the noise, in the correlation of the rows and
in the design, and the design alone separates less in the weak form: on
the $600$ weak-form rows without noise the most frequent substitute,
$\mathrm{inv}(1, 1.5)$, has correlation $0.999996$ with the true term,
after removal of the affine parts, against $0.999012$ on the pointwise
rows on which the margin is computed. The order of the scan and its
threshold of $2$ do not explain the loss: the true term is evaluated on
every lost realisation, and with the minimum of the criterion over the
candidates of depth one in place of the rule of Step~3 the class would
be recovered on $6$ of the $29$ realisations lost at $\sigma = 10^{-3}$, on none of
the $30$ at $10^{-2}$, and on $4$ of the $48$ lost at the second and
third levels of Table~\ref{tab:gom_grid}; on the others another
candidate attains the minimum, except on one realisation of the second
level at $M = 607$, where the true term is retained at depth one and
the class is lost in the selection of the depth (files of campaign E-66 in the code
repository, Appendix~\ref{sec:code}; the realisations in class are not
traced).
The third is on Hill, at the higher level only, and is due to the
noise in the regressors (Appendix~\ref{ssec:regressor_noise}). Beyond
these, a single seed on the second equation of
Duf at $10^{-2}$ ($29/30$) returns the depth-$2$ entry
$\arctan(1.0)\circ\exp(-0.1)$ in place of the cubic.

The counts concern the nonlinear term only. On the seeds recovered in
class, the fitted affine coefficients whose true value is zero have,
per equation, a median absolute value between $1.5\times10^{-6}$ and
$3.4\times10^{-3}$ at $\sigma = 10^{-3}$ ($2.7\times10^{-3}$ without
Gom, whose class is recovered on one seed) and between
$1.4\times10^{-5}$ and $3.2\times10^{-2}$ at $10^{-2}$; the smallest
true non-zero affine coefficient of one of these equations is between $0.08$ and
$10$ (per-equation values in the code archive,
Appendix~\ref{sec:code}).

In Table~\ref{tab:structural_ext} the provenance is: chain, a
composition of depth $\geq 2$ in place of the true term; d1, a
depth-one atom or cross-term; affine, the equation is returned as
affine. The ten affine equations are recovered on $30/30$ seeds at both
levels.

\begin{table}[!t]
\centering
\caption{Structural recovery under noise, per nonlinear equation (system and equation index, in the order of Appendix~\ref{app:benchmarks}): recovery count and provenance of the non-equivalent models.}
\label{tab:structural_ext}
\vspace{2.5pt}%
\small
\begin{tabular}{lcccc}
\toprule
 & \multicolumn{2}{c}{$\sigma = 10^{-3}$} & \multicolumn{2}{c}{$\sigma = 10^{-2}$} \\
\cmidrule(lr){2-3}\cmidrule(lr){4-5}
Eq. & class/30 & provenance & class/30 & provenance \\
\midrule
LV (1) & 30/30 & -- & 30/30 & -- \\
LV (2) & 30/30 & -- & 30/30 & -- \\
VdP (2) & 30/30 & -- & 30/30 & -- \\
Duf (2) & 30/30 & -- & 29/30 & 1\,chain \\
Sel (1) & 30/30 & -- & 30/30 & -- \\
Sel (2) & 30/30 & -- & 30/30 & -- \\
Hill (1) & 30/30 & -- & 18/30 & 10\,chain, 2\,d1 \\
Gom (1) & 1/30 & 29\,d1 & 0/30 & 5\,chain, 24\,d1, 1\,affine \\
FHNs (1) & 30/30 & -- & 30/30 & -- \\
Lor (2) & 30/30 & -- & 30/30 & -- \\
Lor (3) & 30/30 & -- & 30/30 & -- \\
FHNp (1) & 30/30 & -- & 30/30 & -- \\
Gdw (1) & 0/30 & 30\,chain & 0/30 & 30\,chain \\
Pen (2) & 0/30 & 30\,chain & 0/30 & 30\,chain \\
\bottomrule
\end{tabular}
\end{table}

\emph{Relative noise.} On Gom, Hill and Lor the experiment was repeated
with noise proportional to the signal: on each state variable the
standard deviation of the noise is $\sigma_j = r\,\mathrm{sd}_j$, with $r = 1\%$ and $5\%$ and $\mathrm{sd}_j$
the standard deviation of $x_j$ on the noiseless training trajectories
of the seed; the protocol is otherwise that of the absolute-noise
campaign (library restricted on the exact data). With the criterion of
at least $29$ of $30$ seeds the outcome is that of $\sigma = 10^{-3}$
and $10^{-2}$ (Table~\ref{tab:rel_noise}), also on Lor, where the noise
is $40$ to $90$ times the absolute one. The affine equations of the
three systems (Gom (2), Hill (2), Lor (1)) are returned as affine on
every seed at both levels, with and without the penalty. In the table
the columns ``pen.'' and ``no pen.'' give class/30 with the search
penalty of Step~5 and without it, the provenance is that of the models
with the penalty (as in Table~\ref{tab:structural_ext}), the
absolute-noise count is that with the penalty at the level of comparison
$\sigma$, and the last two columns give the range over the state
variables of $\sigma_j$ (median over seeds) and its ratio to $\sigma$.

\begin{table}[!t]
\centering
\caption{Structural recovery under relative noise on the four nonlinear equations of Gom, Hill and Lor: Gaussian measurement noise of standard deviation $\sigma_j = r\,\mathrm{sd}_j$ on each state variable (weak form, $N = 20$, $d_{\max} = 3$, $30$ seeds).}
\label{tab:rel_noise}
\vspace{2.5pt}%
\small
\setlength{\tabcolsep}{4pt}
\begin{tabular}{llccccccc}
\toprule
 & & \multicolumn{3}{c}{relative noise} & \multicolumn{2}{c}{absolute} & & \\
\cmidrule(lr){3-5}\cmidrule(lr){6-7}
Eq. & $r$ & pen. & no pen. & provenance & $\sigma$ & pen. & $\sigma_j$ & $\sigma_j/\sigma$ \\
\midrule
Gom (1) & 1\,\% & 0/30 & 0/30 & 30\,d1 & $10^{-3}$ & 1/30 & $9.8\times10^{-4}$--$1.5\times10^{-3}$ & $0.98$--$1.48$ \\
Gom (1) & 5\,\% & 0/30 & 0/30 & 30\,d1 & $10^{-2}$ & 0/30 & $4.9\times10^{-3}$--$7.4\times10^{-3}$ & $0.49$--$0.74$ \\
Hill (1) & 1\,\% & 29/30 & 28/30 & 1\,chain & $10^{-3}$ & 30/30 & $1.8\times10^{-3}$ & $1.76$--$1.81$ \\
Hill (1) & 5\,\% & 23/30 & 6/30 & 5\,chain,\,2\,d1 & $10^{-2}$ & 18/30 & $8.8\times10^{-3}$--$9.0\times10^{-3}$ & $0.88$--$0.90$ \\
Lor (2) & 1\,\% & 30/30 & 30/30 & -- & $10^{-3}$ & 30/30 & $7.9\times10^{-2}$--$9.0\times10^{-2}$ & $79$--$90$ \\
Lor (2) & 5\,\% & 30/30 & 30/30 & -- & $10^{-2}$ & 30/30 & $4.0\times10^{-1}$--$4.5\times10^{-1}$ & $40$--$45$ \\
Lor (3) & 1\,\% & 30/30 & 30/30 & -- & $10^{-3}$ & 30/30 & $7.9\times10^{-2}$--$9.0\times10^{-2}$ & $79$--$90$ \\
Lor (3) & 5\,\% & 30/30 & 30/30 & -- & $10^{-2}$ & 30/30 & $4.0\times10^{-1}$--$4.5\times10^{-1}$ & $40$--$45$ \\
\bottomrule
\end{tabular}
\end{table}

\subsubsection{Separation margins}\label{ssec:CSC_pooled}

The margin $\eta$ of Definition~\ref{ass:CSC} is taken
on the pooled candidate set $\mathcal{C}$ of all depths up to $d_{\max}$.
For the margins the class of the true term is taken numerically as the
set of entries whose correlation with it exceeds $1 - 10^{-8}$, a looser
tolerance than that of the class test (Appendix~\ref{app:benchmarks}),
so that the reported margin is the separation of the closest entry
outside this set and exceeds the tolerance by construction. This set
contains the exact class, so that the reported value is not smaller
than the margin with the exact class: on the same rows it bounds
$\eta$ from above.
On Duf the tolerance does not resolve the class: for a
logistic entry $1/(1 + e^{cx})$ against $x^3$ under the uniform measure
on $[-R, R]$ the margin is $\tfrac{14}{43659}(cR)^4 + O((cR)^6)$, that
is $1.0\times10^{-8}$ at $cR = 0.075$, and an entry of this form is the
closest competitor on the training rows (Table~\ref{tab:csc_muM}). The
margins are small because the closest competitor is a smooth entry
that mimics the linear baseline on a compact domain. FHNp and Duf, with margins below $10^{-6}$, are
recovered on $30$ and $29$ of $30$ seeds at $\sigma = 10^{-2}$
(Table~\ref{tab:structural_ext}): on both, as on Hill, FHNs and the third equation of Lor, the entry that attains the margin contains atoms that are not offered in the runs (Tables~\ref{tab:csc_muM} and~\ref{tab:compat_check}).

\emph{Margins on the training data.} In Table~\ref{tab:csc_muM} the
margin is positive on all $14$ equations (for Gdw and Pen, with the depth-two entry selected on the exact data in place of $\phi^*_i$) and no bootstrap replicate
falls at or below the tolerance $10^{-8}$; on the three equations where
it is below $10^{-6}$ (Duf, Gom, FHNp) it is at the resolution of the
estimate. On the held-out test rows $43.5\%$, $19.5\%$ and $0.5\%$ of
the bootstrap replicates fall at or below the tolerance on Duf, Gom and, in place of FHNp, FHNs (on FHNs the smallest of the replicates, which resample its five
test trajectories, is $8.8\times10^{-10}$). All margins of this section
are computed on the full catalogue; the compatible library of
Table~\ref{tab:compat_check} is a subset of it, so its margins are no
smaller.

\begin{table}[!t]
\caption{Pooled-candidate separation margins at $d_{\max} = 3$ on the training rows ($M$ rows; empirical measure of the data of Table~\ref{tab:main}): argmax entry (names of the code) and its depth, margin $\eta$ with the $95\%$ interval of a bootstrap over trajectories, and margin on the held-out test rows.}
\label{tab:csc_muM}
\vspace{2.5pt}%
\centering
\small
\begin{tabular}{@{} l c c c @{}}
\toprule
Eq. & $M$ & \multicolumn{1}{l}{argmax entry} & depth \\
\midrule
LV (1) & $30\,000$ & \multicolumn{1}{l}{\texttt{x1*inv(8.0,1.5)(x2)}} & 1 \\
LV (2) & $30\,000$ & \multicolumn{1}{l}{\texttt{x1*inv(8.0,1.5)(x2)}} & 1 \\
VdP (2) & $30\,000$ & \multicolumn{1}{l}{\texttt{x2*cos(0.5)(x1)}} & 1 \\
Duf (2) & $30\,000$ & \multicolumn{1}{l}{\texttt{inv(1.0,1.0)$\circ$pow\_s(0.5)$\circ$exp(0.1)(x1)}} & 3 \\
Sel (1) & $60\,000$ & \multicolumn{1}{l}{\texttt{x2*cos(0.5)(x1)}} & 1 \\
Sel (2) & $60\,000$ & \multicolumn{1}{l}{\texttt{x2*cos(0.5)(x1)}} & 1 \\
Gom (1) & $20\,000$ & \multicolumn{1}{l}{\texttt{sin(1.5)$\circ$exp(-0.3)$\circ$pow\_s(0.5)(x1)}} & 3 \\
Lor (2) & $20\,000$ & \multicolumn{1}{l}{\texttt{x1*pow\_s(1.5)(x3)}} & 1 \\
Lor (3) & $20\,000$ & \multicolumn{1}{l}{\texttt{x2*pow\_s(1.5)(x1)}} & 1 \\
FHNp (1) & $12\,000$ & \multicolumn{1}{l}{\texttt{inv(1.0,1.0)$\circ$pow\_s(0.5)$\circ$exp(-0.1)(x1)}} & 3 \\
Hill (1) & $30\,000$ & \multicolumn{1}{l}{\texttt{inv(0.5,1.5)$\circ$atan(0.5)$\circ$pow\_s(2.5)(x2)}} & 3 \\
FHNs (1) & $12\,000$ & \multicolumn{1}{l}{\texttt{exp(3)$\circ$inv(2.0,1.0)$\circ$exp(-2)(x2)}} & 3 \\
Gdw (1) & $12\,000$ & \multicolumn{1}{l}{\texttt{inv(0.5,1.0)$\circ$atan(3.0)$\circ$pow\_s(3.0)(x3)}} & 3 \\
Pen (2) & $40\,000$ & \multicolumn{1}{l}{\texttt{cos(0.5)$\circ$exp(-0.5)$\circ$sin(1.0)(x1)}} & 3 \\
\midrule
Eq. & $\eta$ & $95\%$ interval & $\eta$ (test) \\
\midrule
LV (1) & $4.4\times10^{-3}$ & $[2.0\times10^{-3},\ 5.0\times10^{-3}]$ & $4.6\times10^{-3}$ \\
LV (2) & $4.4\times10^{-3}$ & $[2.0\times10^{-3},\ 5.0\times10^{-3}]$ & $4.6\times10^{-3}$ \\
VdP (2) & $2.3\times10^{-4}$ & $[2.3\times10^{-4},\ 2.4\times10^{-4}]$ & $2.3\times10^{-4}$ \\
Duf (2) & $1.4\times10^{-8}$ & $[1.1\times10^{-8},\ 1.5\times10^{-8}]$ & $1.0\times10^{-8}$ \\
Sel (1) & $1.3\times10^{-3}$ & $[6.1\times10^{-4},\ 2.3\times10^{-3}]$ & $7.8\times10^{-4}$ \\
Sel (2) & $1.3\times10^{-3}$ & $[6.1\times10^{-4},\ 2.3\times10^{-3}]$ & $7.8\times10^{-4}$ \\
Gom (1) & $6.5\times10^{-8}$ & $[3.8\times10^{-8},\ 8.1\times10^{-8}]$ & $3.9\times10^{-8}$ \\
Lor (2) & $6.4\times10^{-3}$ & $[5.9\times10^{-3},\ 6.8\times10^{-3}]$ & $6.3\times10^{-3}$ \\
Lor (3) & $6.9\times10^{-3}$ & $[6.1\times10^{-3},\ 7.7\times10^{-3}]$ & $7.1\times10^{-3}$ \\
FHNp (1) & $8.8\times10^{-8}$ & $[6.9\times10^{-8},\ 1.1\times10^{-7}]$ & $9.5\times10^{-8}$ \\
Hill (1) & $5.0\times10^{-5}$ & $[3.6\times10^{-5},\ 7.0\times10^{-5}]$ & $2.3\times10^{-5}$ \\
FHNs (1) & $1.3\times10^{-4}$ & $[7.4\times10^{-5},\ 2.0\times10^{-4}]$ & $5.7\times10^{-5}$ \\
Gdw (1) & $5.0\times10^{-5}$ & $[1.3\times10^{-5},\ 7.5\times10^{-5}]$ & $2.4\times10^{-5}$ \\
Pen (2) & $1.1\times10^{-4}$ & $[9.9\times10^{-5},\ 5.9\times10^{-4}]$ & $4.9\times10^{-4}$ \\
\bottomrule
\end{tabular}
\end{table}

\subsubsection{Excess of depth}\label{app:overdepth}

Table~\ref{tab:overdepth} uses, for both criteria, the tie tolerance of
Step~5 ($10^{-9}$ relative on the criterion). Equivalent representatives
of the true class at a higher nominal depth have the same residual up to
rounding: under the unpenalised criterion they are ties, resolved to the
lower depth by the tolerance, and under the criterion of Step~5 they
lose by the penalty. Every over-depth case of the table is a structural
substitution, none being in class (last column: the equivalent
representatives selected under a strict comparison in the full-catalogue
campaign, for reference). The unpenalised criterion overshoots the true
depth on $13.1\%$ of the $1440$ equation--seed pairs and the criterion
of Step~5 on $5.5\%$, mostly on Gdw and Pen ($110$ of $188$ and $73$ of
$79$). On the first equation of Gdw and the second of Pen, whose true
terms are not candidates, the reference depth is the nominal one, $2$,
and all the over-depth pairs of the two systems are on these equations.
On the nine single-composition systems the counts are $78$ of $1140$ pairs
($6.8\%$) without the penalty and $6$ ($0.5\%$) with it. No pair is
selected below the true depth with $\BIC$. For the affine equations the
reference depth is one (Appendix~\ref{ssec:numerical_rules}).

\begin{table}[!t]
\centering
\caption{Over-depth under noise at $d_{\max} = 3$ (compatible library, all rows, tie tolerance) with the unpenalised criterion and with the criterion of Step~5: pairs selected above the true depth, pairs selected below it, and equivalent representatives under a strict comparison in the full-catalogue campaign.}
\label{tab:overdepth}
\vspace{2.5pt}%
\small
\begin{tabular}{llcccc}
\toprule
System & $\sigma$ & over-depth ($\BIC$) & over-depth ($\EBIC$) & under-depth ($\EBIC$) & strict same-eqclass \\
\midrule
LV & $10^{-3}$ & 0/60 & 0/60 & 0 & 0 \\
LV & $10^{-2}$ & 0/60 & 0/60 & 0 & 0 \\
VdP & $10^{-3}$ & 0/60 & 0/60 & 0 & 0 \\
VdP & $10^{-2}$ & 0/60 & 0/60 & 0 & 0 \\
Duf & $10^{-3}$ & 0/60 & 0/60 & 0 & 13 \\
Duf & $10^{-2}$ & 1/60 & 1/60 & 0 & 13 \\
Sel & $10^{-3}$ & 0/60 & 0/60 & 0 & 0 \\
Sel & $10^{-2}$ & 0/60 & 0/60 & 0 & 0 \\
Hill & $10^{-3}$ & 1/60 & 0/60 & 0 & 10 \\
Hill & $10^{-2}$ & 21/60 & 0/60 & 2 & 0 \\
Gom & $10^{-3}$ & 26/60 & 0/60 & 0 & 0 \\
Gom & $10^{-2}$ & 28/60 & 5/60 & 0 & 0 \\
FHNs & $10^{-3}$ & 0/60 & 0/60 & 0 & 0 \\
FHNs & $10^{-2}$ & 0/60 & 0/60 & 0 & 0 \\
Lor & $10^{-3}$ & 0/90 & 0/90 & 0 & 0 \\
Lor & $10^{-2}$ & 0/90 & 0/90 & 0 & 0 \\
FHNp & $10^{-3}$ & 0/60 & 0/60 & 0 & 17 \\
FHNp & $10^{-2}$ & 1/60 & 0/60 & 0 & 3 \\
Gdw & $10^{-3}$ & 29/90 & 28/90 & 0 & 0 \\
Gdw & $10^{-2}$ & 27/90 & 8/90 & 0 & 0 \\
Pen & $10^{-3}$ & 27/60 & 19/60 & 0 & 0 \\
Pen & $10^{-2}$ & 27/60 & 18/60 & 0 & 0 \\
\midrule
Total &  & 188/1440 & 79/1440 & 2 & 56 \\
\bottomrule
\end{tabular}
\end{table}

\subsubsection{Noise in the regressors}\label{ssec:regressor_noise}

Among the equations of the single-composition systems, the over-depth of
Table~\ref{tab:overdepth} under the unpenalised criterion concentrates
on Gom and on the first equation of Hill at $\sigma = 10^{-2}$; on the
latter the cause can be isolated. Table~\ref{tab:hill_interventions}
collects the variants of the estimator tried on this equation. With the
unpenalised criterion the excess stays in place with non-overlapping
test functions ($5$ or $15$ disjoint windows per trajectory, of radius $T/10$ and $T/30$, instead of the $30$ overlapping ones), with more trajectories ($N = 100$ and $200$)
and with a correction of the columns to second order in $\sigma$. With
exact regressors and independent Gaussian noise on the target it is
absent at every sample size (Table~\ref{tab:theory_check}).

\begin{table}[!t]
\centering
\caption{First equation of Hill, weak form, $\sigma = 10^{-2}$, $30$ seeds, $d_{\max} = 3$: class recovery, selections above the true depth, and number of seeds selecting depth $1$/$2$/$3$, for the pipeline of Section~\ref{sec:method} (third row) and for variants of the library, of the criterion and of the estimator. $N$: training trajectories ($30$ rows each, $5$ and $15$ in the two rows with disjoint windows).}
\label{tab:hill_interventions}
\vspace{2.5pt}%
\small
\setlength{\tabcolsep}{4pt}
\begin{tabular}{p{0.58\textwidth}cccc}
\toprule
Variant & $N$ & class & over-depth & depth $1$/$2$/$3$ \\
\midrule
full catalogue, $\BIC$ & 20 & 3/30 & 18/30 & 0/12/18 \\
compatible library, all rows, $\BIC$ & 20 & 5/30 & 21/30 & 0/9/21 \\
compatible library, all rows, $\EBIC$ (Step~5) & 20 & 18/30 & 0/30 & 2/28/0 \\
compatible library, all rows, $\BIC$, regressors from noise-free states & 20 & 13/30 & 17/30 & 0/13/17 \\
compatible library, all rows, $\EBIC$, regressors from noise-free states & 20 & 29/30 & 0/30 & 0/30/0 \\
full catalogue, $\BIC$, $5$ disjoint windows per trajectory & 20 & 3/30 & 21/30 & 1/8/21 \\
full catalogue, $\BIC$, $15$ disjoint windows per trajectory & 20 & 11/30 & 17/30 & 0/13/17 \\
compatible library, all rows, $\BIC$, $N = 100$ & 100 & 9/30 & 21/30 & 0/9/21 \\
compatible library, all rows, $\EBIC$, $N = 100$ & 100 & 22/30 & 7/30 & 0/23/7 \\
compatible library, all rows, $\BIC$, $N = 200$ & 200 & 12/30 & 18/30 & 0/12/18 \\
compatible library, all rows, $\EBIC$, $N = 200$ & 200 & 24/30 & 6/30 & 0/24/6 \\
full catalogue, $\BIC$, second-order correction of the columns & 20 & 1/30 & 20/30 & 0/10/20 \\
\bottomrule
\end{tabular}
\end{table}

At the benchmark size the
run on all $30$ seeds with noise-free regressors
(Table~\ref{tab:hill_interventions}) separates two effects. The
over-depth of the unpenalised criterion is not removed by noise-free regressors at $N = 20$ (no larger $N$ is reported with them): it persists on $17$ seeds against $21$, with median criterion gap $\BIC_{i,M}(2) - \BIC_{i,M}(3)$ of $0.61$ against
$0.76$, and comes from the noise of the weak-form target, whose rows
are fewer and correlated, unlike those of the experiments with exact
regressors (Table~\ref{tab:theory_check}). The loss
of the class under the criterion of Step~5 is due to the regressors:
it falls from $12$ seeds to $1$.

Table~\ref{tab:e14} reports the dependence on the number of training
trajectories, $N = n_{\mathrm{train}} \in \{5, 10, 20, 40\}$ with $K =
30$ rows each, the regime of Assumption~\ref{ass:sampling}; on no row is
an equivalent representative at a higher depth selected. The unpenalised
criterion over-selects on Hill at every $N$; with the search penalty the
over-depth is at most $2$ of $30$ and the class recovery rises with $N$.
On FHNp the over-depth vanishes from $N = 20$ with the penalty; VdP is
unaffected.

\begin{table}[!t]
\centering
\caption{Sample-size dependence of over-depth ($d_{\max} = 3$, $30$ seeds, compatible library, all rows, tie tolerance) on three equations, with the unpenalised criterion and with the criterion of Step~5, weak form at $\sigma=10^{-2}$.}
\label{tab:e14}
\vspace{2.5pt}%
\small
\setlength{\tabcolsep}{4pt}
\begin{tabular}{lcccccc}
\toprule
 & & \multicolumn{2}{c}{$\BIC$} & \multicolumn{2}{c}{$\EBIC$} & \\
\cmidrule(lr){3-4}\cmidrule(lr){5-6}
Eq. & $n_{\mathrm{train}}$ & over-depth & class & over-depth & class & gap \\
\midrule
\multicolumn{7}{l}{\emph{Weak form, $\sigma = 10^{-2}$; $N = n_{\mathrm{train}}$ trajectories, $K = 30$ rows each}} \\
FHNp (1) & 5 & 4/30 & 26/30 & 2/30 & 28/30 & -- \\
FHNp (1) & 10 & 4/30 & 26/30 & 3/30 & 27/30 & -- \\
FHNp (1) & 20 & 1/30 & 29/30 & 0/30 & 30/30 & -- \\
FHNp (1) & 40 & 0/30 & 30/30 & 0/30 & 30/30 & -- \\
Hill (1) & 5 & 18/30 & 5/30 & 2/30 & 5/30 & 0.31 \\
Hill (1) & 10 & 22/30 & 6/30 & 0/30 & 16/30 & 0.59 \\
Hill (1) & 20 & 21/30 & 5/30 & 0/30 & 18/30 & 0.76 \\
Hill (1) & 40 & 26/30 & 3/30 & 2/30 & 21/30 & 1.68 \\
VdP (2) & 5 & 0/30 & 30/30 & 0/30 & 30/30 & -- \\
VdP (2) & 10 & 0/30 & 30/30 & 0/30 & 30/30 & -- \\
VdP (2) & 20 & 0/30 & 30/30 & 0/30 & 30/30 & -- \\
VdP (2) & 40 & 0/30 & 30/30 & 0/30 & 30/30 & -- \\
\bottomrule
\end{tabular}
\end{table}

The criterion gap of Hill (1) grows with
the number of trajectories: its median over seeds rises from $0.31$ at
$N = 5$ to $1.68$ at $N = 40$ on the compatible library
(Table~\ref{tab:e14}, where it is reported for this equation only), and to $2.26$ and $2.38$ at $N = 100$ and $200$;
with exact regressors and independent Gaussian noise on the target it is
$0.00$ on every seed at the four sample sizes of
Table~\ref{tab:theory_check}. A gap that grows with $N$ is not the
offset that the number of candidates compared at each depth would
produce: under the noise model of Corollary~\ref{cor:pipeline} that
offset stays bounded in probability as $M$ grows. The search penalty of
Step~5 adds $\ell_3 - \ell_2 = 7.23$ to the comparison on this system
(Table~\ref{tab:compat_check}), more than the median gap at the sample
sizes of the benchmark; it depends on the library and not on $N$, and at
$N = 100$ and $200$ the criterion of Step~5 overshoots the true depth on
$7$ and $6$ of $30$ seeds (Table~\ref{tab:hill_interventions}).

\subsection{Off-grid parameters and computational cost}\label{ssec:grid_sensitivity}

The true parameter was swept off the grid on Hill, FHNs, Gom and Gdw
($\sigma = 0$, exact derivatives; $16$ points,
Table~\ref{tab:offgrid}; the test errors per point are in the code
archive, Appendix~\ref{sec:code}). On the six points that are on the grid at
depth at most three, recovery reaches machine precision. On the other
ten the scan returns an entry of another family or depth than the true
one ($\hat d = 3$ on nine, $\hat d = 2$ on one), with test error on
the equation between $5.2 \times 10^{-5}$ and $8.3 \times 10^{-3}$.
On the second equation of Pen, which is not single-composition, the test
error at the benchmark parameters is $0.12$. The
error is not monotone in the distance $\delta$ from the nearest grid
value (on Hill, $5.7 \times 10^{-3}$ at $p = 3.7$, where $\delta = 0.3$, and $1.8 \times
10^{-3}$ at $p = 2.7$, where $\delta = 0.7$).

With exact data the scan of a depth orders the candidates by the
residual of the model $[\,\bm 1_M \mid \bm X \mid c\,]$, that is, by
their deflated correlation $\rho$ with the true term
(Appendix~\ref{app:benchmarks}), computed on the training rows. Call
structure of the true term the set of library entries of depth at most
three that coincide with it for some value of the swept parameter, and
neighbour the entry of this set with the largest $\rho$. On the $16$
points the returned entry has the largest $\rho$ at its depth, and the
true structure is returned exactly when the neighbour is more correlated
than every candidate of another structure up to that depth, which
happens on none of the ten off-grid points (Table~\ref{tab:offgrid}). In
the table the swept parameter is the exponent $p$ of Hill ($n_H$ in Appendix~\ref{app:benchmarks}), the rate $c = -k$
of the sigmoid of FHNs, the shift $o$ in the term $x_1\ln(o + x_1)$ of Gom and the
constant $K$ of Gdw; the refined margin is the smallest $1 - \rho$ of
fifteen competitors of another structure after continuous optimisation
of their parameters. A value $0$ is zero to rounding.

\begin{table}[!t]%
\caption{Off-grid sweep ($\sigma = 0$, exact derivatives): $1 - \rho$ of the grid neighbour of the true structure and of the returned entry, depth $\hat d$ and structure of the returned entry, and refined margin.}
\label{tab:offgrid}
\vspace{2.5pt}%
\centering
\small
\setlength{\tabcolsep}{4pt}
\begin{tabular}{lccccc}
\toprule
Point & neighbour & returned & $\hat d$ & returned structure & refined margin \\
\midrule
Hill, $p$ $=$ 2.0 & $0$ & $0$ & 1 & true term & $0$ \\
Hill, $p$ $=$ 2.3 & $7.3\times10^{-4}$ & $4.6\times10^{-5}$ & 2 & other & $2.0\times10^{-6}$ \\
Hill, $p$ $=$ 2.7 & $3.5\times10^{-3}$ & $3.5\times10^{-5}$ & 3 & other & $3.0\times10^{-5}$ \\
Hill, $p$ $=$ 3.7 & $3.6\times10^{-4}$ & $1.5\times10^{-4}$ & 3 & other & $8.0\times10^{-8}$ \\
FHNs, $c$ $=$ $-$2.0 & $0$ & $0$ & 2 & true term & $0$ \\
FHNs, $c$ $=$ $-$1.7 & $8.8\times10^{-5}$ & $5.5\times10^{-6}$ & 3 & other & $1.5\times10^{-9}$ \\
FHNs, $c$ $=$ $-$1.2 & $0$ & $0$ & 3 & true term & $1.1\times10^{-11}$ \\
FHNs, $c$ $=$ $-$0.7 & $4.5\times10^{-5}$ & $4.0\times10^{-6}$ & 3 & other & $2.0\times10^{-12}$ \\
Gom, $o$ $=$ 0.0 & $0$ & $0$ & 1 & true term & $4.2\times10^{-13}$ \\
Gom, $o$ $=$ 0.3 & $4.1\times10^{-5}$ & $1.2\times10^{-6}$ & 3 & other & $5.9\times10^{-10}$ \\
Gom, $o$ $=$ 0.7 & $1.3\times10^{-4}$ & $8.2\times10^{-7}$ & 3 & other & $2.7\times10^{-9}$ \\
Gom, $o$ $=$ 1.3 & $2.2\times10^{-4}$ & $4.5\times10^{-6}$ & 3 & other & $8.4\times10^{-11}$ \\
Gdw, $K$ $=$ 1.0 & $0$ & $0$ & 2 & true term & $0$ \\
Gdw, $K$ $=$ 1.189 & $0$ & $0$ & 2 & true term & $0$ \\
Gdw, $K$ $=$ 0.5 & $3.2\times10^{-2}$ & $1.4\times10^{-4}$ & 3 & other & $2.3\times10^{-10}$ \\
Gdw, $K$ $=$ 0.8 & $9.3\times10^{-3}$ & $1.0\times10^{-4}$ & 3 & other & $0$ \\
\bottomrule
\end{tabular}
\end{table}

\begin{table}[!t]
\centering
\caption{Wall-clock per system, mean $\pm$ std (population) over $5$ repetitions: Oracle, polynomial baseline, full $\sigpi$-SINDy selection at $d_{\max}=3$ (compatible library, every candidate ranked on all $M$ training rows).}
\label{tab:computational_cost}
\vspace{2.5pt}%
\small
\setlength{\tabcolsep}{4pt}
\begin{tabular}{lrccc}
\toprule
System & $M$ & Oracle [ms] & Poly $D{=}5$ [s] & $\sigpi$-SINDy, $d_{\max}{=}3$ [s] \\
\midrule
LV & $30\,000$ & 2 $\pm$ 0 & 0.1 $\pm$ 0.0 & 406.4 $\pm$ 2.6 \\
VdP & $30\,000$ & 2 $\pm$ 0 & 0.2 $\pm$ 0.0 & 141.9 $\pm$ 1.6 \\
Duf & $30\,000$ & 3 $\pm$ 0 & 0.2 $\pm$ 0.0 & 146.5 $\pm$ 0.7 \\
Sel & $60\,000$ & 6 $\pm$ 2 & 0.7 $\pm$ 0.0 & 823.9 $\pm$ 6.7 \\
Lor & $20\,000$ & 3 $\pm$ 0 & 0.7 $\pm$ 0.1 & 213.9 $\pm$ 1.4 \\
FHNp & $12\,000$ & 1 $\pm$ 0 & 0.1 $\pm$ 0.0 & 69.3 $\pm$ 1.9 \\
Hill & $30\,000$ & 2 $\pm$ 0 & 0.4 $\pm$ 0.0 & 145.0 $\pm$ 2.4 \\
Gom & $20\,000$ & 2 $\pm$ 0 & 0.2 $\pm$ 0.0 & 195.6 $\pm$ 2.0 \\
FHNs & $12\,000$ & 1 $\pm$ 0 & 0.1 $\pm$ 0.0 & 65.5 $\pm$ 0.8 \\
Gdw & $12\,000$ & 2 $\pm$ 0 & 0.8 $\pm$ 0.1 & 365.4 $\pm$ 17.0 \\
Pen & $40\,000$ & 3 $\pm$ 0 & 0.3 $\pm$ 0.0 & 191.3 $\pm$ 1.1 \\
\bottomrule
\end{tabular}
\end{table}

The parameters were then refined continuously, without use of the true
value: at each point those of the neighbour and of the fifteen most
correlated candidates of another structure, five per depth, were
optimised from their grid values to maximise $\rho$. The neighbour
reaches the true term, $1 - \rho \leq 10^{-10}$, on all ten off-grid
points when the exponents are free (on Gdw at $K = 0.5$ from a second
start, the first ending in a local optimum), and on eight under the
analyticity constraint of the library: on Hill the true term with an
exponent that is not an even integer is not analytic at the origin,
and the point $p = 3.7$ passes only because the constraint was checked
on the data rows. The competitors come as close: after refinement the best one has $1 -
\rho$ below $3\times10^{-9}$ on the five off-grid points of FHNs and
Gom and on the grid points FHNs, $c = -1.2$, and Gom, $o = 0$, and is
zero to rounding on the other four grid points
(Table~\ref{tab:offgrid}), against
margins on the grid between $6.5\times10^{-8}$ and $1.3\times10^{-4}$
for the four systems (Table~\ref{tab:csc_muM}). These values bound the
refined margin from above, with fifteen competitors and one start each. On Gdw the best competitors
are other writings of the true family: with continuous exponents
\texttt{inv} and \texttt{inv}$\,\circ\,$\texttt{pow} are one family
($K = 0.8$, a tie), and at $K = 0.5$ the outer exponential of the
chain degenerates at the edge of its interval. On FHNs and Gom, with continuous parameters, chains of three atoms of another structure
therefore approximate the true term on the data beyond any realistic
noise: there the separation between classes that Theorem~\ref{th:D2B} uses is
a property of the grid.

\emph{Computational cost.}\phantomsection\label{ssec:cost}
Table~\ref{tab:computational_cost} reports the wall-clock cost per
system on the machine of Appendix~\ref{sec:code}, data preparation
excluded; the cost grows with the number of rows $M$ and of candidates,
and $\sigpi$-SINDy is deterministic. PySR at $10^3$ iterations takes a
median of $21$--$52$ minutes per seed ($1.7$--$4.1$~h per system over
the five seeds; $29.9$~h for the campaign).

\clearpage

\refstepcounter{section}
\section*{Appendix~\thesection. Implementation and reproducibility}\label{app:implementation}

\subsection{The code and the idealised selector}\label{ssec:code_vs_selector}

The statements of Section~\ref{sec:pipeline_recovery} concern the
selector $\mathcal S$ of Section~\ref{sssec:depth_d_recovery}. The
code departs from it, and from the definitions, in eight respects; the
tables of the verification of
Section~\ref{ssec:theory_check} (Tables~\ref{tab:theory_check}
and~\ref{tab:gom_grid}) are computed with the code. (1)~The code scans the list $\hat{\mathcal{C}}_d$
of Appendix~\ref{ssec:param_grid}, built atom by atom on the estimated
ranges $J_j$, and not $\Cd$, and its search penalty is $2\ln \Xi_d$, with $\Xi_d$ the count of that list less its entries that are numerically affine on the data (Appendix~\ref{ssec:param_grid}), a function of the state samples, whereas the penalty of $\mathcal S$ is fixed before the data; on the nine single-composition systems the true class
has an offered member (Appendix~\ref{app:hill_identity}). (2)~Filter~A removes candidates after
looking at the data. (3)~Exponential atoms are evaluated with their
argument clipped to $[-30, 30]$. (4)~Under noise the regressors are
weak-form window averages of functions of the noisy states.
(5)~The guards of Steps~2 and~4 and the depth-one exactness rule of
Step~5 are active. (6)~Filter~B also accepts a candidate when its
model and the affine model are both at the floor. (7)~Depths are tied
up to a relative tolerance of $10^{-9}$ on the criterion and by the
floor tie rule. (8)~Every retained model is charged the number of its
fitted coefficients above $10^{-10}$ in absolute value.

\subsection{Weak-form and sub-sampling conventions}\label{ssec:weakform_conventions}

Derivatives under measurement noise are estimated in the weak
form~\citep{Messenger2021WeakSINDy,Russo2024WeakSINDyConvergence}, with
the bump test function $(1-s^2)^9$ (in the normalised local variable
$s$), radius $T/10$ and $30$ centres per trajectory
(Tables~\ref{tab:noise} and~\ref{tab:structural_ext}); all inner
products are evaluated on the full quadrature grid. Against finite
differences, which amplify the noise as $O(\sigma/\Delta t)$, the weak
form lowers the test error by a factor between $12$ and $550$ on the ten
systems other than Pen (table in the code archive,
Appendix~\ref{sec:code}).

Under noise the rows of the regression are the weak-form centres, the
same number $K$ per trajectory ($K = 30$, so that $M = 600$ with $20$
training trajectories), and the windows of adjacent centres overlap;
at $\sigma = 0$ every row is retained. In the checks with exact regressors the retained rows are every $k$-th row of the $20$ training trajectories stacked in order ($k = 8, 4, 2, 1$ in Table~\ref{tab:theory_check}(a), $k = 1, 10, 33$ in Table~\ref{tab:theory_check}(b)); where the trajectory length is not a multiple of $k$ (Hill and VdP at $k = 8$, Gom at $k = 33$) the retained instants shift from one trajectory to the next, and a trajectory contributes $187$ or $188$ rows ($30$ or $31$ on Gom). The noise on the target is one vector over all rows, drawn with seed $s \in \{42, \ldots, 71\}$, and is sub-sampled with the same indices; $\hat\gamma_M$ is computed on the retained rows. The Hoeffding bound in the proof of Corollary~\ref{cor:pipeline} is for pointwise rows of the exact states, at any spacing along a trajectory, through the independence of the trajectories; it is not stated for the weak-form rows used under noise.
The scan of Step~3 of
Section~\ref{sec:method}, the refit, Filter~B and the depth
selection all use the $M$ retained rows.

\subsection{Filter B and numerical rules of the search}\label{ssec:filterB}\label{ssec:numerical_rules}

\emph{Step~1: Filter~A.} A candidate is discarded by either of two
tests, both with absolute thresholds (not scaled by the norm of the
target or of the column) and both evaluated on the rows of the scan.
The first discards it when a value of its column is not finite or the
standard deviation of the column (population form) is below
$10^{-12}$; the same test is applied to the intermediate values of a
chain, the inner argument at depth~$2$ and the inner and middle
arguments at depth~$3$. The second discards it when the squared norm of
the component of its column orthogonal to the column space of $[\,\bm
1_M \mid \bm X\,]$ is below $10^{-24}$. In the weak form the column is
the projected one and the intermediate values are tested on the raw
samples. The rows of the scan are the same at every depth: all
training rows for pointwise data, all weak-form rows in the weak form.
An entry is \emph{numerically affine} on the data when the norm of
that component is below $10^{-8}$ times the norm of the centred
column, on a sub-sample of at most $5000$ noise-free training rows. The logarithm atom is evaluated as $\ln(|v| + 10^{-15})$, and a chain that is affine in exact arithmetic is counted only if it passes this test. These entries are not removed
before the scan: they are subtracted from $\Xi_d$
(Appendix~\ref{ssec:param_grid}), the second test discards some of
them, and the others are scored as candidates.

\emph{Step~2: affine model, parameter count and affine-exactness guard.} The affine model $[\,\bm 1_M \mid
\bm X\,]$ is fitted once, in full: its sub-models with some
coefficients set to zero are not searched. Inside the scan of Step~3
every candidate is charged $(n+2)\ln M$. In the comparisons across
models (the arbitration of Step~4 and the depth criterion of Step~5)
every retained model, the affine model and the candidate retained at
depth $1$, $2$ or $3$ alike, is charged $k\ln M$ with $k$ the number
of its coefficients above $10^{-10}$ in absolute value in the refit on
all rows, that is $n+1$ and $n+2$ unless a coefficient falls below that
threshold. When the residual of the
affine model is below the floor $\RSS_{\mathrm{floor}}$ of
Step~3, or its relative training residual (the
square root of the ratio of $\RSS$ to the squared norm of the target)
is below $\sqrt{\varepsilon_{\mathrm{mach}}}$, the equation is declared
affine at depth~$1$; the deeper scans are still run, and Step~5 then
returns depth~$1$ by the depth-one exactness rule.

\emph{Step~3: floor clause of Filter~B and $\kappa$.}
Filter~B also retains the best candidate of the scan when both
residuals are at the rounding floor $\RSS_{\mathrm{floor}} = M\,(\kappa\,\varepsilon_{\mathrm{mach}}\,
\|y_i\|_{\mathrm{rms}})^2$ with $\kappa = 300$ (exact fits); the clause applies
at every depth. The value of $\kappa$ is the smallest in $\{10, 30, 100,
300\}$ that places all $54$ exact fits of the benchmark at $\sigma = 0$
(test error below $10^{-10}$) below the floor while none of the $72$
fits at $\sigma = 10^{-3}$ and none of the $18$ non-exact fits at
$\sigma = 0$ falls below it (table in the code repository,
Appendix~\ref{sec:code}; margins $2.4$ on the exact side, above $10^{8}$
on the other two). The exception of Filter~B for two residuals at the floor is
intercepted by the affine-exactness guard of Step~2 (an affine model at the floor has
relative residual far below $\sqrt{\varepsilon_{\mathrm{mach}}}$), so
it is never reached in practice. The sensitivity of the results to $\tau$, at
$\sigma = 0$ and under noise, is reported in
Appendix~\ref{app:benchmarks}.

\emph{Step~4: sanity guard.} At
depth~$1$ the one-shot model enters the arbitration of Step~4 only if
it is numerically sane: largest coefficient at most $10^{6}$ times the
data scale (the sum of the standard deviations of the target and of the
states) and relative training residual at most $10^{3}$ times that of
the affine model; a model that fails Filter~B scores $+\infty$ and
the affine model is retained. The sanity guard rejected no model in
the $384$ decisions whose outcome is recorded ($24$ equations at
$\sigma = 0$; the $12$ equation--noise cells of VdP, Duf and Pen, $30$
seeds each; table in the code repository, Appendix~\ref{sec:code}).

\emph{Step~5: ties, floor, exactness, convention and penalty.} The minimiser
of~\eqref{eq:depth_selector} is the smallest $d$ whose criterion lies
within a relative tolerance of $10^{-9}$ of the minimum (\emph{tie
rule}); two depths whose residuals are both below
$\RSS_{\mathrm{floor}}$ are tied whatever their criteria, and the tie
goes to the smaller depth (\emph{floor tie rule}); when the depth-$1$
model has relative training residual below
$\sqrt{\varepsilon_{\mathrm{mach}}}$, depth~$1$ is selected outright
(\emph{depth-one exactness rule}; Appendix~\ref{par:guard_evidence}).
Under noise neither the floor tie rule nor the two exactness rules
fire: on the $1440$ equation--seed pairs of the campaign of
Table~\ref{tab:noise} the selected depth is
decided by the criterion on all of them, for the unpenalised criterion
and for that of Step~5 alike (table in the code repository,
Appendix~\ref{sec:code}).
When the model retained at $\hat d$ is the affine model the equation is
returned as affine, of depth zero (Section~\ref{sec:method}); the result
files record $\hat d$, that is depth one, for these equations, and the
tables that report $\hat d$ (Tables~\ref{tab:gom_grid}
and~\ref{tab:overdepth}) count them at depth one. The consistency
results of~\citet{ChenChen2008EBIC} for the extended BIC do not cover
this setting, in which the classes are the depths. The count $\Xi_d$
of~\eqref{eq:depth_selector} (Appendix~\ref{ssec:param_grid}) is computed
once for each system, before the fits, from the state ranges $J_j$ and from the noise-free state samples of Table~\ref{tab:main}, not from the
targets. In the experiments with several seeds it is therefore a constant; in Table~\ref{tab:main} it is a function of the states, the case treated at the end of the proof of Corollary~\ref{cor:pipeline}. Computed instead from the noisy states of each seed, in the $660$ cases (system, level, seed) of the campaign of Table~\ref{tab:noise}, the atoms offered are the same in all cases, $\Xi_1$ and $\Xi_2$ are unchanged, and $\Xi_3$ changes by at most $19$ entries and $\ell_3$ by at most $1.4\times10^{-4}$, which changes no selected depth (files of campaign E-66 in the code repository, Appendix~\ref{sec:code}); the numerically affine entries are there those on the noisy pointwise states. The penalty $2\ln \Xi_d$
corresponds to a prior that gives every depth the same mass and
spreads it uniformly over the candidates of that depth, whereas the
unpenalised criterion corresponds to a prior uniform over the pooled
candidate set, which weighs each depth in proportion to its size;
within a depth the penalty is constant, so Steps~3 and~4 are
unaffected.

\emph{Constants.} The constants $\tau$, $\kappa$
and the search penalty are those of
Section~\ref{ssec:setup}; the $2$ units of
Step~3, the tolerance $10^{-9}$,
$\sqrt{\varepsilon_{\mathrm{mach}}}$ and the two factors $10^{6}$ and
$10^{3}$ of the sanity guard are fixed in the code. The statements of
Section~\ref{sec:pipeline_recovery} hold for any fixed margin in
Step~3.

\subsection{PySR configuration}\label{ssec:pysr_config}

\begin{table}[htbp]
\centering
\caption{PySR configuration of the comparison of Table~\ref{tab:main}.}
\label{tab:pysr_config}
\vspace{2.5pt}%
\small
\begin{tabular}{ll}
\toprule
Parameter & Value \\
\midrule
\texttt{binary\_operators}   & \texttt{+}, \texttt{-}, \texttt{*}, \texttt{/} \\
\texttt{unary\_operators}    & \texttt{exp}, \texttt{log}, \texttt{sin}, \texttt{cos} \\
\texttt{niterations} ($B$)   & $10^{3}$ \\
\texttt{population\_size}    & $50$ \\
\texttt{populations}        & $31$ (default) \\
\texttt{maxsize}            & $30$ \\
\texttt{maxdepth}           & $30$ (= \texttt{maxsize}, default) \\
\texttt{elementwise\_loss}  & \texttt{L2DistLoss} (MSE, default) \\
\texttt{model\_selection}   & \texttt{best} (default) \\
\texttt{parsimony}          & $0.0$ (default) \\
\texttt{parallelism} & multithreading (default; \texttt{procs} ignored in this mode) \\
\texttt{random\_state}      & the seed index ($0$--$4$) \\
Training points             & $5000$ (subsampled) \\
Fit granularity             & one regressor per state equation \\
Seeds                       & $5$ \\
PySR version                & $1.5.10$ \\
Backend                     & SymbolicRegression.jl~$1.11.3$, Julia~$1.12.6$ \\
\bottomrule
\end{tabular}
\end{table}

In Table~\ref{tab:pysr_config}, values not set explicitly are library
defaults for PySR~1.5.10.

The operator set granted to PySR can express the generating
nonlinearity of every one of the $11$ benchmark systems. It has no
unary power or inverse operator and no $\arctan$, which the $\sigpi$
catalogue has (division is available as a binary operator), so that a
term such as $1/(1 + x^4)$ costs PySR several nodes where the
catalogue has one entry. With the unary operators \texttt{inv},
\texttt{square} and \texttt{cube} added to this configuration, on the
first equations of Hill and FHNs ($5$ seeds each), the fit is in the
class on $1$ of $5$ seeds for Hill and on none for FHNs: seed $0$ of
Hill returns the true term $2/(1 + x_2^4)$, with test error zero, and
two of the five fits of FHNs stop at the time limit of $1800$ seconds.

The PySR expressions and errors of Tables~\ref{tab:main}
and~\ref{tab:pysr_rec} come from a single
campaign of $55$ fits ($11$ systems $\times$ $5$ seeds, $B = 10^3$),
with every hall-of-fame stored in full. PySR is not bit-reproducible in its default multithreading mode: a
repeated campaign under the identical protocol and identical seeds
returned different expressions, changing the verdict of one Pen seed.
In three campaigns the second equation of Pen was recovered on $3$, $2$ and $4$ of $5$ seeds; Table~\ref{tab:pysr_rec} reports the first; with $2$ of $5$ the mark of its second equation in Table~\ref{tab:main} would be $\times$.

\subsection{Software and code availability}\label{sec:code}

The archive is at \url{https://doi.org/10.5281/zenodo.24687799}. Its
README maps each table to its result file and
script, and the identifiers of the paper to the internal names. The settings not stated in the text (normalisation of the test functions, centres and quadrature of the weak form, bootstrap replicates of Table~\ref{tab:csc_muM}, optimiser of the continuous refinement, values of $\lambda$, points of the exact eliminations) are those of the archived code.
Besides the material listed under Data availability, the archive
contains the SHA-256 checksums of every file and, in
\texttt{campaigns/E-49}, the scripts and the
outputs of the exact computations behind Lemma~\ref{lem:algebraic},
the algebraic part of Corollary~\ref{cor:classes_depth_one} in one and
two variables and the statement on Hill of
Appendix~\ref{app:hill_identity}, and of the high-precision
eliminations quoted in Section~\ref{ssec:restriction}. The latter
return the ranks $119$ and $86$ of Theorem~\ref{th:depth_one} and the
dimension $364$ that its formula gives for two variables. For three
variables the dimension, and
on every system the class counts of
Section~\ref{ssec:recovery_assumptions}, are those of the formula of Theorem~\ref{th:depth_one}.

All timings were measured on an Apple M2 Pro (12 cores, 16~GB RAM,
macOS~26.6.2) with Python 3.10.13 (arm64), NumPy~2.2.6 and SciPy~1.15.3.

\clearpage

\bibliographystyle{elsarticle-harv}
\bibliography{sigpi_refs}

\end{document}